\documentclass[conf]{new-aiaa}
\usepackage[utf8]{inputenc}
\usepackage{newtxtext,newtxmath}
\usepackage{graphicx}
\usepackage{amsmath}
\usepackage[version=4]{mhchem}
\usepackage{siunitx}
\usepackage{longtable,tabularx}
\usepackage{booktabs}
\usepackage{pgfplots}
\usetikzlibrary{positioning,arrows.meta,calc,shapes.geometric,decorations.markings,fit,backgrounds,patterns}
\pgfplotsset{compat=1.18}
\usepgfplotslibrary{fillbetween,groupplots}

\title{Energy-Coupled Assessment of Strategic and Tactical Deconfliction for Electric Regional Air Mobility}

\author{%
Alex Zongo$^{\dagger}$, Sergio Calderon Ochoa$^{*}$, Anh-Duong Nguyen$^{\ddagger}$, Son Tran$^{\ddagger}$, Liang Sun$^{*}$, and Peng Wei$^{\dagger}$
}

\begin{document}

\maketitle

\begingroup
\renewcommand{\thefootnote}{\fnsymbol{footnote}}
\footnotetext[2]{A. Zongo and P. Wei are with George Washington University, Washington, DC 20052, USA.}
\footnotetext[1]{S. Calderon Ochoa and L. Sun are with Baylor University, Waco, TX 76798, USA.}
\footnotetext[3]{A.-D. Nguyen and S. Tran are with New Mexico State University, Las Cruces, NM 88003, USA.}
\endgroup

\begingroup
\renewcommand{\thefootnote}{}
\footnotetext[0]{Copyright \textcopyright\ 2027 by the American Institute of Aeronautics and Astronautics, Inc. All rights reserved.}
\endgroup

\begin{abstract}
Electric regional air mobility (eRAM) is envisioned to improve connections between nearby cities, rural communities, and airports using electric vertical takeoff and landing aircraft that do not require runways. 
Realizing these services requires traffic management that preserves separation while leaving each flight enough energy to land with the required battery reserve.
We develop a fast-time simulation that couples a full-envelope tilt-rotor power model with strategic departure management, tactical conflict resolution, and coordinated terminal arrivals and departures.
Using a ten-vertiport Tennessee network with point-to-point and structured-route airspace designs and a prospective increased-energy battery, we compare departure scheduling strategies that either assign arrival times from estimated vertiport capacity or release flights based on current traffic and destination occupancy. Coordinated terminal arrival and departure procedures substantially reduce separation violations near vertiports. 
With capacity-based arrival times, however, this improvement comes with lower throughput and more arrivals below the required energy reserve. 
Releasing flights based on current traffic, at a fixed capacity threshold, reduces airborne holding time and low-reserve arrivals but serves substantially less demand. 
Screening tactical maneuvers against the battery energy reserve has little effect on arrival reserves, so the energy consumed in terminal routing and holding must be planned before takeoff. 
These findings motivate flight scheduling that accounts for terminal arrival capacity and energy consumption during holding, with demand served, separation, and reserve requirements assessed jointly.

\end{abstract}

\section{Introduction}
\label{sec:introduction}

Electric regional air mobility (eRAM) aims to improve connectivity between nearby cities, rural communities, and airports through air transportation \cite{faa_ram_definition}. 
This study examines RAM using electric vertical takeoff and landing (eVTOL) aircraft. 
These vehicles' ability to combine vertical takeoff and landing with wing-borne cruise motivates their development for passenger services that do not require conventional runways \cite{Silva2018}. 
Progress toward these services is becoming more evident in flight testing. 
For instance, Joby Aviation \cite{joby} has conducted demonstration flights in Dubai and, more recently, in New York as it prepares for commercial service \cite{joby2025dubai,joby2026nyc}.
Archer Aviation \cite{archer} has demonstrated piloted conventional takeoff and landing with its Midnight aircraft \cite{archer2025piloted}. 
BETA Technologies has also demonstrated piloted transitions
between vertical and wing-borne flight with its ALIA VTOL
aircraft~\cite{beta2026vtol}.
Translating these aircraft capabilities into RAM services requires coordinating flights through shared airspace and vertiports while preserving sufficient energy to complete each flight.

Coordination in regional air mobility becomes more complex as flights compete for access to shared routes and vertiports. 
The FAA's urban air mobility concept anticipates cooperative traffic management supported by shared operational information~\cite{faa2023uam}.
Within such an environment, strategic conflict management can adjust departure times to account for anticipated conflicts and capacity constraints along routes and at destination vertiports.
Once flights are airborne, tactical conflict resolution addresses conflicts that remain or develop as the air traffic evolves. 
Traffic-management algorithms also affect flight energy requirements. 
\citet{victoria_aam_ucirvine} showed that speed adjustment used to resolve arrival conflicts can increase energy consumption. 
In addition to these speed changes, an arriving eVTOL may consume additional energy while holding before landing.
Assessing RAM, therefore, requires examining demand served and separation together with the energy remaining at arrival.

Previous studies have examined how strategic traffic management can support tactical conflict resolution in urban air mobility.
\citet{chen2024integrated} combined strategic demand--capacity balancing with reinforcement-learning-based tactical deconfliction.
By regulating traffic density before departure, their approach improved tactical separation performance while maintaining operational efficiency.
\citet{humphrey2026combined} examined how departure scheduling and tactical detect-and-avoid interact along predefined routes. 
They compared scheduling based on vertiport resources alone with scheduling that additionally accounts for merging and crossing intersections. \citet{humphrey2026combined} also evaluated how tactical well-clear parameters affect alerts and separation violations.
Together, these studies demonstrate the importance of evaluating departure decisions and airborne conflict resolution jointly.

Energy-aware traffic management has also been examined through departure scheduling and cruise-speed selection.
\citet{taye2025strategic} used route-energy estimates at different cruise speeds to jointly assign ground delays and speed profiles under vertiport capacity constraints.
Their formulation focuses on cruise flight.
Complementing this planning perspective, \citet{zongo2026evtolaircraftenergyoverhead} characterized the additional energy consumed during tactical conflict resolution in en route airspace at high traffic densities.
They found that modest typical energy penalties can coexist with substantially larger penalties for flights experiencing sustained conflicts.
Beyond their effects on en route traffic, strategic departure decisions can also account for destination capacity and planned arrival times.
Actual access to the destination nevertheless depends on the coordination of arriving and departing traffic.
\citet{chen2024vertiport} addressed this coordination through integrated arrival and departure management at vertiports.
Terminal procedures determine how arrivals join holding patterns, proceed to final approach, and share access to a vertiport with departures.
The additional distance and airborne waiting time associated with these procedures consume energy and can reduce the reserve remaining at landing.
Their effects therefore need to be assessed together with strategic departure decisions and tactical conflict resolution.
\citet{Patterson2018APA} proposed an iterative study approach connecting mission requirements, aircraft design, and network simulation.

These studies motivate an assessment that connects departure decisions, tactical maneuvers, and terminal procedures to energy consumption over complete flights.
To examine these interactions, we develop a fast-time simulation framework that couples a full-envelope eVTOL power model with strategic conflict management, tactical conflict resolution, and vertiport operations.\footnote{The source code of the simulation framework and a demonstration are available at \url{https://github.com/Alex-Zongo/ramsim}.}
We apply the framework to a ten-vertiport Tennessee RAM network under point-to-point and structured-route airspace designs.

The study makes three contributions:
\begin{enumerate}
    \item A full-envelope tilt-rotor eVTOL power model that accounts for the changing contributions of wing lift and rotor thrust through vertical flight, transition, and cruise.
Integrating electrical power along each simulated trajectory captures the energy consumed during terminal routing, holding, and tactical maneuvers;

    \item An integrated simulation of strategic departure decisions, tactical conflict resolution, and terminal procedures.
The modeled terminal arrival and departure procedure combines spaced holding positions, defined entry and exit paths, a shared final approach course, and coordinated departure routing and clearance.

    \item An assessment of how airspace design, demand rate, strategic conflict management, and vertiport operating rules affect demand served, delay, separation violations, and arrival reserves.
Comparison with a simplified reference assesses how coordinated terminal arrival and departure rules affect separation, throughput, and flight energy consumption.
\end{enumerate}

The paper first describes the framework and its constituent models in Section~\ref{sec:framework}, then presents the experimental design in Section~\ref{sec:experimental_design}.
Section~\ref{sec:results} reports the results, followed by a discussion of their implications and limitations and the concluding remarks.

\section{Framework}
\label{sec:framework}

We design and evaluate a framework that couples eVTOL flight trajectories and energy consumption with traffic management and vertiport operations in a fast-time simulation. 
We call that framework eRAM, which is illustrated in Fig. \ref{fig:framework_overview}.
The strategic conflict-management strategy controls when each flight may depart. 
Once airborne, each eVTOL follows its route and the terminal arrival and departure procedure, with tactical maneuvers applied to eligible conflicts.
The resulting flight conditions determine power demand, integrated over time to update battery state of charge (SoC). 
Remaining energy is then used to evaluate proposed tactical maneuvers and to trigger landing priority when the reserve threshold is reached. 

This section describes the simulation architecture, the full-envelope power model, and the vertiport, strategic, and tactical operating rules.
The experimental design subsequently specifies the airspace designs, demand generation, and parameter values used in the study.

\subsection{Simulation Architecture and Execution}
\label{sec:simulation_architecture}

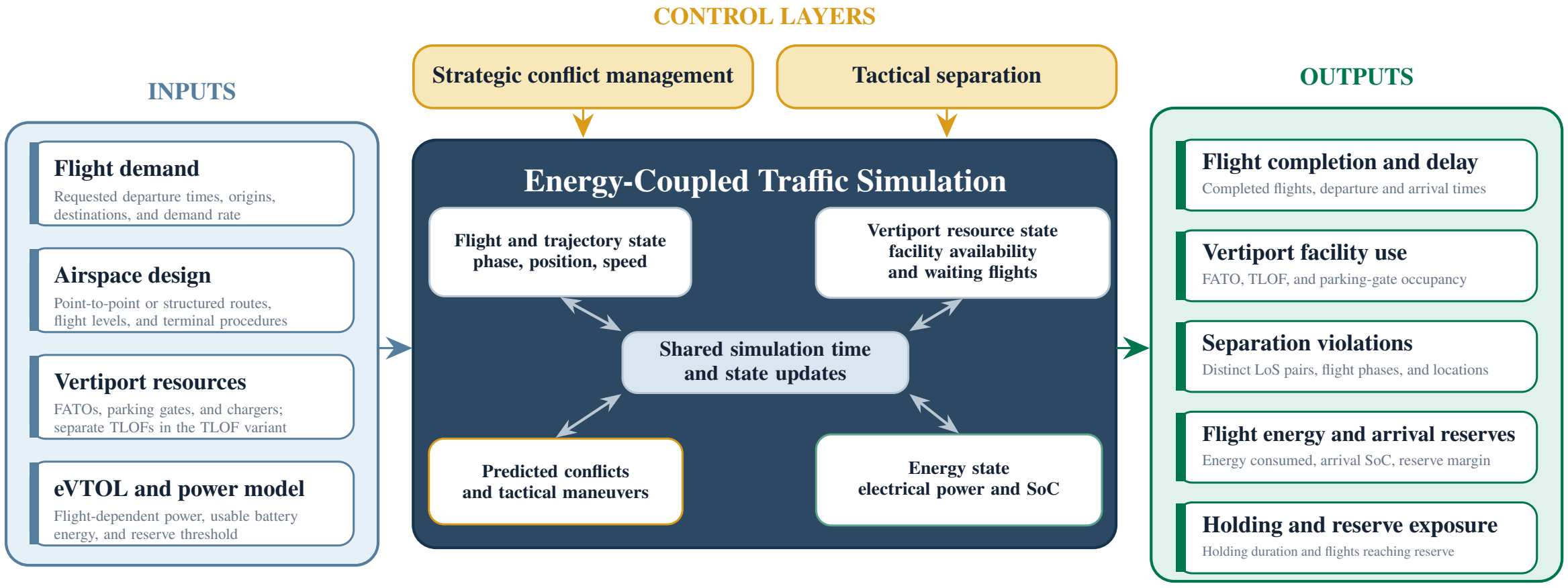
\begin{figure}[ht]
  \centering
  \resizebox{\textwidth}{!}{

\usetikzlibrary{arrows.meta,calc,positioning}

\definecolor{inputblue}{HTML}{547D9E}
\definecolor{inputwash}{HTML}{E5F0F7}
\definecolor{simblue}{HTML}{2D4863}
\definecolor{simedge}{HTML}{17344F}
\definecolor{clockblue}{HTML}{D8E6EF}
\definecolor{controlgold}{HTML}{D99B18}
\definecolor{controlwash}{HTML}{F8E7B8}
\definecolor{outputgreen}{HTML}{00764D}
\definecolor{outputwash}{HTML}{E1F1EC}
\definecolor{ink}{HTML}{142235}
\definecolor{subtext}{HTML}{6B7788}
\definecolor{linkgray}{HTML}{B9C7D3}

\begin{tikzpicture}[
  x=1cm,
  y=1cm,
  >={Stealth[length=2.8mm,width=2.3mm]},
  font=\sffamily,
  section label/.style={font=\bfseries\fontsize{9}{10}\selectfont},
  panel/.style={rounded corners=3mm, line width=1.05pt},
  input card/.style={
    rectangle, rounded corners=2mm, draw=inputblue, fill=white,
    line width=.75pt, minimum width=4.24cm, minimum height=1.10cm,
    inner xsep=3mm, inner ysep=2mm, align=left
  },
  output card/.style={
    rectangle, rounded corners=2mm, draw=outputgreen, fill=white,
    line width=.75pt, minimum width=4.72cm, minimum height=.93cm,
    inner xsep=3mm, inner ysep=1.5mm, align=left
  },
  control/.style={
    rectangle, rounded corners=2.5mm, draw=controlgold, fill=controlwash,
    line width=.9pt, minimum width=4.45cm, minimum height=.82cm,
    align=center, font=\bfseries\fontsize{8.7}{13}\selectfont, text=ink
  },
  state/.style={
    rectangle, rounded corners=2mm, fill=white, draw=linkgray,
    line width=.75pt, align=center, text=ink,
    font=\bfseries\fontsize{6.8}{7.8}\selectfont
  },
  title/.style={font=\bfseries\fontsize{12}{14}\selectfont, text=white},
  major/.style={font=\bfseries\fontsize{8.7}{9.6}\selectfont, text=ink},
  minor/.style={font=\fontsize{5.75}{6.75}\selectfont, text=subtext},
  flow/.style={-{Stealth[length=3.5mm,width=3mm]}, line width=2.1pt},
  state link/.style={<->, >=Stealth, draw=linkgray, line width=1.05pt},
]

\path[panel, draw=inputblue, fill=inputwash]
  (0.02,1.23) rectangle (4.9,7.04);
\path[panel, draw=simedge, fill=simblue]
  (5.36,1.46) rectangle (14.58,6.81);
\path[panel, draw=outputgreen, fill=outputwash]
  (15.04,1.02) rectangle (20.43,7.23);

\node[section label, text=inputblue] at (2.46,7.45) {INPUTS};
\node[section label, text=controlgold] at (9.97,8.44) {CONTROL LAYERS};
\node[section label, text=outputgreen] at (17.74,7.64) {OUTPUTS};

\node[input card, anchor=center] (schedule) at (2.46,6.24) {};
\fill[inputblue] ($(schedule.north west)+(0,-.03)$)
  rectangle ($(schedule.south west)+(.12,.03)$);
\node[major, anchor=west] at ($(schedule.west)+(.20,.17)$)
  {Flight demand};
\node[minor, anchor=north west, text width=3.95cm] at ($(schedule.west)+(.20,.03)$)
  {Requested departure times, origins,\\destinations, and demand rate};

\node[input card, anchor=center] (airspace) at (2.46,4.84) {};
\fill[inputblue] ($(airspace.north west)+(0,-.03)$)
  rectangle ($(airspace.south west)+(.12,.03)$);
\node[major, anchor=west] at ($(airspace.west)+(.20,.17)$)
  {Airspace design};
\node[minor, anchor=north west, text width=3.95cm] at ($(airspace.west)+(.20,.03)$)
  {Point-to-point or structured routes,\\flight levels, and terminal procedures};

\node[input card, anchor=center] (resources) at (2.46,3.44) {};
\fill[inputblue] ($(resources.north west)+(0,-.03)$)
  rectangle ($(resources.south west)+(.12,.03)$);
\node[major, anchor=west] at ($(resources.west)+(.20,.17)$)
  {Vertiport resources};
\node[minor, anchor=north west, text width=3.95cm] at ($(resources.west)+(.20,.03)$)
  {FATOs, parking gates, and chargers;\\separate TLOFs in the TLOF variant};

\node[input card, anchor=center] (aircraft) at (2.46,2.04) {};
\fill[inputblue] ($(aircraft.north west)+(0,-.03)$)
  rectangle ($(aircraft.south west)+(.12,.03)$);
\node[major, anchor=west] at ($(aircraft.west)+(.20,.17)$)
  {eVTOL and power model};
\node[minor, anchor=north west, text width=3.95cm] at ($(aircraft.west)+(.20,.03)$)
  {Flight-dependent power, usable battery\\energy, and reserve threshold};

\node[control] (strategic) at (7.59,7.64) {Strategic conflict management};
\node[control] (tactical)  at (12.36,7.64) {Tactical separation};

\draw[-{Stealth[length=3.2mm,width=2.8mm]}, draw=controlgold, line width=0.8pt]
  (strategic.south) -- (7.59,6.84);
\draw[-{Stealth[length=3.2mm,width=2.8mm]}, draw=controlgold, line width=0.8pt]
  (tactical.south) -- (12.36,6.84);

\node[title] (node1) at (9.98,6.24) {Energy-Coupled Traffic Simulation};

\node[state, minimum width=3.02cm, minimum height=33pt, text width=91pt]
  (flight) at (7.29,5.34)
  {Flight and trajectory state\\phase, position, speed};

\node[state, minimum width=3.00cm, minimum height=1.18cm, text width=103pt]
  (portstate) at (12.57,5.33)
  {Vertiport resource state\\facility availability\\and waiting flights};

\node[state, fill=clockblue, minimum width=3.02cm, text width=100pt, font=\bfseries\fontsize{7.8}{9.1}\selectfont]
  (clock) at (9.98,3.89)
  {\mbox{Shared simulation time}\\and state updates};

\node[state, draw=controlgold, minimum width=3.02cm, text width=88pt, minimum height=32pt]
  (conflict) at (7.23,2.33)
  {Predicted conflicts\\and tactical maneuvers};

\node[state, draw=outputgreen!65, minimum width=3.02cm, minimum height=34pt, text width=100pt]
  (energy) at (12.52,2.35)
  {Energy state\\electrical power and SoC};

\draw[state link] (flight.south) -- (clock.north west);
\draw[state link] (portstate.south) -- (clock.north east);
\draw[state link] (conflict.north) -- (clock.south west);
\draw[state link] (energy.north) -- (clock.south east);

\node[output card] (executed) at (17.74,6.35) {};
\fill[outputgreen] ($(executed.north west)+(0,-.03)$)
  rectangle ($(executed.south west)+(.13,.03)$);
\node[major, anchor=west] at ($(executed.west)+(.22,.15)$) {Flight completion and delay};
\node[minor, anchor=west] at ($(executed.west)+(.22,-.19)$)
  {Completed flights, departure and arrival times};

\node[output card] (capacity) at (17.74,5.16) {};
\fill[outputgreen] ($(capacity.north west)+(0,-.03)$)
  rectangle ($(capacity.south west)+(.13,.03)$);
\node[major, anchor=west] at ($(capacity.west)+(.22,.15)$) {Vertiport facility use};
\node[minor, anchor=west] at ($(capacity.west)+(.22,-.19)$)
  {FATO, TLOF, and parking-gate occupancy};

\node[output card] (separation) at (17.74,3.97) {};
\fill[outputgreen] ($(separation.north west)+(0,-.03)$)
  rectangle ($(separation.south west)+(.13,.03)$);
\node[major, anchor=west] at ($(separation.west)+(.22,.15)$) {Separation violations};
\node[minor, anchor=west] at ($(separation.west)+(.22,-.19)$)
  {Distinct LoS pairs, flight phases, and locations};

\node[output card] (power) at (17.74,2.78) {};
\fill[outputgreen] ($(power.north west)+(0,-.03)$)
  rectangle ($(power.south west)+(.13,.03)$);
\node[major, font=\bfseries\fontsize{8.1}{9}\selectfont, anchor=west]
  at ($(power.west)+(.22,.15)$)
  {Flight energy and arrival reserves};
\node[minor, anchor=west] at ($(power.west)+(.22,-.19)$)
  {Energy consumed, arrival SoC, reserve margin};

\node[output card] (bottleneck) at (17.74,1.59) {};
\fill[outputgreen] ($(bottleneck.north west)+(0,-.03)$)
  rectangle ($(bottleneck.south west)+(.13,.03)$);
\node[major, anchor=west] at ($(bottleneck.west)+(.22,.15)$) {Holding and reserve exposure};
\node[minor, font=\fontsize{5.2}{6.1}\selectfont, anchor=west]
  at ($(bottleneck.west)+(.22,-.19)$)
  {Holding duration and flights reaching reserve};

\draw[flow, draw=inputblue, line width=0.8pt] (4.90,4.08) -- (5.35,4.08);
\draw[flow, draw=outputgreen, line width=0.8pt] (14.58,4.08) -- (15.02,4.08);

\path[use as bounding box] (-.08,.90) rectangle (20.50,8.55);

\end{tikzpicture}
  }
  \caption{eRAM Simulation Architecture. Flight trajectories, battery energy, terminal procedures, and vertiport resource availability are updated at each time step. Recorded quantities include completed flights, delays, separation violations, and arrival reserves. The TLOF variant additionally tracks touchdown and liftoff area occupancy.}
  \label{fig:framework_overview}
\end{figure}

The simulation takes a set of flight requests, an airspace design, and vertiport operating parameters as inputs.
Each request specifies an origin, a destination, and a requested departure time. 
We then track each eVTOL's position, velocity, flight phase, and battery SoC at fixed time steps.  
We also track vertiport resource availability and the flights awaiting departure or landing.
Fig.~\ref{fig:framework_overview} summarizes these inputs, the interacting simulation components, and outputs.

For each flight awaiting departure, we first check whether the origin vertiport permits takeoff. 
These checks account for the availability of a final approach and takeoff area (FATO) and, if applicable, a touchdown and lift-off area (TLOF), the required spacing between departures, and whether approaching traffic prevents departure. 
When these conditions are satisfied, the selected strategic conflict-management algorithm determines whether the flight may depart.
A flight can therefore accumulate ground delay while waiting for either the vertiport restrictions or the strategic departure criteria to be satisfied.

For airborne flights, the terminal procedure guides departures toward their routes and arrivals toward their assigned holding positions.
It also determines when arrivals can leave holding and begin their approach.
The tactical deconfliction algorithm also evaluates predicted conflicts and proposes maneuvers for encounters eligible for resolution.
The issued tactical maneuver commands are checked against the aircraft performance limits.
When enabled, a tactical energy reserve check evaluates whether
sufficient energy would remain to complete the flight with the
required reserve upon executing the tactical command.

As traffic evolves in simulation,
power is computed and integrated to estimate the energy consumption, and therefore update SoC.
Ground turnaround and charging are also updated during each time step.
Terminal routing, holding, and tactical maneuvers thus affect arrival reserves through the distance flown, time spent airborne, and power required along the trajectory.
The following subsection describes the power formulation used to calculate this consumption.

\subsection{Full-Envelope eVTOL Power Model}
\label{sec:full_power_model}

\begin{figure}[ht]
  \centering
  \resizebox{\textwidth}{!}{
  \input{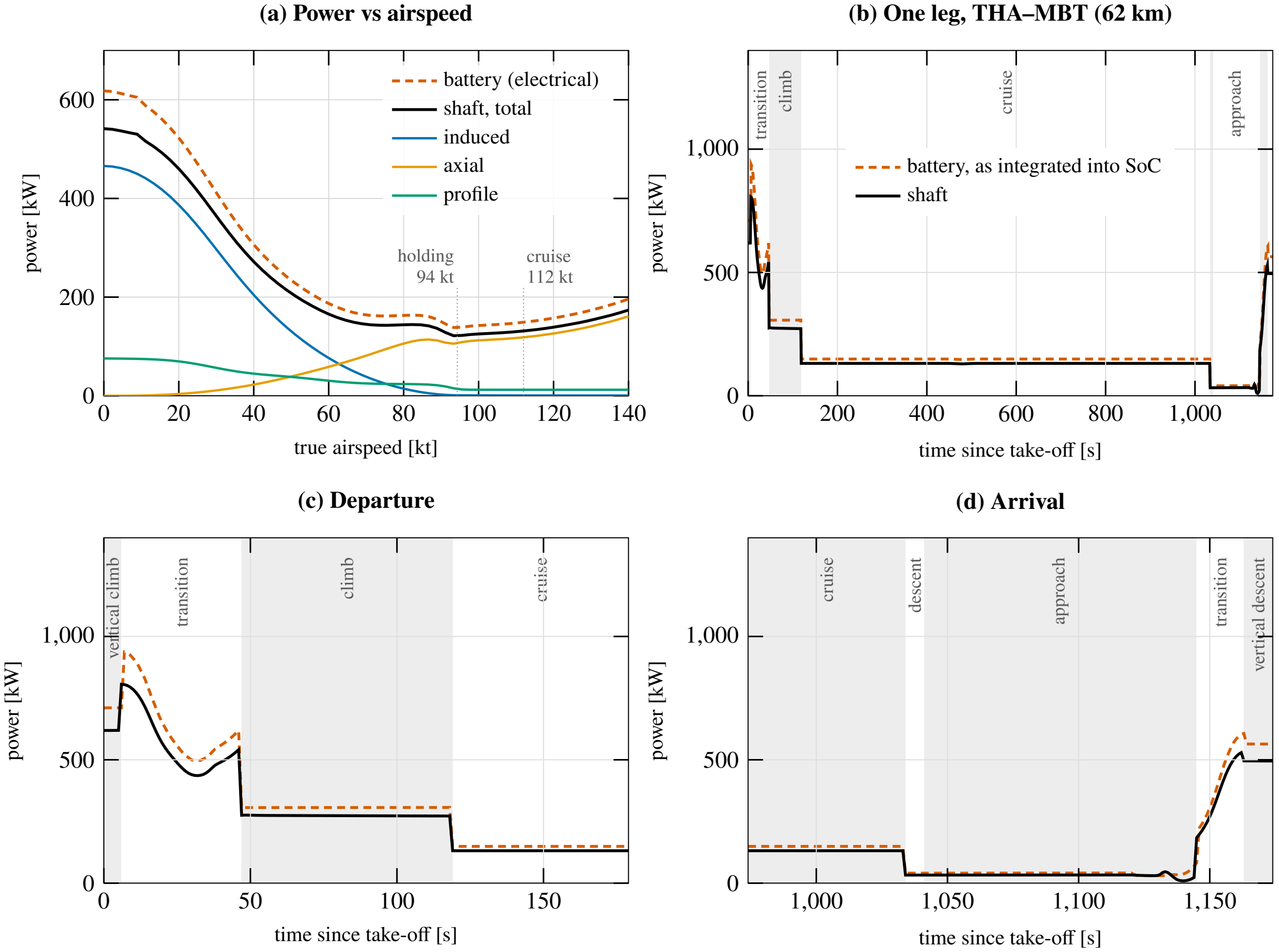}
  }
  \caption{Power predictions for the calibrated reference aircraft. (a) Power contributions during steady level flight at 600 m altitude, 2403 kg mass, and SoC 0.6, including the mechanical-efficiency correction. (b) Power history for an unimpeded 61.8 km THA--MBT flight with initial SoC 0.90 and no wind. Panels (c) and (d) expand departure and arrival. This illustrative flight uses the reference battery and a 1 s time step, without the coordinated terminal procedure, and consumes 58.01 kWh.}
  \label{fig:power}
\end{figure}

We propose a physics-based power model for a representative Joby S4-class tilt-rotor eVTOL. 
The power model covers vertical takeoff, transition, wing-borne flight, descent, deceleration, and vertical landing.
Aerodynamic force balance determines the required rotor thrust, from which induced, axial, and blade-profile power are calculated.
Accounting for propulsion and battery losses then gives the electrical power and energy consumed along the flight trajectory.
This formulation captures how terminal routing, holding, and tactical maneuvers affect energy consumption through changes in flight duration, speed, altitude, and bank angle.
Fig.~\ref{fig:power} illustrates the power contributions across airspeeds and their variation during a complete flight. 

For each flight condition, specified by altitude, horizontal airspeed, climb or descent rate, horizontal acceleration, and bank angle, we first determine the required wing lift and rotor thrust. 
Wing lift depends on airspeed and atmospheric density and is limited by the maximum lift coefficient before stall. 
Rotor thrust supplements wing lift and provides the forward force required to overcome drag and produce the commanded acceleration.

Consider an eVTOL accelerating from hover into level cruise.
In hover, the wing produces negligible lift, so upward rotor thrust balances the aircraft's weight and the additional downward force caused by rotor airflow over the wing.
As forward speed increases, wing lift increases and the required upward component of rotor thrust decreases.
The rotor thrust direction tilts forward to provide propulsion.
Once the wing carries the aircraft's weight in steady level cruise, rotor thrust primarily balances aerodynamic drag.
We then model how wing lift, rotor thrust, and rotor tilt change as the aircraft accelerates through transition.

Wing lift and airframe drag follow the standard coefficient relations~\cite{Anderson2017}. We use an effective dynamic pressure to represent the transition from vertical to forward flight:
\begin{equation}
L_w=qSC_L,
\qquad
D=qS\left(C_{D,p}+k_iC_L^2\right),
\qquad
q=\frac{1}{2}\rho\left(V^2+w^2-w_n^2\right).
\label{eq:wing_forces}
\end{equation}
Here, $L_w$ is wing lift, $D$ is airframe drag, $q$ is the effective dynamic pressure, $\rho$ is air density, $V$ is horizontal
airspeed, $w$ is vertical velocity, positive upward, and $S$ is wing reference
area. 
The term $w_n$, defined below, removes the part of the vertical motion that meets the wing broadside in rotor-borne flight. In wing-borne flight
$w_n$ vanishes and $q$ is the dynamic pressure of the total airspeed.
The coefficients $C_L$ and $C_{D,p}$ represent wing lift and parasite drag, respectively. 
The induced-drag factor is $k_i=1/(\pi e\, AR)$, where $e$ is the span efficiency factor and $AR$ is the wing aspect ratio \cite{anderson1999performance}.

During hover and vertical flight, forward airspeed is near zero, so wing lift is negligible and rotor thrust supports the aircraft. 
Once the aircraft accelerates into wing-borne flight, increasing dynamic pressure allows the wing to carry more of the required load.
Because the wing lift coefficient is physically capped by a maximum value, especially at low airspeed near stall, rotor thrust supplies the remaining lift during transition from vertical flight to wing-borne cruise.
During deceleration toward landing, this process reverses.
Moreover, in banked holding turns, the increased load factor raises the required lift and induced drag.

The parasite-drag coefficient accounts for the wing, tail, fuselage, landing gear, and rotor nacelles. 
Changes in nacelle orientation and flap deployment affect this contribution during transition. 
We represent these changes by smoothly blending transition and cruise drag coefficients with airspeed:
\begin{equation}
C_{D,p} = c_D\left[
(1-w_c)C_{D,p}^{\mathrm{tr}}
+w_c C_{D,p}^{\mathrm{cr}}
\right].
\label{eq:drag_blend}
\end{equation}
Here, $C_{D,p}^{\mathrm{tr}}$ and $C_{D,p}^{\mathrm{cr}}$ are the transition and cruise parasite-drag coefficients, $w_c$ is a smooth speed-dependent cruise weight, with a value between zero and one, and $c_D$ is the parasite-drag calibration multiplier.
This drag coefficient describes resistance to forward motion. The rotor airflow over the wing adds a downward load, while vertical motion produces an additional aerodynamic force.
These effects are included separately when calculating the required rotor thrust.
At low forward speeds, the transition drag coefficient dominates. 
As airspeed increases, the cruise drag contribution receives greater weight. 
The same speed-dependent relation is used during acceleration and deceleration.
Vertical climb and descent also include a separate contribution associated with airflow normal to the wing.

Wing lift and aerodynamic drag determine the rotor thrust required for the specified flight condition. 
We resolve the forces in earth axes, with $x$ horizontal along the flight direction and $z$ upward, because the simulation
advances each eVTOL with a horizontal airspeed $V$ and a vertical velocity $w$.
The flight-path angle is $\gamma=\operatorname{atan2}(w,V)$. 
Lift acts normal to the velocity and drag opposes it, so the thrust components are
\begin{equation}
T_x=\max\!\left(ma+D\cos\gamma+L_w\sin\gamma,\,0.15D\right),
\qquad
T_z=\max\!\left(W_e-L_w\cos\gamma+D\sin\gamma+D_v,\,0\right).
\label{eq:thrust_components}
\end{equation}
Here, $m$ is aircraft mass, $a$ is the prescribed horizontal acceleration, $g$ is gravitational acceleration, and
$W_e=n\,mg\,(1+0.06\,w_h)$ is the weight to be supported, including the load factor $n=1/\cos\phi$ at bank angle $\phi$ and the rotor download on the wing in rotor-borne flight. 
The speed-dependent hover weight $w_h$ is defined in Appendix~\ref{app:parameters}. 
Wing lift is limited by $C_{L,\max}$ and does not exceed $W_e\cos\gamma$.

For the vertical-motion drag calculation, we approximate the wing as horizontal in rotor-borne flight. Vertical motion then produces airflow normal to its surface. We treat the vertical velocity $w_n=(1-\chi)w$ in this way, where $\chi$ is the hover-to-cruise blend variable of
Appendix~\ref{app:parameters}. The signed vertical-drag term is
\begin{equation}
D_v=\frac{1}{2}\rho\,w_n\lvert w_n\rvert\,S\,C_{D,v},
\qquad C_{D,v}=1.35,
\label{eq:vertical_drag}
\end{equation}
The corresponding aerodynamic force is $-D_v$ along the vertical axis. It opposes vertical motion, increasing the required upward thrust in climb and reducing it in descent. As flight becomes wing-borne, $w_n$ approaches zero and the full airspeed enters the lift and drag calculation. Combining the components gives the
total thrust and its angle from the horizontal:
\begin{equation}
T=\sqrt{T_x^2+T_z^2},
\qquad
\theta=\operatorname{atan2}(T_z,T_x).
\label{eq:thrust_orientation}
\end{equation}
The forward component is bounded below by 15\% of the drag, which prevents reverse thrust during descent and deceleration, and the upward component is non-negative, so $\theta$ lies between $0$ and $\pi/2$. Nacelle tilt affects the
parasite drag, which changes the required thrust. 
We therefore update drag,
thrust, and tilt by damped fixed-point iteration until the tilt angle changes by less than $10^{-4}$~rad. 
Because $\theta$ is measured from the horizontal and $V$ and $w$ are the horizontal and vertical airspeed components, the rotor inflow below uses the same frame as this force balance. 
In steady level flight ($w=0$, $a=0$), horizontal rotor thrust balances drag, while wing lift and upward rotor thrust together balance the effective weight $W_e$.

To calculate the power required to produce this thrust, we first determine the airflow relative to the rotor disks. 
The rotor tilt angle sets how forward and vertical aircraft motion contribute to airflow along the thrust axis and within the disk plane:
\begin{equation}
V_{\parallel}=V\cos\theta+w\sin\theta,
\qquad
V_{\perp}=\left|V\sin\theta-w\cos\theta\right|.
\label{eq:rotor_inflow}
\end{equation}
Here, $V$ is horizontal airspeed, $w$ is vertical velocity, positive upward, and $\theta$ is the thrust-vector angle measured from the horizontal. 
The components $V_{\parallel}$ and $V_\perp$ describe axial and in-plane airflow, respectively. 
With upward-pointing rotors and negligible forward speed, axial airflow is approximately the vertical velocity. 
It is positive during climb and negative during descent.
In level wing-borne cruise, the rotors point approximately forward, so axial airflow approaches forward airspeed.
During transition, both airflow components contribute.

The rotors also accelerate air through their disks to generate thrust. 
This additional airflow is represented by the induced velocity $v_i$. 
Assuming equal thrust across the rotors, we estimate $v_i$ using momentum theory \cite{Leishman2006, Johnson2013} with
\begin{equation}
v_i=
\frac{T_r}
{2\rho A_r
\sqrt{V_{\perp}^{2}+(V_{\parallel}+v_i)^2}},
\qquad
T_r=\frac{T}{N}.
\label{eq:induced_velocity}
\end{equation}
Here, $T_r$ is thrust per rotor, $T$ is total rotor thrust, $N$ is the number of rotors, $\rho$ is air density, and $A_r=\pi R^2$ is the disk area of a rotor with radius $R$.
Because $v_i$ appears on both sides, this relation is solved iteratively.
In stationary hover, both freestream components vanish, and the relation reduces to $v_i=\sqrt{T_r/(2\rho A_r)}$. 
In the other flight phases, induced velocity is recalculated using the corresponding axial and in-plane airflow.

The required thrust, induced velocity, and axial airflow then determine the induced and axial power contributions:
\begin{equation}
P_{\mathrm{ind}}=\kappa T v_i,
\qquad
P_{\mathrm{ax}}=\frac{T V_{\parallel}}{\eta_p}.
\label{eq:induced_axial_power}
\end{equation}
Here, $P_{\mathrm{ind}}$ is induced power, $\kappa$ is an induced-power correction factor, $P_{\mathrm{ax}}$ is the modeled axial-power contribution, and $\eta_p$ is a propulsive-efficiency factor that varies with advance ratio.
Induced power accounts for the wake required to produce thrust.
Axial power accounts for work along the thrust direction, including forward propulsion and vertical climb.
The axial-power contribution vanishes in stationary hover, although induced and blade-profile power remain positive. 
It increases during vertical climb and accounts for forward propulsive work during cruise.
During descent, negative axial airflow can reduce this contribution.

In addition to induced and axial power, rotating blades require power to overcome their aerodynamic drag. 
Following the blade-element basis for profile power \cite{Leishman2006}, we represent its dependence on rotor speed, blade loading, and in-plane airflow as:
\begin{equation}
P_{\mathrm{prof}} = N\frac{\sigma C_{d,\mathrm{eff}}}{8}
\left(1+k_{\mu}\mu^2\right)
\rho A_r(\Omega R)^3,
\label{eq:profile_power}
\end{equation}
where $P_{\mathrm{prof}}$ is total profile power summed over all rotors, $\sigma$ is rotor solidity, and $\Omega$ is rotor angular speed. The effective blade-drag coefficient $C_{d,\mathrm{eff}}$ accounts for blade loading, while $k_{\mu}$ controls the increase in profile power with in-plane advance ratio $\mu$. 
We express these loading and airflow effects as
\begin{equation}
C_{d,\mathrm{eff}} = C_{d,0}
\left[1+k_L\left(\frac{C_T}{\sigma}\right)^2\right],
\qquad
C_T=\frac{T_r}{\rho A_r(\Omega R)^2}, \qquad
\mu=\frac{V_{\perp}}{\Omega R}.
\label{eq:profile_coefficients}
\end{equation}
Here, $C_{d,0}$ is the baseline blade-drag coefficient, $k_L$ controls its increase with blade loading, and $C_T$ is the rotor thrust coefficient.
The blade-loading correction and its coefficients are adopted modeling choices, with their values specified in Appendix~\ref{app:parameters}.
The ratio $C_T/\sigma$ measures thrust loading relative to blade area, while $\mu$ compares in-plane airspeed with blade-tip speed.
Blade-profile power remains present in hover because the blades continue rotating when the aircraft is stationary.
During transition, changes in rotor speed, thrust loading, and in-plane airflow modify this contribution.
We define a smooth rotor-speed schedule that decreases from hover to cruise.
The scheduled speed is increased when needed to satisfy the blade-loading and advance-ratio limits, subject to the maximum rotor speed.
Appendix~\ref{app:power_implementation} specifies the blending functions, rotor-speed schedule, and numerical limits.

The three power (induced, profile and axial) contributions are then combined to calculate total shaft power:
\begin{equation}
P_{\mathrm{shaft}} = \frac{P_{\mathrm{ind}} + P_{\mathrm{ax}}+P_{\mathrm{prof}}}
{\eta_{\mathrm{mech}}}.
\label{eq:shaft_power}
\end{equation}
Here, $P_{\mathrm{shaft}}$ is the mechanical power required at the rotor shafts, and $\eta_{\mathrm{mech}}$ is the efficiency factor applied to account for additional losses.
Near stationary hover, a figure of merit sets a lower bound on shaft power relative to ideal hover power.
By definition, the figure of merit relates ideal hover power to actual shaft power \cite{Leishman2006}.
The resulting thrust and shaft-power requirements are checked against the available and modeled propulsion limits.

Shaft power is then converted into electrical power, accounting for motor and controller losses and auxiliary equipment. 
\begin{equation}
P_{\mathrm{load}} =
\frac{P_{\mathrm{shaft}}}
{\eta_{\mathrm{motor}}\eta_{\mathrm{controller}}} + P_{\mathrm{aux}}.
\label{eq:electrical_load}
\end{equation}
Here, $P_{\mathrm{load}}$ is the electrical load supplied by the battery, $\eta_{\mathrm{motor}}$ and
$\eta_{\mathrm{controller}}$ are the motor and controller
efficiencies, and $P_{\mathrm{aux}}$ is the auxiliary electrical load.

Delivering this load produces additional losses within the battery. 
We represent these losses using an SoC-dependent open-circuit voltage and a constant internal resistance:
\begin{equation}
P_{\mathrm{load}} = (V_{\mathrm{oc}}-IR_b)I,
\qquad P_{\mathrm{battery}} = V_{\mathrm{oc}}I.
\label{eq:battery_power}
\end{equation}
Here, $V_{\mathrm{oc}}$ is the pack open-circuit voltage, $I$ is battery current, and $R_b$ is the lumped pack resistance.
We adopt $V_{\mathrm{oc}}(s)=800(0.94+0.14s)$~V and $R_b=0.045~\Omega$, where $s$ is the remaining fraction of usable battery energy.
These are battery-model assumptions and have not been identified from measurements of the Joby aircraft.
For a feasible electrical load, the first relation determines the current, and the second gives the rate of stored-energy consumption.
Battery power exceeds the supplied electrical load by the resistive loss $I^2R_b$.
Appendix~\ref{app:battery_parameterization} specifies the current solution and its feasibility condition.

Battery power is integrated over time to update SoC:
\begin{equation}
s_{k+1} = s_k -
\frac{P_{\mathrm{battery},k}\Delta t}
{E_{\mathrm{usable}}}.
\label{eq:soc_update}
\end{equation}
Here, $s_k$ is the remaining fraction of usable battery energy at time step $k$, $P_{\mathrm{battery},k}$ is battery power during that step, $\Delta t$ is the integration time step, and $E_{\mathrm{usable}}$ is usable battery energy. 
Applying this calculation throughout the flight gives the energy consumed in each flight phase and the reserve remaining at arrival.

Joby Aviation reports a range of up to 100 miles (about 161 km) plus energy reserves~\cite{joby2023edwards}.
This distance was the target used in the earlier range calibration, which selected the parasite-drag multiplier $c_D=1.091$.
We retain this multiplier because the corrected force balance leaves level-flight power unchanged.
With the reference battery, full payload, and the reserve defined below, the modeled range is 129~km from full charge and 105~km from 90\% charge.
The current configuration therefore does not reproduce the earlier range target, and that calibration does not independently validate the power predicted for each flight phase.
However, we can qualitatively assess the power curves illustrated in Fig.\ref{fig:power}.

To examine traffic management over longer regional missions, we adopt a prospective battery with higher cell-specific energy. This extends the range of missions available for study beyond those supported by the reference battery.
Joby reports cell and pack specific energies of 288 and 235~Wh/kg, respectively~\cite{joby2023battery}.
We select 450~Wh/kg at cell level, consistent with the commercially available silicon-anode cells reported by Amprius~\cite{amprius2023battery}.
At unchanged cell mass and cell-to-pack mass ratio, this increases nominal battery energy from 198 to 309.4~kWh and usable energy from 168.3 to 263.0~kWh.
Vehicle mass, aerodynamics, propulsion parameters, and maximum battery power remain fixed, so the scenario represents increased energy storage without an assumed increase in power capability.

The cruise reserve is held above the 10\% floor of usable energy at which the simulation terminates normal flight.
We select 20 minutes of cruise, motivated by VFR reserve provisions~\cite{faa135209,faa194306}.
At the modeled cruise battery power of 149.0~kW at the nominal cruise condition, this requires 49.7~kWh above the floor, giving reserve thresholds of SoC 0.289 
With this reserve and full payload, the scenario aircraft reaches 211~km from 90\% charge.

Higher cell specific energy motivates this prospective scenario, but does not establish a complete pack with the assumed performance.
Practical eVTOL batteries must also meet power, charging, life-cycle, and safety requirements~\cite{yang2021joule,viswanathan2022nature}.
The adopted vehicle parameters and correction factors are listed in Appendix~\ref{app:parameters}.

For use in the traffic simulation, the calibrated power model is evaluated in advance over the relevant flight conditions. 
Wing-borne power is tabulated over airspeed, altitude, and bank angle. 


Integrating the instantaneous power throughout each flight provides the energy consumed from takeoff to landing.
Terminal routing and holding determine part of the distance and time flown, while tactical maneuvers can alter both power demand and progress toward the destination.
Arrival battery reserves therefore depend on operational strategies for traffic management and the aircraft's power requirements.
The following subsection describes the vertiport and terminal procedures that govern departure, holding, and approach.

\subsection{Vertiport and Terminal Operations}
\label{sec:terminal_operations}

The terminal arrival and departure procedure coordinates arrival entry, holding, final approach, and departure routing near each vertiport. 
We refer to this combined set of rules as the terminal procedure.
These rules determine the terminal trajectories used to estimate flight energy consumption.
Waiting before takeoff contributes to ground delay, while terminal routing and waiting to land consume additional battery energy.
Fig.~\ref{fig:vertiport_operations} summarizes the modeled use of vertiport facilities. Fig.~\ref{fig:procedure} shows the terminal flight paths in (a) plan view and (b) vertical profile, with matching numbered markers identifying the arrival and departure stages.

The vertiport configuration distinguishes final approach and takeoff areas (FATOs), touchdown and liftoff areas (TLOFs), and parking areas, following the terminology of FAA Engineering Brief 105A~\cite{FAA_EB105A_2024}.
Parking gates accommodate passenger handling and charging.
In the default configuration, FATO availability controls access for approach, landing, and takeoff.
An ordinary arrival requires an available FATO and parking gate before beginning its approach. 
Its assigned FATO remains unavailable throughout the approach and for a prescribed time interval after touchdown.
A departure occupies its assigned FATO for a prescribed interval after takeoff.
These occupancy intervals are simulation assumptions.

The terminal procedure connects incoming routes to a shared final approach course through a holding pattern.
An initial approach fix (IAF) lies 4 km from each vertiport and is crossed at 160 m above ground level (AGL). 
Both FATOs use the same final approach course, so approaching eVTOLs follow one another along this course. 
The holding pattern lies beside it and provides defined entry and exit paths. 

Each holding eVTOL is assigned a position that moves around
the pattern at the prescribed holding speed.
Eleven positions are distributed around each holding flight level, approximately 904 m apart along the flight path.
The primary holding level is at 300 m AGL.
An overflow level at 437 m is used when an arrival cannot be assigned a reachable position on the lower level.
An eVTOL on the upper level descends into the corresponding lower position when it becomes available, subject to the procedure's descent restrictions.

An arrival enters the terminal procedure within 16 km of its destination, after clearing its origin's departure area. 
It is assigned a holding position and an entry point according to its incoming direction.
The two entry points lead into the inbound and outbound straight legs of the pattern.
The arrival follows a path around the protected holding area and adjusts its speed to join its assigned position.
Arrivals using the same entry point are also spaced in time. 
The geometry and timing parameters are listed in Appendix~\ref{app:parameters}.

Once established in the lower holding level, an eVTOL can leave the pattern from its inbound straight leg toward the IAF.
This leg defines the exit window.
Approach clearance requires an available FATO and parking gate, together with sufficient spacing from approaching and departing traffic.
Each preceding arrival must be predicted to land before the following eVTOL comes within 660 m of the vertiport.
Departing traffic must also clear the prescribed proximity region before the next arrival enters it.
An eVTOL that cannot satisfy these conditions continues around the holding pattern.
Ordinary approach release therefore follows the order in which eVTOLs reach the exit window.

Departures initially fly perpendicular to the final approach course, away from the holding pattern.
They remain below 163 m AGL within 4 km of the vertiport.
After the initial departure leg, they proceed toward their route when the connecting path clears the holding pattern and final approach course, or sufficient vertical separation has been established.
When a direct connection is obstructed, the departure follows an additional path behind the vertiport.
Takeoff is allowed only when the departure is predicted to clear the 1.5 km proximity region before an approaching eVTOL enters it.
Thus, approaching traffic can delay departures even when a FATO is available.

Reaching the reserve threshold while holding on the lower flight level triggers landing priority.
Other approach releases and departures at that vertiport are suspended while the priority arrival awaits release.
It leaves at its next passage through the exit window once a FATO is available.

After landing, an eVTOL occupies a parking gate during passenger disembarkation, charging, boarding, and preflight preparation.
Boarding can overlap charging, and each gate has a charger.
The parking gate becomes available when turnaround is complete.

Another vertiport configuration uses TLOFs as an additional resource. 
We call it the TLOF variant, and it is shown in Fig.~\ref{fig:vertiport_operations}.
In that configuration, a departure requires a free TLOF and a clear FATO, together with the additional terminal departure checks.
The departure occupies its TLOF for a prescribed interval after liftoff but imposes no departure FATO occupancy interval.
Arrivals, on the other hand, still follow the default FATO requirements and additionally require a free TLOF before approach clearance.
The landing aircraft then occupy the TLOF for a prescribed interval after touchdown.
Section~\ref{sec:experimental_design} further specifies the vertiport facility counts, including FATO and TLOF occupancy requirements for experimentation.

These procedures coordinate traffic near each vertiport.
Departure release must also account for traffic along the planned route and the destination's ability to accommodate another inbound flight.
The strategic conflict-management strategies described next apply these additional restrictions before takeoff.

\subsection{Strategic Conflict Management}
\label{sec:strategic_conflict_management}

\begin{figure}[ht]
  \centering
  \resizebox{\textwidth}{!}{

\usetikzlibrary{arrows.meta,positioning,shapes.geometric,fit,backgrounds,calc}

\definecolor{methodblue}{HTML}{3E6F95}
\definecolor{methodgold}{HTML}{C98212}
\definecolor{methodviolet}{HTML}{75589A}
\definecolor{ink}{HTML}{243443}
\definecolor{muted}{HTML}{667684}
\definecolor{holdorange}{HTML}{D88B1F}
\definecolor{releasegreen}{HTML}{167253}

\begin{tikzpicture}[
  font=\sffamily,
  >={Stealth[length=2mm,width=1.7mm]},
  process/.style={draw=black!45, fill=white, rounded corners=1.5mm,
               minimum width=38mm, minimum height=10mm, text width=35mm,
               align=center, font=\footnotesize},
  equation/.style={process, minimum width=43mm, text width=40mm,
                   font=\footnotesize},
  decision/.style={diamond, draw=black!45, fill=white, aspect=2.4,
                   inner sep=.45mm, text width=27mm,
                   align=center, font=\footnotesize\bfseries},
  release/.style={process, fill=releasegreen!12, draw=releasegreen,
                  font=\footnotesize\bfseries},
  hold/.style={process, fill=orange!8, draw=holdorange, text width=25mm,
               minimum width=29mm, font=\footnotesize\bfseries},
  arrow/.style={-{Stealth}, thick, draw=ink!65},
  loop/.style={-{Stealth}, thick, draw=holdorange},
  heading/.style={font=\large\bfseries, align=center, text width=46mm},
  code/.style={font=\scriptsize\bfseries},
  caption/.style={font=\scriptsize, text=muted, align=center, text width=42mm},
]

\node[heading, text=methodblue] (h1) {1. State-Based\\Departure Release};
\node[code, text=methodblue, below=.5mm of h1] (c1) {\texttt{sdr}};
\node[process, draw=methodblue, below=4mm of c1] (a0) {eligible flight};
\node[process, draw=methodblue, below=3mm of a0] (a1)
  {count occupied gates\\and committed arrivals};
\node[process, draw=methodblue, below=3mm of a1] (a2)
  {count aircraft on the\\assigned corridor};
\node[decision, draw=methodblue, fill=methodblue!7, below=4mm of a2] (a3)
  {below thresholds?};
\node[release, below=7mm of a3] (a4) {release departure};
\draw[arrow] (a0)--(a1); \draw[arrow] (a1)--(a2); \draw[arrow] (a2)--(a3);
\draw[arrow] (a3)--node[left,font=\scriptsize\bfseries]{yes}(a4);
\draw[loop] (a3.west) to[out=133, in=218, looseness=1.45]
  node[left, font=\scriptsize\bfseries, align=justify, pos=0.66] (alabel)
  {no: retain\\and re-evaluate}
  (a1.west);

\begin{scope}[xshift=57mm]
\node[heading, text=methodgold] (h2) {2. Capacity-Derived\\RBS Slot Scheduling};
\node[code, text=methodgold, below=.5mm of h2] (c2) {\texttt{cd-rbs} (default)};
\node[process, draw=methodgold, below=4mm of c2] (b0)
  {compute FATO, gate-turnaround,\\and charger rates};
\node[process, draw=methodgold, fill=methodgold!7, below=3mm of b0] (b1)
  {$\mu=\min(\mu_F,\mu_G,\mu_C)$\\[1mm]
   $\Delta t=s_{\rm slot}/\mu+u$};
\node[process, draw=methodgold, below=3mm of b1] (b2)
  {group by destination;\\order by original STA};
\node[equation, draw=methodgold, fill=methodgold!7, below=3mm of b2] (b3)
  {\resizebox{38mm}{!}{$RTA_i=\max\!\left(STA_i,RTA_{i-1}+\Delta t\right)$}};
\node[process, draw=methodgold, below=3mm of b3] (b4)
  {$CTD_i=RTA_i-T_i^{\rm nom}$};
\node[release, below=3mm of b4] (b5)
  {hold until CTD; then release};
\draw[arrow] (b0)--(b1); \draw[arrow] (b1)--(b2); \draw[arrow] (b2)--(b3);
\draw[arrow] (b3)--(b4); \draw[arrow] (b4)--(b5);
\end{scope}

\begin{scope}[xshift=114mm]
\node[heading, text=methodviolet] (h3) {3. Intersection\\ETA Reservation};
\node[code, text=methodviolet, below=.5mm of h3] (c3) {\texttt{ier}};
\node[process, draw=methodviolet, below=4mm of c3] (d0)
  {eligible flight and\\assigned route};
\node[process, draw=methodviolet, below=3mm of d0] (d1)
  {apply SDR destination\\and traffic limits};
\node[process, draw=methodviolet, below=3mm of d1] (d2)
  {identify shared merge\\and crossing points};
\node[process, draw=methodviolet, below=3mm of d2] (d3)
  {predict ETA at those points and derive\\the required time gap};
\node[decision, draw=methodviolet, fill=methodviolet!7, below=4mm of d3] (d4)
  {separated from all\\reserved ETAs?};
\node[release, below=7mm of d4] (d5)
  {reserve ETAs and release};
\draw[arrow] (d0)--(d1); \draw[arrow] (d1)--(d2); \draw[arrow] (d2)--(d3);
\draw[arrow] (d3)--(d4);
\draw[arrow] (d4)--node[left,font=\scriptsize\bfseries]{yes}(d5);
\draw[loop] (d4.east) to[out=42, in=342, looseness=1.45]
  node[right, font=\scriptsize\bfseries, align=left, pos=0.53] (dlabel)
  {no: retain\\and recompute}
  (d3.east);
\end{scope}

\begin{scope}[on background layer, xshift=-1pt]
  \node[fit=(h1)(a4)(alabel), fill=methodblue!6, draw=methodblue!45,
        rounded corners=3mm, inner sep=4mm] {};
  \node[fit=(h2)(b5), fill=methodgold!7, draw=methodgold!50,
        rounded corners=3mm, inner sep=4mm] {};
  \node[fit=(h3)(d5)(dlabel), fill=methodviolet!6, draw=methodviolet!45,
        rounded corners=3mm, inner sep=4mm] {};
\end{scope}

\end{tikzpicture}
  }
  \caption{Strategic departure checks. SDR evaluates destination occupancy and traffic limits. CD-RBS assigns destination arrival times and derives departure times. IER supplements SDR with passage-time constraints at shared route locations. Every strategy also requires permission to depart from the origin vertiport.}
  \label{fig:strategic_methods}
\end{figure}
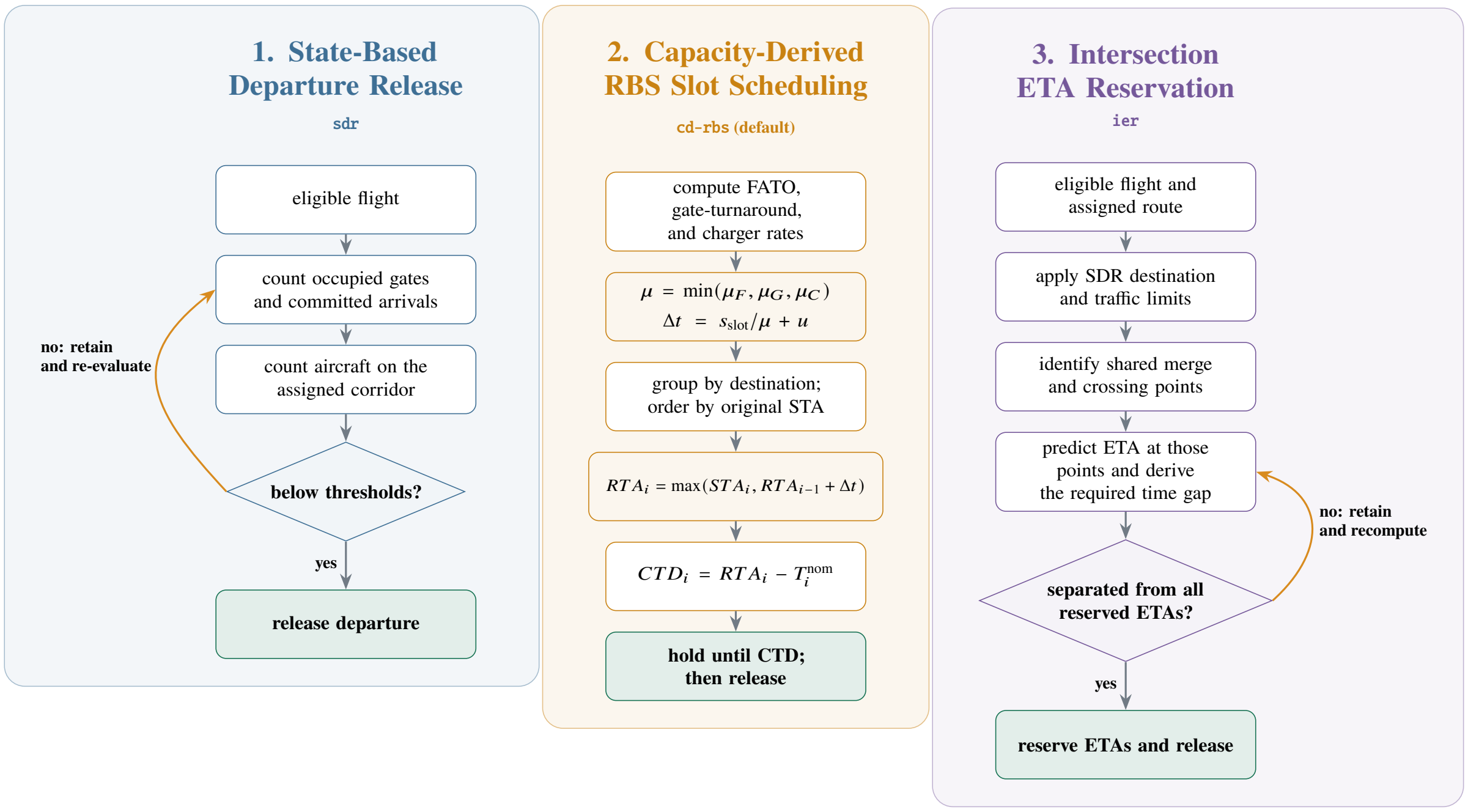

Strategic conflict management determines when a requested flight may depart after the origin vertiport permits takeoff.
The three strategies evaluated here use different information to make this decision. 
State-based departure release (SDR) checks current traffic and destination occupancy. 
Capacity-derived ration-by-schedule (CD-RBS) assigns destination arrival times from an estimated vertiport resource capacity. 
And intersection ETA reservation (IER) is a variant of SDR that adds time-spacing constraints at shared route locations. Note that ETA stands for estimated time of arrival.

As shown in Fig.~\ref{fig:strategic_methods}.1., SDR checks whether the destination can accommodate another inbound flight.
It counts occupied parking gates together with eVTOLs already airborne toward that destination. 
Departure is delayed when this overall count reaches a prescribed capacity threshold. 
SDR also checks the destination's arrival-queue capacity and the number of eVTOLs climbing, cruising, or descending at the assigned flight level.
These checks are repeated while the flight waits on the ground.

Capacity-derived ration-by-schedule (CD-RBS), in Fig.~\ref{fig:strategic_methods}.2., instead assigns each flight a nominal arrival time at its destination. 
The interval between successive arrival times is calculated from the estimated acceptance rates of the FATOs, parking gates, and chargers:
\begin{equation}
\Delta t_{\mathrm{RBS}} =
\frac{\lambda}
{\min(\mu_{\mathrm{FATO}},
      \mu_{\mathrm{gate}},
      \mu_{\mathrm{charger}})}
+\tau_u.
\label{eq:rbs_spacing}
\end{equation}
Here, $\Delta t_{\mathrm{RBS}}$ is the arrival-slot interval, $\lambda$ is a dimensionless spacing multiplier, and $\tau_u$ is an optional timing allowance.
The quantities $\mu_{\mathrm{FATO}}$, $\mu_{\mathrm{gate}}$, and $\mu_{\mathrm{charger}}$ are the estimated acceptance rates of the corresponding facilities, expressed in flights per unit time. 
The gate and charger rates use representative turnaround and charging
durations. The representative charge restores the mean planned energy of an
unimpeded flight over the feasible origin--destination pairs, 100~kWh under
the point-to-point design and 92~kWh under the structured-route design, to the
90\% departure target at 300~kW, with charging power reduced above 80\% SoC.
Gate occupancy, which includes this charge, is then the limiting resource, and
with $\lambda=1.3$ the arrival-slot interval is 275~s and 259~s, about 13 and
14 arrivals per hour at each vertiport.
These rates provide a scheduling estimate though they may not be precise measures of network throughput.
They describe vertiport resources and do not include the arrival rate imposed by the shared final approach course and holding-release rules.
Flights to each destination are ordered by their requested departure time plus estimated flight time.
Each receives the earliest arrival slot consistent with this order and the required spacing. 
The controlled departure time (CTD) is the assigned arrival time minus the estimated flight time.
In this implementation, flight time is estimated from direct origin--destination distance and nominal cruise speed. 
However, this estimate does not reproduce the complete simulated trajectory or its terminal delays.
A flight may depart once its controlled departure time has been reached and the destination arrival queue has room. 
The initial slot schedule is not continuously recomputed as airborne trajectories change.
Consequently, actual arrival times can differ from their assigned slots, and terminal holding can still occur.

Intersection ETA reservation (IER) adds predicted passage-time constraints to the SDR checks.
For each proposed departure, it estimates when the flight will reach shared locations along its route.
Departure is allowed only when these scheduled times are sufficiently separated from those already assigned to released flights. 
Once the flight departs, IER retains its predicted passage times for subsequent departure checks.

The shared routes and intersections depend on the airspace design, which we describe in Section \ref{sec:airspace_net_op_conditions} and illustrated in Fig. \ref{fig:network}. 
For the point-to-point design, IER considers interior crossings of direct tracks among the feasible origin--destination pairs.
For the structured routes design, it considers shared intermediate navigation fixes and vertiports where routes merge.
At an intersection, the required time spacing is
\begin{equation}
\Delta t_{\mathrm{cross}} = \frac{S}{v\cos(\psi/2)}+b.
\label{eq:ier_crossing}
\end{equation}
Here, $S$ is the lateral separation threshold, $v$ is the common nominal speed used in the timing calculation, $\psi$ is the angle between the tracks, and $b$ is an additional time buffer. The expression assumes straight tracks and equal speeds.
At a merge, the corresponding in-trail spacing is
\begin{equation}
\Delta t_{\mathrm{merge}}=\frac{S}{v}+b.
\label{eq:ier_merge}
\end{equation}
Intersections above the prescribed angle threshold are excluded from timing constraints because the required spacing grows rapidly as tracks approach opposite directions. 
Separation requirements in those encounters therefore depend on the airspace structure and tactical response.

Overall, these strategies constrain departure times but do not guarantee separation and collision-free flight throughout.
Actual trajectories change during climb, descent, holding, and tactical maneuvering. 
The terminal procedure coordinates arrivals and departures near vertiports.
Therefore, the tactical layer described next addresses predicted conflicts that remain elsewhere and issues conflict resolution maneuver commands where permitted.

\subsection{Automated Tactical Separation Advisories}
\label{sec:tactical_separation_eng_decisions}

\begin{figure}[ht]
  \centering
  \resizebox{\textwidth}{!}{  
%

\usetikzlibrary{arrows.meta,calc,positioning}

\definecolor{giver}{RGB}{196,55,63}
\definecolor{standon}{RGB}{28,82,120}
\definecolor{ink}{RGB}{42,47,52}
\definecolor{soft}{RGB}{112,119,126}
\definecolor{zone}{RGB}{224,152,43}
\definecolor{panel}{RGB}{247,248,249}

\begin{tikzpicture}[
  x=1cm,y=1cm,
  >={Stealth[length=2.3mm]},
  font=\small,
  plane/.pic={
    \path[draw=#1, fill=#1, line join=round]
      (0.42,0) -- (0.04,0.075) -- (-0.10,0.30) -- (-0.18,0.30)
      -- (-0.11,0.055) -- (-0.38,0.035) -- (-0.45,0.13)
      -- (-0.50,0.13) -- (-0.47,0) -- (-0.50,-0.13)
      -- (-0.45,-0.13) -- (-0.38,-0.035) -- (-0.11,-0.055)
      -- (-0.18,-0.30) -- (-0.10,-0.30) -- (0.04,-0.075) -- cycle;
  },
  step title/.style={font=\bfseries\large, text=ink},
  note/.style={font=\footnotesize, text=soft, align=center},
  key/.style={font=\footnotesize\bfseries, align=center},
  neutral path/.style={draw=ink, line width=1.1pt, -{Stealth}},
  predicted/.style={draw=soft, densely dashed, line width=1pt, -{Stealth}},
  give path/.style={draw=giver, line width=1.5pt, -{Stealth}},
  hold path/.style={draw=standon, line width=1.5pt, -{Stealth}},
  protection/.style={draw=zone, densely dashed, line width=1.2pt},
  cell/.style={draw=black!12, rounded corners=2mm, fill=white},
]

\path[draw=black!12, fill=panel, rounded corners=3mm] (-0.4,2.35) rectangle (5.65,8.55);
\path[draw=black!12, fill=panel, rounded corners=3mm] (6.15,2.35) rectangle (12.25,8.55);
\path[draw=black!12, fill=panel, rounded corners=3mm] (12.75,2.35) rectangle (19.15,8.55);

\node[step title] at (2.63,8.15) {1. \quad Predict};
\node[note, font=\small\bfseries] at (2.63,7.72) {$t_{\mathrm{CPA}}\leq60$ s};

\coordinate (aNow) at (0.35,3.55);
\coordinate (bNow) at (4.95,7.10);
\coordinate (aCPA) at (3.18,5.00);
\coordinate (bCPA) at (3.62,5.25);

\draw[neutral path] (aNow) -- (1.35,4.00);
\draw[predicted] (1.35,4.00) -- (aCPA);
\pic[rotate=24] at (0.72,3.72) {plane=ink};

\draw[neutral path] (bNow) -- (4.45,6.45);
\draw[predicted] (4.45,6.45) -- (bCPA);
\pic[rotate=-127] at (4.78,6.88) {plane=ink};

\draw[protection] (aCPA) circle (0.90);
\fill[ink] (aCPA) circle (1.5pt);
\fill[ink] (bCPA) circle (1.5pt);
\draw[<->, draw=giver, line width=1pt] (aCPA) -- (bCPA);
\node[key, text=giver, anchor=west] at (3.78,5.06) {$d_{\mathrm{CPA}}<R$};
\node[note, text=zone!70!black, anchor=north] at (3.18,4.02) {$R=600$ m};

\draw[-{Stealth[length=3mm]}, line width=1.2pt, draw=soft!65]
  (5.65,5.45) -- (6.1,5.45);
\draw[-{Stealth[length=3mm]}, line width=1.2pt, draw=soft!65]
  (12.25,5.45) -- (12.7,5.45);

\node[step title] at (9.20,8.15) {2. \quad Right of way};
\node[note] at (9.20,7.72)
  {\textcolor{standon}{\textbf{blue keeps course}}\qquad
   \textcolor{giver}{\textbf{red maneuvers}}};

\path[cell] (6.48,5.35) rectangle (9.12,7.35);
\node[key, anchor=north] at (7.80,7.25) {vertical};
\draw[give path] (6.85,6.53) -- (8.45,6.53);
\pic at (7.18,6.53) {plane=giver};
\draw[hold path] (6.85,5.91) -- (8.45,5.91);
\pic at (7.18,5.91) {plane=standon};
\draw[<->, draw=soft] (8.63,5.91) -- (8.63,6.53);
\node[font=\tiny, text=soft, rotate=90] at (8.84,6.22) {$>300$ ft};
\node[note, anchor=north] at (7.80,5.74) {lower keeps course};

\path[cell] (9.28,5.36) rectangle (11.92,7.35);
\node[key, anchor=north] at (10.60,7.25) {head-on};
\draw[give path] (9.63,6.25) -- (10.35,6.25);
\pic at (9.86,6.25) {plane=giver};
\draw[hold path] (11.57,6.25) -- (10.85,6.25);
\pic[rotate=180] at (11.34,6.25) {plane=standon};
\node[note, anchor=north] at (10.60,5.74) {slower keeps course};

\path[cell] (6.48,2.51) rectangle (9.12,5.2);
\node[key, anchor=north] at (7.80,5.10) {crossing};
\draw[give path] (6.82,4.21) -- (9.03,4.21);
\pic at (7.07,4.2) {plane=giver};
\draw[hold path] (8.6,3.31) -- (8.6,4.9);
\pic[rotate=90] at (8.6,3.68) {plane=standon};
\node[note, anchor=north] at (7.8,3.29) {aircraft on the right  \\keeps course};

\path[cell] (9.28,2.52) rectangle (11.92,5.2);
\node[key, anchor=north] at (10.60,5.10) {same track};
\draw[give path] (9.7,4.2) -- (10.67,4.2);
\pic at (9.87,4.2) {plane=giver};
\draw[hold path] (10.95,4.2) -- (11.92,4.2);
\pic at (11.1,4.2) {plane=standon};
\node[note, anchor=north] at (10.63,3.23) {leader keeps course};

\node[step title] at (15.95,8.15) {3. \quad Resolve};

\coordinate (p0) at (13.28,3.55);
\coordinate (q0) at (13.68,7.10);
\coordinate (conf) at (16.35,5.15);

\draw[hold path] (q0) -- (18.62,3.10);
\pic[rotate=-39] at (14.05,6.80) {plane=standon};
\node[key, text=standon, anchor=west] at (13.15,7.48) {holds course};

\draw[predicted] (p0) -- (18.65,5.78);
\draw[protection] (conf) circle (0.90);
\node[note, text=zone!70!black, anchor=south] at (16.1,6.04) {protected zone};

\draw[give path]
  (p0) .. controls (14.48,3.40) and (15.30,3.45) .. (16.12,3.82)
       .. controls (17.03,4.24) and (17.48,5.38) .. (18.68,5.8);
\pic[rotate=16] at (13.70,3.64) {plane=giver};
\node[key, text=giver, anchor=north west] at (13.08,3.22) {gives way};

\draw[->, draw=soft, densely dashed, line width=1pt] (13.62,4.66) -- (14.60,5.02);
\draw[->, draw=giver, line width=1.5pt] (13.62,4.66) -- (14.31,5.60)
  node[left=5pt, key, text=giver, at end] {MVP};
\draw[->, draw=giver, line width=1pt] (14.60,5.02) -- (14.34,5.62)
  node[right=2pt, note, text=giver, pos=0.8] {$\Delta\mathbf{v}$};
\node[note, text=giver] at (13.83,5.94) {heading + speed};

\node[note, anchor=south east, text=giver] at (19.12,5.76) {rejoin route};

\path[draw=black!14, fill=white, rounded corners=2mm] (-0.4,0.13) rectangle (19.15,2.17);

\node[key, text=ink] at (1.55,1.76) {Aircraft limits};
\node[note] at (1.63,1.01) {bank and speed clipped\\to aircraft limits};

\draw[-{Stealth[length=2.5mm]}, draw=soft!65, line width=1pt] (3.31,1.01) -- (3.85,1.01);

\node[key, text=ink] at (5.55,1.76) {\shortstack{Tactical energy\\reserve check}};
\node[note] at (5.53,1.01) {full command\\or heading only};

\draw[-{Stealth[length=2.5mm]}, draw=soft!65, line width=1pt] (7.11,1) -- (8,0.99);

\node[key, text=ink] at (10.09,1.78) {Conflict remains after 3 s};
\pic at (9.31,1) {plane=giver};
\pic at (10.96,1.01) {plane=giver};
\node[note] at (10.08,0.38) {both aircraft maneuver};

\draw[-{Stealth[length=2.5mm]}, soft!65, line width=1pt] (12.13,1.01) -- (13.5,1.01);

\node[key, text=ink] at (15.79,1.76) {Conflict clear};
\draw[soft!45, densely dashed, line width=1pt] (14.57,1.01) -- (17.37,1.01);
\draw[give path] (14.57,0.73) .. controls (15.17,0.73) and (15.57,1) .. (17.37,1);
\node[note] at (15.94,0.38) {resume route guidance};

\end{tikzpicture}
  }
  \caption{MVP tactical commands and right-of-way rules. Aircraft performance limits and the tactical energy reserve check constrain proposed maneuvers. Both eligible eVTOLs may maneuver after the right-of-way grace period. eVTOLs in protected portions of the terminal procedure retain their prescribed paths, while other eligible traffic gives way.}
  \label{fig:tactical_methods}
\end{figure}
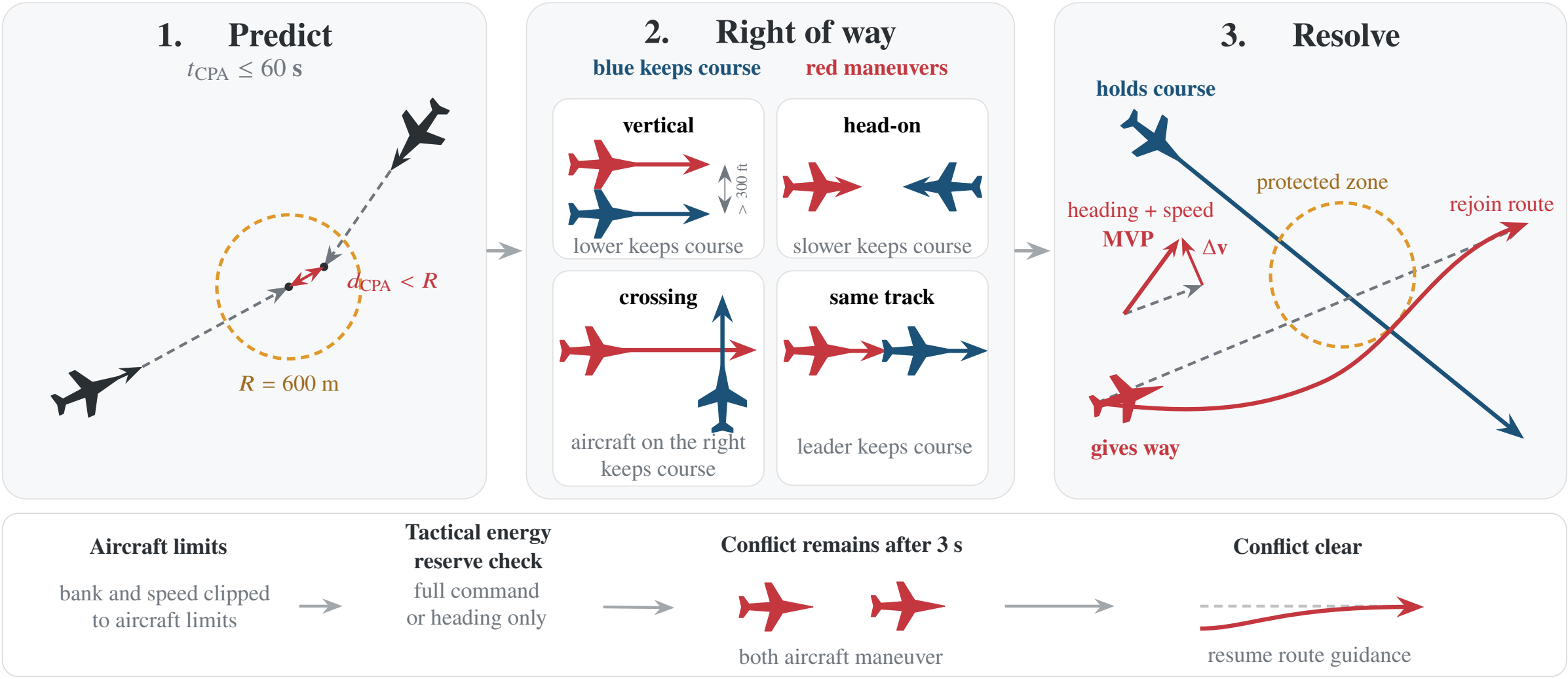

Strategic deconfliction manages departures based on anticipated traffic, but conflict and loss of separation can still develop as the traffic evolves.
We therefore complement it with an automated tactical conflict-resolution scheme that monitors airborne eVTOLs and commands maneuvers when predicted airborne conflicts require intervention.
We use the modified voltage potential (MVP) method~\cite{eby1995self,hoekstra_state_based_cd_cr}, combined with encounter-based priority rules and aircraft performance limits.

MVP uses the relative positions and velocities of two eVTOLs to predict their closest point of approach (CPA). 
If their predicted separation is insufficient, it calculates a velocity change intended to increase the distance between them. 
The suggested aircraft course correction depends on the predicted separation distance (at CPA) and the time remaining before CPA.
When an eVTOL encounters several conflicting flights, it sums velocity vector corrections for each conflicting pair before converting them into a maneuver command. 
In this study, tactical maneuvers change heading and speed.
The issued maneuver commands are constrained by the available turning capability and speed limits of the eVTOL.

Right-of-way rules determine which eVTOL initially maneuvers.
The crossing and overtaking priorities follow the conventional principles in 14 CFR \S91.113~\cite{faa_right_of_way}.
An eVTOL approaching from the right has priority in a crossing encounter, and the leading eVTOL has priority in a same-track encounter.
We also assign priority to the eVTOL flying at the lower altitude in a vertical encounter and to the slower eVTOL in a head-on encounter.
These additional choices are modeling assumptions.
The eVTOL with priority initially maintains its course.
If the conflict persists for 3\,s after tactical intervention begins, it may also be directed to maneuver.
Fig.~\ref{fig:tactical_methods} summarizes these priorities
and the checks applied to maneuver commands.

Conflict detection and maneuver initiation use different time thresholds.
The detector extrapolates the current aircraft velocities up to 180\,s ahead to identify predicted separation violations.
A detected conflict becomes eligible for a tactical resolution when the predicted time to CPA is 60\,s or less.
For example, a conflict with CPA predicted in 120\,s is monitored without an immediate action.
If it remains a conflict when the predicted time to CPA falls to 60\,s, then a resolution maneuver is applied.
The 60\,s threshold therefore specifies when intervention can begin.

Tactical intervention is restricted along the protected portions of the terminal procedure.
eVTOLs in holding, on final approach, on the holding-entry join leg, or within the last 3 km before that join leg retain their prescribed paths.
When they encounter other traffic, only the other eligible eVTOL is directed to maneuver.
No MVP maneuver is issued between two eVTOLs in these protected portions.
Their spacing is managed by the terminal procedure, and any separation violations are still recorded.
These restrictions, together with finite turning and speed capabilities, mean that the implemented MVP algorithm does not guarantee separation in every encounter.

Before an eligible maneuver is executed, a tactical energy reserve check can estimate whether sufficient energy would remain to finish the flight with the required reserve.
The estimate accounts for the maneuver's incremental energy cost and the energy needed to complete the remaining flight.
If the combined heading and speed change fails this check, the algorithm retries the heading change at the current speed.
The maneuver is rejected only if this alternative also fails the reserve check.
The check evaluates the proposed command using the current flight state and therefore does not guarantee the arrival reserve against subsequent holding or encounters.

\section{Experimental Design}
\label{sec:experimental_design}

The experiments evaluate how demand, airspace design, and strategic conflict management affect throughput, the percentage of demand served, ground delay, losses of separation (LoS), and arrival energy reserves.
A demand-rate sweep shows how throughput and delay change as the number of requested flights increases.
We then evaluate SDR, CD-RBS, and IER at common demand rates.
A reference comparison evaluates the combined effects of defined arrival paths, spaced holding positions, a shared final approach course, and coordinated departure routing and clearance.
Further experiments vary vertiport operating rules and evaluate the tactical energy reserve check.
The following subsections define the airspace designs, flight-request generation, experimental settings, and performance metrics.

\subsection{Airspace Designs and Operating Conditions}
\label{sec:airspace_net_op_conditions}

The study uses the same ten Tennessee vertiports under two airspace designs (Fig.~\ref{fig:network}).
The point-to-point design connects origins and destinations through direct tracks.
The structured-route design connects them through predefined routes and intermediate navigation fixes.
For this study, the route structure was constructed using navigation fixes.
The structured design connects Cleveland (RZR) directly to the Volunteer VORTAC (VXV), linking the western and eastern portions through THA--CHA--RZR--VXV.
Both designs use the vehicle model and flight procedures described in Section~\ref{sec:framework}.

\begin{figure}[ht]
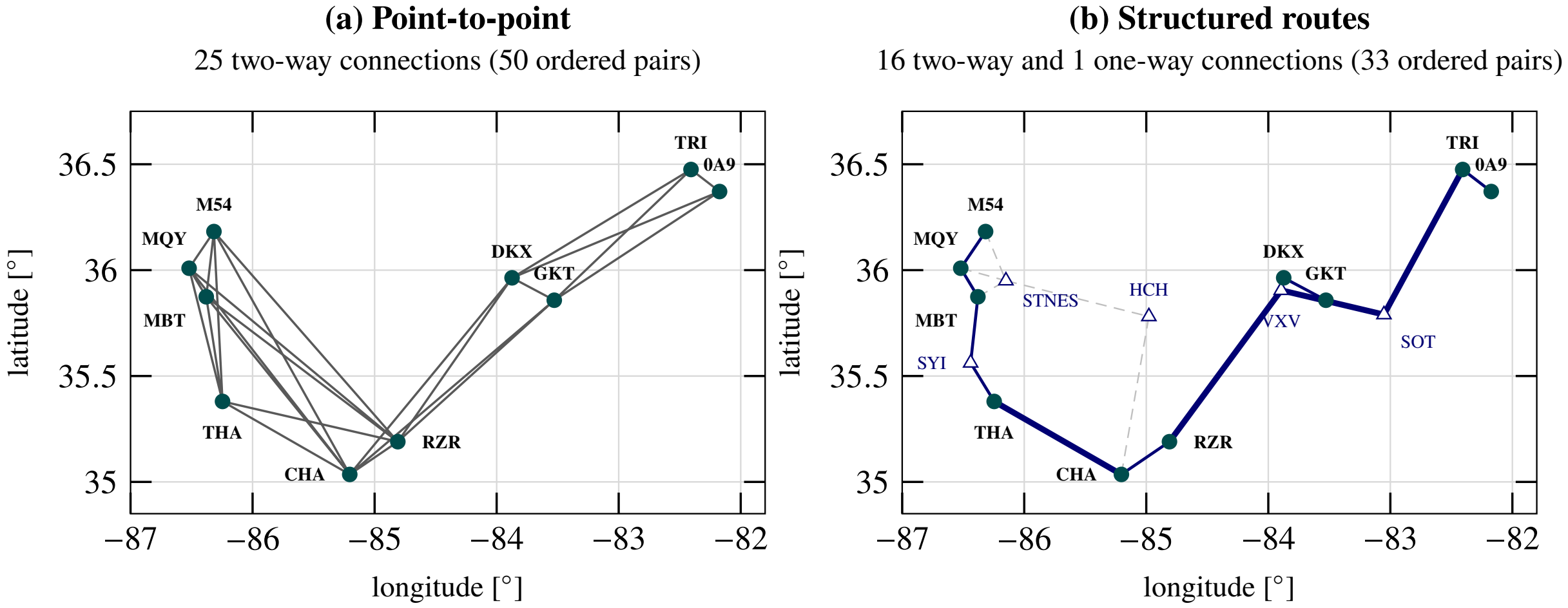

\centering
\resizebox{\textwidth}{!}{
\pgfplotsset{compat=1.18}
\usepgfplotslibrary{groupplots}

\begin{tikzpicture}
\begin{groupplot}[group style={group size=2 by 1, horizontal sep=1.3cm},
  width=7.6cm, height=5.4cm, xmin=-87.0, xmax=-81.8, ymin=34.85, ymax=36.75,
  xlabel={longitude [$^\circ$]}, ylabel={latitude [$^\circ$]},
  tick label style={font=\small}, label style={font=\footnotesize},
  major tick length=0.2cm, every tick/.style={black, line width=0.6pt},
  title style={font=\small\bfseries, align=center}, grid=major, grid style={gray!30, line width=0.4pt}]
\nextgroupplot[title={(a) Point-to-point\\{\mdseries\footnotesize 25 two-way connections (50 ordered pairs)}}]
  \addplot[black!65, semithick] table[x index=0, y index=1] {figures/data/data_netsc_vxv/p2p_two.dat};
  \addplot[only marks, mark=*, mark size=1.9pt, teal!60!black] table[x index=0, y index=1] {figures/data/data_netsc_vxv/vertiports.dat};
  \input{figures/data/data_netsc_vxv/vlabels.tex}
\nextgroupplot[title={(b) Structured routes\\{\mdseries\footnotesize 16 two-way and 1 one-way connections (33 ordered pairs)}}]
  \addplot[black!25, thin, densely dashed] table[x index=0, y index=1] {figures/data/data_netsc_vxv/str_unused.dat};
  \addplot[blue!45!black, thick] table[x index=0, y index=1] {figures/data/data_netsc_vxv/str_used_local.dat};
  \addplot[blue!45!black, ultra thick] table[x index=0, y index=1] {figures/data/data_netsc_vxv/str_used_trunk.dat};
  \addplot[only marks, mark=triangle*, mark size=2.2pt, white, draw=blue!45!black] table[x index=0, y index=1] {figures/data/data_netsc_vxv/fixes.dat};
  \addplot[only marks, mark=*, mark size=1.9pt, teal!60!black] table[x index=0, y index=1] {figures/data/data_netsc_vxv/vertiports.dat};
  \input{figures/data/data_netsc_vxv/vlabels.tex}
  \input{figures/data/data_netsc_vxv/flabels.tex}
\end{groupplot}
\end{tikzpicture}}
\caption{Airspace designs for the ten Tennessee vertiports. (a) The point-to-point design admits 50 ordered origin--destination pairs, forming 25 two-way connections. (b) The structured-route design admits 33 ordered pairs. Dark segments carry feasible routes, thicker segments indicate the higher cruise tier, and faint segments are unused by feasible pairs. Feasibility uses the increased-energy battery and includes terminal-procedure energy and the cruise reserve.}
\label{fig:network}
\end{figure}
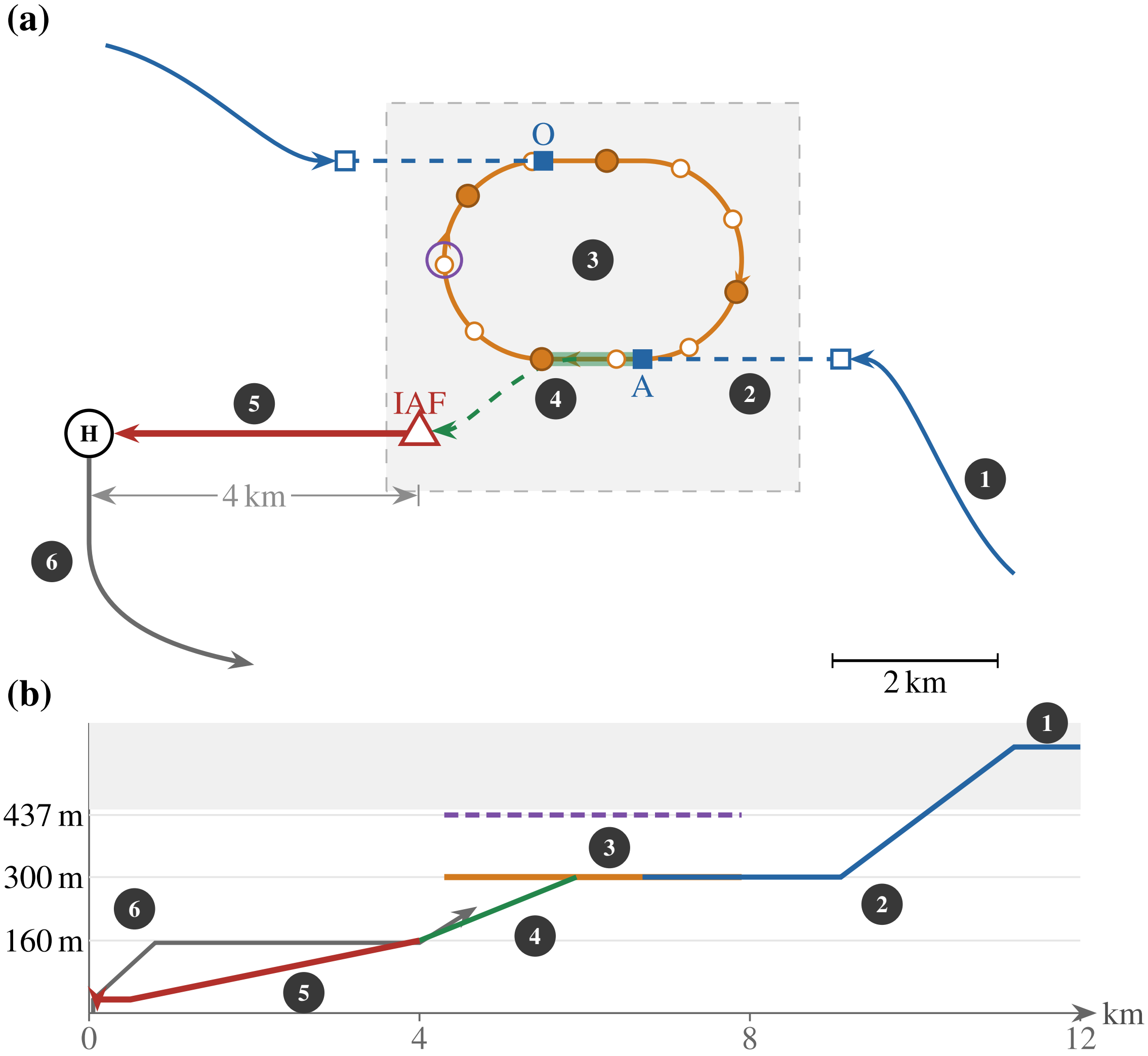
\begin{figure}[htbp]
\centering
\resizebox{\textwidth}{!}{
\usetikzlibrary{arrows.meta,calc,decorations.markings,shapes.geometric}
\definecolor{cfin}{HTML}{B2302B}
\definecolor{chold}{HTML}{D27A1F}
\definecolor{clvl}{HTML}{7B4FA6}
\definecolor{cexit}{HTML}{23864B}
\definecolor{carr}{HTML}{2565A3}
\definecolor{cdep}{HTML}{6A6A6A}
\tikzset{
  >={Stealth[length=1.9mm,width=1.4mm]},
  slot/.style={circle, draw=chold, fill=white, line width=0.55pt, inner sep=0pt, minimum size=3.6pt},
  slotfull/.style={circle, draw=chold!70!black, fill=chold, line width=0.55pt, inner sep=0pt, minimum size=4.6pt},
  stepmark/.style={circle, fill=black!78, text=white, font=\bfseries\tiny, inner sep=0pt, minimum size=3.1mm},
  lab/.style={font=\scriptsize, inner sep=1pt},
  gate/.style={draw=carr, fill=carr, minimum size=3.8pt, inner sep=0pt},
  pre/.style={draw=carr, fill=white, line width=0.7pt, minimum size=3.8pt, inner sep=0pt},
  dirarrows/.style={postaction={decorate}, decoration={markings,
     mark=between positions 0.1 and 1 step 0.25 with {\arrow{Stealth[length=1.5mm,width=1.2mm]}}}},
}

\begin{tikzpicture}
\begin{scope}[x=0.62cm, y=0.62cm]
  \node[font=\footnotesize\bfseries, anchor=west] at (-1.2,5.0) {(a)};
  \fill[black!5] (3.600,-0.700) rectangle (8.600,4.000);
  \draw[black!30, dashed, line width=0.4pt] (3.600,-0.700) rectangle (8.600,4.000);
  \draw[cfin, line width=1.4pt, ->] (4.000,0) -- (0.3,0);
  \draw[black!45, |<->|, line width=0.4pt] (0,-0.75) -- (4.000,-0.75) node[midway, lab, fill=white] {4\,km};
  \draw[black, line width=0.7pt, fill=white] (0,0) circle (0.28);
  \node[font=\bfseries\tiny] at (0,0) {H};
  \node[draw=cfin, fill=white, line width=0.8pt, regular polygon, regular polygon sides=3,
        inner sep=0pt, minimum size=3.2mm] at (4.000,0) {};
  \node[lab, text=cfin, anchor=south] at (4.000,0.17) {IAF};
  \draw[chold, line width=1.0pt, dirarrows]
     (6.700,0.900) -- (5.500,0.900) arc[start angle=-90, end angle=-270, radius=1.200]
     -- (6.700,3.300) arc[start angle=90, end angle=-90, radius=1.200];
  \draw[cexit, line width=3.0pt, opacity=0.5] (6.700,0.900) -- (5.500,0.900);
  \draw[cexit, line width=0.9pt, dashed, ->] ({5.500+0.4},0.900) .. controls ({5.500-0.3},0.900) and ({4.000+0.6},0.05) .. (4.000+0.14,0.03);
  \node[slot] at (6.384,0.900) {};
  \node[slotfull] at (5.480,0.900) {};
  \node[slot] at (4.665,1.238) {};
  \node[slot] at (4.301,2.042) {};
  \node[slotfull] at (4.586,2.877) {};
  \node[slot] at (5.365,3.292) {};
  \node[slotfull] at (6.268,3.300) {};
  \node[slot] at (7.160,3.208) {};
  \node[slot] at (7.793,2.594) {};
  \node[slotfull] at (7.836,1.713) {};
  \node[slot] at (7.264,1.041) {};
  \node[draw=clvl, circle, line width=0.65pt, inner sep=0pt, minimum size=7.4pt] at (5.500-1.200,2.100) {};
  \draw[carr, line width=0.9pt, dashed] (9.100,0.900) -- (6.700,0.900);
  \draw[carr, line width=0.9pt, dashed] (3.100,3.300) -- (5.500,3.300);
  \node[gate] at (6.700,0.900) {}; \node[gate] at (5.500,3.300) {};
  \node[pre] at (9.100,0.900) {};  \node[pre] at (3.100,3.300) {};
  \node[lab, text=carr, anchor=north] at (6.700,{0.900-0.12}) {A};
  \node[lab, text=carr, anchor=south] at (5.500,{3.300+0.12}) {O};
  \draw[carr, line width=0.9pt, ->] (11.2,-1.7) .. controls (10.4,-1.0) and (9.9,0.900) .. (9.100+0.1,0.900);
  \draw[carr, line width=0.9pt, ->] (0.2,4.7) .. controls (1.4,4.4) and (2.2,3.300) .. (3.100-0.1,3.300);
  \draw[cdep, line width=1.0pt, ->] (0,-0.3) -- (0,-1.3) .. controls (0,-2.0) and (0.5,-2.5) .. (2.0,-2.8);
  \node[stepmark] at (10.85,-0.55) {1};
  \node[stepmark] at ({9.100-1.1},{0.900-0.42}) {2};
  \node[stepmark] at ({5.500+0.6},{2.100}) {3};
  \node[stepmark] at ({5.500+0.15},{0.900-0.48}) {4};
  \node[stepmark] at (2.0,0.36) {5};
  \node[stepmark] at (-0.45,-1.55) {6};
  \draw[line width=0.6pt] (9.0,-2.75) -- (11.0,-2.75);
  \foreach \x in {9.0,11.0} \draw (\x,-2.66) -- (\x,-2.84);
  \node[lab, anchor=north] at (10.0,-2.8) {2\,km};
\end{scope}
\begin{scope}[shift={(0,-4.35cm)}, x=0.62cm, y=0.0034cm]
  \node[font=\footnotesize\bfseries, anchor=west] at (-1.2,700) {(b)};
  \draw[black!60, ->] (0,0) -- (12.2,0) node[lab, anchor=west, black!70] {km};
  \draw[black!60] (0,0) -- (0,640);
  \foreach \x in {0,4,8,12} \draw[black!60] (\x,0) -- (\x,-18) node[lab, anchor=north] {\x};
  \foreach \y in {160,300,437} {\draw[black!10] (0,\y) -- (12,\y); \node[lab, anchor=east] at (0,\y) {\y\,m};}
  \fill[black!6] (0,450) rectangle (12,640);
  \draw[cdep, line width=0.9pt, ->] (0.05,0) -- (0.05,30) -- (0.8,163-8) -- (4.0,163-8) -- (4.7,235);
  \draw[chold, line width=1.3pt] ({5.500-1.200},300) -- ({6.700+1.200},300);
  \draw[clvl, line width=1.1pt, dash pattern=on 3pt off 1.5pt] ({5.500-1.200},437) -- ({6.700+1.200},437);
  \draw[carr, line width=1.1pt] (12,587) -- (11.2,587) -- (9.100,300) -- (6.700,300);
  \draw[cexit, line width=1.1pt] (5.500+0.4,300) -- (4.000,160);
  \draw[cfin, line width=1.3pt, ->] (4.000,160) -- (0.5,30) -- (0.1,30) -- (0.1,3);
  \foreach \x/\y/\n in {11.6/640/1, 9.6/240/2, 6.3/365/3, 5.4/170/4, 2.6/45/5, 0.55/230/6}
     \node[stepmark] at (\x,\y) {\n};
\end{scope}
\end{tikzpicture}}
\caption{Coordinated terminal arrival and departure procedure, shown in (a) plan view and (b) vertical profile.
Arrivals join the holding pattern before proceeding to the shared final approach course via the IAF, while departures initially fly away from the pattern.
Markers 1--5 trace the arrival stages, and marker 6 identifies the departure path.
A and O denote entry points on the inbound and outbound holding legs, respectively.
Filled and open circles indicate occupied and available holding positions. All altitudes are above ground level. 
}
\label{fig:procedure}
\end{figure}

Feasible origin--destination (OD) pairs are identified separately for each design.
An OD pair is included when the modeled energy required for an unimpeded flight plus the energy remaining at the reserve threshold does not exceed 90\% of usable battery energy. The latter includes both the cruise reserve and the hard floor.
Here, an unimpeded flight is simulated without other traffic.
It includes terminal routing and the portion of the holding pattern required to reach the approach exit, but excludes additional waiting laps and tactical conflict-resolution maneuvers.
With the increased-energy battery and added terminal procedure, we obtain 50 ordered OD pairs feasible under the point-to-point design and 33 under the structured-route design, out of 90 possible ordered OD pairs.
The simplified reference configurations admit 50 and 36 OD pairs, respectively.
An ordered pair specifies both origin and destination, so opposite directions are counted separately.
Differences between the airspace designs therefore include both route geometry and the set of connections used to generate flight demand.

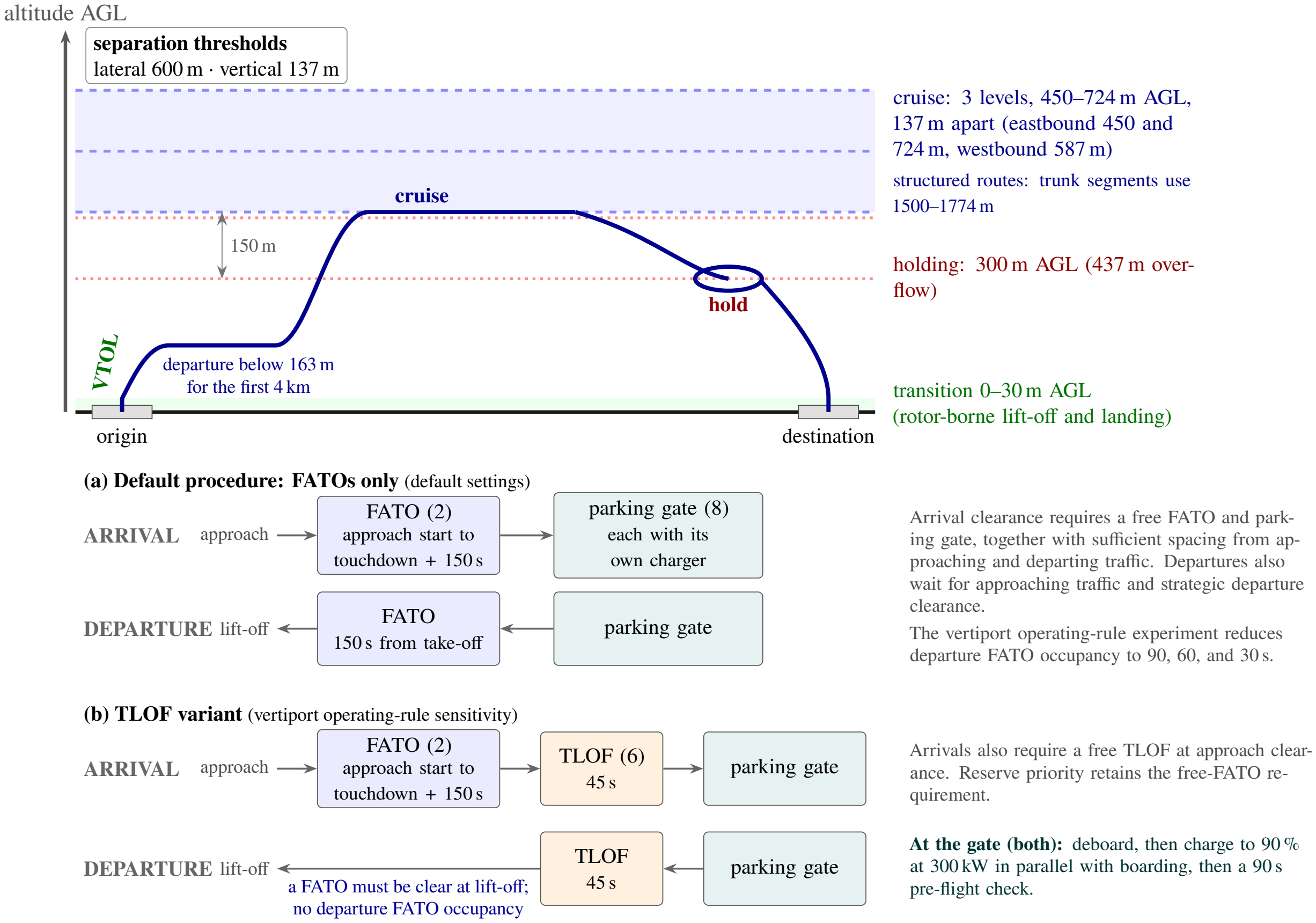
\begin{figure}[ht]
\centering
\resizebox{\textwidth}{!}{
\usetikzlibrary{positioning,arrows.meta,calc}

\begin{tikzpicture}[
  font=\normalsize, >={Stealth[length=2.0mm]},
  band/.style ={draw=none, opacity=0.5},
  lab/.style  ={font=\small, anchor=west, align=left, text width=46mm},
  pad/.style  ={draw=black!70, fill=black!12, minimum width=9mm, minimum height=2mm, inner sep=0},
  res/.style  ={rectangle, rounded corners=2pt, draw=black!65, fill=black!4,
                text width=25mm, align=center, minimum height=11mm, font=\small},
  fato/.style ={res, fill=blue!8},
  tlof/.style ={res, fill=orange!12},
  gate/.style ={res, fill=teal!10},
  note/.style ={font=\footnotesize, align=left, text=black!70},
  flow/.style ={->, thick, black!60},
  traj/.style ={line width=1.8pt, blue!55!black},
  ]

\fill[green!14,band] (0,0) rectangle (12,0.203);          
\fill[blue!12,band]  (0,3.0) rectangle (12,4.827);        

\draw[blue!45,dashed, line width=1.2pt] (0,3.0)   -- (12,3.0);     
\draw[blue!45,dashed, line width=1.2pt] (0,3.913) -- (12,3.913);   
\draw[blue!45,dashed, line width=1.2pt] (0,4.827) -- (12,4.827);   
\draw[red!45,dotted,  line width=1.2pt] (0,2.0)   -- (12,2.0);     

\draw[red!45,dotted, line width=1.2pt] (0,2.913) -- (12,2.913); 

\draw[<->, black!55] (2.2,2.0) -- (2.2,3.0)
  node[midway, right, font=\footnotesize, text=black!65] {150\,m};

\node[lab, text=green!45!black] at (12.15,0.10)
  {transition 0--30\,m AGL\\(rotor-borne lift-off and landing)};
\node[lab, text=red!55!black] at (12.15,2.0)
  {holding: 300\,m AGL (437\,m overflow)};
\node[lab, text=blue!55!black] at (12.15,3.913)
  {cruise: 3 levels, 450--724\,m AGL, 137\,m apart (eastbound 450 and 724\,m, westbound 587\,m)\\[2pt]
   \footnotesize structured routes: trunk segments use 1500--1774\,m};

\node[draw=black!45, fill=white, rounded corners=2pt, font=\small, align=left,
      anchor=north west] at (0.15,5.777)
  {\textbf{separation thresholds}\\ lateral 600\,m $\cdot$ vertical 137\,m};

\draw[black!90, line width=1.5pt] (0,0) -- (12,0);
\draw[->,black!65, line width=1.5pt] (-0.15,0) -- (-0.15,5.727)
  node[above,font=\normalsize]{altitude AGL};

\node[pad] (o) at (0.7,0) {};  \node[font=\small, anchor=north] at (0.7,-0.12) {origin};
\node[pad] (d) at (11.3,0) {}; \node[font=\small, anchor=north] at (11.3,-0.12) {destination};
\draw[traj] (0.7,0) -- (0.7,0.203)
  .. controls (0.9,0.6) and (1.1,1.0) .. (1.4,1.0) -- (3.0,1.0)
  .. controls (3.5,1.0) and (3.8,3.0) .. (4.4,3.0) -- (7.5,3.0);
\node[font=\footnotesize,align=center,text=blue!55!black] at (2.6,0.55)
  {departure below 163\,m\\for the first 4\,km};
\draw[traj] (7.5,3.0) .. controls (8.6,2.7) and (9.2,2.1) .. (9.8,2.0);
\draw[traj] (9.8,2.0) ellipse (0.5 and 0.18);
\draw[traj] (10.3,1.95) .. controls (10.9,1.3) and (11.3,0.7) .. (11.3,0.203) -- (11.3,0);
\node[font=\small\bfseries,text=green!45!black,rotate=78] at (0.45,0.75) {VTOL};
\node[font=\small\bfseries,text=blue!55!black] at (5.2,3.25) {cruise};
\node[font=\small\bfseries,text=red!55!black] at (9.8,1.62) {hold};

\node[font=\small\bfseries, anchor=west] at (0,-1.05)
  {(a) Default procedure: FATOs only \textmd{\footnotesize (default settings)}};

\node[font=\small\bfseries,text=black!60,anchor=west] at (0,-1.85) {ARRIVAL};
\node[note] (appA) at (2.387,-1.85) {approach};
\node[fato] (fatoA) at (4.999,-1.85) {FATO (2)\\ \footnotesize approach start to\\ touchdown $+$ 150\,s};
\node[gate, text width=29mm] (gateA) at (8.747,-1.85)
  {parking gate (8)\\ \footnotesize each with its own charger};
\draw[flow] (appA) -- (fatoA);
\draw[flow] (fatoA) -- (gateA);

\node[font=\small\bfseries,text=black!60,anchor=west] at (0,-3.25) {DEPARTURE};
\node[gate, text width=29mm] (gateA2) at (8.747,-3.25) {parking gate};
\node[fato] (fatoA2) at (4.999,-3.25) {FATO\\ \footnotesize 150\,s from take-off};
\node[note] (offA) at (2.535,-3.25) {lift-off};
\draw[flow] (gateA2) -- (fatoA2);
\draw[flow] (fatoA2) -- (offA);

\node[note, anchor=north west, text width=60mm] at (12.4,-1.35)
  {Arrival clearance requires a free FATO and parking gate, together with sufficient spacing from approaching and departing traffic.
   Departures also wait for approaching traffic and strategic departure clearance.\\[2pt]
   The vertiport operating-rule experiment reduces departure FATO occupancy to 90, 60, and 30\,s.};

\node[font=\small\bfseries, anchor=west] at (0,-4.55)
  {(b) TLOF variant \textmd{\footnotesize (vertiport operating-rule sensitivity)}};

\node[font=\small\bfseries,text=black!60,anchor=west] at (0,-5.35) {ARRIVAL};
\node[note] (appB) at (2.387,-5.35) {approach};
\node[fato] (fatoB) at (4.999,-5.35) {FATO (2)\\ \footnotesize approach start to\\ touchdown $+$ 150\,s};
\node[tlof, text width=16mm] (tlofB) at (7.897,-5.35) {TLOF (6)\\ \footnotesize 45\,s};
\node[gate, text width=22mm] (gateB) at (10.645,-5.35) {parking gate};
\draw[flow] (appB) -- (fatoB);
\draw[flow] (fatoB) -- (tlofB);
\draw[flow] (tlofB) -- (gateB);

\node[font=\small\bfseries,text=black!60,anchor=west] at (0,-6.85) {DEPARTURE};
\node[gate, text width=22mm] (gateB2) at (10.645,-6.85) {parking gate};
\node[tlof, text width=16mm] (tlofB2) at (7.897,-6.85) {TLOF\\ \footnotesize 45\,s};
\node[note] (offB) at (2.535,-6.85) {lift-off};
\draw[flow] (gateB2) -- (tlofB2);
\draw[flow] (tlofB2) -- (offB)
  node[midway, below=1pt, font=\footnotesize, text=blue!60!black, align=center]
  {a FATO must be clear at lift-off;\\ no departure FATO occupancy};

\node[note, anchor=north west, text width=60mm] at (12.4,-4.85)
  {Arrivals also require a free TLOF at approach clearance.
   Reserve priority retains the free-FATO requirement.};

\node[note, anchor=north west, text width=60mm, text=teal!40!black] at (12.4,-6.25)
  {\textbf{At the gate (both):} deboard, then charge to 90\,\% at 300\,kW
   in parallel with boarding, then a 90\,s pre-flight check.};
\end{tikzpicture}}
\caption{Flight profile and vertiport resource use. (a) Arrivals and departures make their assigned FATO unavailable for the modeled occupancy intervals. (b) The TLOF variant retains arrival FATO occupancy but assigns departures only a TLOF occupancy interval. Arrivals also require a free TLOF. Arrows indicate the order of resource use. Both configurations retain the coordinated terminal procedure and prohibit priority arrivals from sharing an occupied FATO.}
\label{fig:vertiport_operations}
\end{figure}

Table~\ref{tab:params} summarizes the operating conditions.
Each vertiport has two final approach and takeoff areas (FATOs) and eight parking gates, each equipped with a 300 kW charger.
In the default model, a departure makes its assigned FATO unavailable for 150 s after takeoff.
Moreover, an arrival makes its assigned FATO unavailable from approach clearance until 150 s after touchdown.
Touchdown and lift-off areas (TLOFs) are modeled as separate resources only in the TLOF variant.
Fig.~\ref{fig:vertiport_operations} shows the flight profile and the default and TLOF facility-use configurations.
Both facility-use configurations retain the coordinated terminal arrival and departure procedure.
Section~\ref{sec:terminal_operations} describes the modeled resource-use rules and reserve-triggered priority arrivals.

\begin{table}[t]
\centering
\caption{Operating conditions for the coordinated terminal procedure and increased-energy battery scenario. The simplified reference retains vertiport resource checks but omits the coordinated terminal rules. Additional procedure parameters appear in Table~\ref{tab:procedure_parameters}.}
\label{tab:params}
\small
\begin{tabularx}{\textwidth}{@{}p{0.35\textwidth} X@{}}
\toprule
Parameter & Setting \\
\midrule
Airspace designs & Point-to-point and structured routes over the same ten vertiports \\
Feasible ordered origin--destination pairs & 50 point-to-point; 33 structured routes (50 and 36 without the terminal procedure) \\
\addlinespace
FATOs & Two per vertiport \\
Departure FATO occupancy & 150 s after takeoff in the default case \\
Ordinary arrival FATO occupancy & From approach clearance until 150 s after touchdown \\
TLOF variant & Six TLOFs per vertiport; 45 s occupancy per arrival or departure \\
Parking gates and chargers & Eight gates per vertiport, each with a 300 kW charger \\
Fleet & Unconstrained aircraft availability; no empty repositioning flights \\
\addlinespace
Scenario battery & 309.4 kWh nominal and 263.0 kWh usable energy; 450 Wh/kg cells at unchanged pack and vehicle mass; reference-pack maximum power \\
Reserve threshold & SoC 0.289, comprising 20 minutes of cruise battery energy above the 10\% floor \\
Initial departure charge sample & Normal distribution with mean value 90\% and standard deviation four percentage points, limited to 55--98\% \\
Adjusted departure charge & At least planned flight energy plus reserve plus five percentage points; capped at 99\% \\
\addlinespace
Terminal procedure & Initial approach fix at 4 km and 160 m AGL; holding at 300 m with a 437 m overflow level; 11 slots per level (Table~\ref{tab:procedure_parameters}) \\
CD-RBS slot-spacing multiplier & $\lambda=1.3$ \\
Tactical algorithm & Right-of-way MVP \\
Separation thresholds & 600 m lateral and 137 m vertical \\
Ground-delay cancellation threshold & 30 min; cancellation applies when the origin permits takeoff but the strategic algorithm delays departure \\
Demand generation & Poisson request times; uniform sampling of feasible ordered origin--destination pairs \\
Simulation duration & Six hours of generated demand plus one hour for completion \\
Time step & 4 s \\
Simulated runs & Ten per condition, using seeds 5--14 \\
\bottomrule
\end{tabularx}

\end{table}

Aircraft availability is unconstrained, and no empty repositioning flights are required.
All experiments use horizontal and vertical separation thresholds of 600\,m and 137\,m, respectively.
The vertical threshold approximately matches the 450\,ft value used in the larger well-clear volume evaluated by \citet{humphrey2026combined}.
The horizontal threshold is a study assumption.
It is close to the approximately 2000\,ft spacing between parallel routes in their airspace design, but exceeds their 1500\,ft horizontal well-clear threshold.
These values define the separation criteria used in our simulations.

The terminal procedure and tactical energy reserve check are enabled unless explicitly varied.

\subsection{Demand Generation and Simulation Protocol}
\label{sec:demand_generation}

Flight requests are generated over six hours using a homogeneous Poisson process.
At a demand rate of $r$ flights/h, the time between consecutive requests is sampled from an exponential distribution with mean $3600/r$ seconds.
The actual number of requests therefore varies between runs at the same demand rate.
Each request receives an origin--destination pair sampled uniformly from the feasible ordered pairs for the selected airspace design.

Departure state of charge is initially sampled from a normal distribution with mean 90\% and standard deviation four percentage points, then limited to 55--98\%.
When necessary, it is increased to cover the planned flight energy consumption, the reserve, and an additional five percentage points of usable battery energy.
The final departure state of charge is capped at 99\%.
Additional holding pattern laps and tactical conflict-resolution maneuvers consume energy beyond the planned flight requirement.

Ten sets of flight requests are generated for each airspace design and demand rate using seeds 5--14.
Within a fixed airspace design, demand rate, and procedure configuration, the strategy and energy-check comparisons use the same flight requests for each seed.
The reference and procedure configurations use different feasible origin--destination sets, so matching seeds does not imply identical requests.
Requests also differ between airspace designs.

Each simulation continues for one hour after the demand period to allow flights to finish.
The experiment uses a 30-minute ground-delay cancellation threshold.
In the current implementation, this threshold is checked when the origin vertiport permits departure, but the strategic conflict-management algorithm keeps delaying the flight.
Any flight that has not reached its requested destination by the end of the simulation is counted as unserved.

\subsection{Experiment Configurations}
\label{sec:experiment_configurations}

Table~\ref{tab:matrix} lists the five experiments.
At 130 flights/h, we evaluate SDR, CD-RBS, and IER under two configurations: the modeled terminal arrival and departure procedure and a simplified reference without these coordinated terminal rules.
The simplified reference retains vertiport availability checks and tactical conflict resolution but omits the defined entry paths, spaced holding positions, shared final approach, and coordinated terminal departure paths.
It is not intended to represent an operationally acceptable alternative.
Both configurations use the same increased-energy battery.
The comparison therefore measures the combined effect of these rules and the associated change in feasible flight connections.

The demand sweep uses CD-RBS at seven rates from 12 to 180 flights/h, with and without the terminal procedure, to measure changes in throughput, ground delay, and LoS counts.
SDR, CD-RBS, and IER are evaluated at 130 flights/h.
With the terminal procedure, CD-RBS throughput levels off between the tested demand rates of 90 and 130 flights/h with the point-to-point design and is highest at 90 flights/h with structured routes. At 130 flights/h, neither design serves all requested flights, providing a comparison at demand above the observed service capacity.
The simulation runs also provide the spatial and flight-phase LoS distributions and arrival reserve margins by destination.

\begin{table}[t]
\centering
\caption{Experiment configurations. Each case uses both airspace designs and ten simulation seeds (5--14). Strategy and tactical-check comparisons retain the same flight requests for each seed. The reference and coordinated-procedure configurations use different feasible connections, so their requests are not identical.}
\label{tab:matrix}
\small
\begin{tabularx}{\textwidth}{@{}p{0.19\textwidth} p{0.18\textwidth} p{0.19\textwidth} X@{}}
\toprule
Experiment & Strategic strategy & Demand rate [flights/h] & Settings \\
\midrule
Demand sweep & CD-RBS & 12, 24, 40, 60, 90, 130, 180 & With and without the terminal procedure; default departure FATO occupancy \\
\addlinespace
Terminal procedure & SDR, CD-RBS, IER & 130 & With and without the extended terminal procedure \\
\addlinespace
Strategic conflict management & SDR, CD-RBS, IER & 130 & Terminal procedure and default vertiport rules \\
\addlinespace
Vertiport operating-rule sensitivity & SDR, CD-RBS, IER & 130 & Terminal procedure; departure FATO occupancy of 150, 90, 60, or 30 s; separate TLOF variant \\
\addlinespace
Tactical maneuver energy reserve check & CD-RBS & 90, 130, 180 & Check enabled or disabled with the terminal procedure and default vertiport operational rules \\
\bottomrule
\end{tabularx}

\end{table}

We further experiment on parameters of the set vertiport resources by evaluating, for instance, the three strategic strategies with departure FATO occupancy times of 150, 90, 60, and 30 s.
Only departure occupancy time changes across these four cases.
We do not include arrival FATO occupancy.
A fifth case uses six TLOFs per vertiport, with a modeled occupancy time of 45 s for each departure or arrival.
Departures require a free TLOF and a clear FATO, but do not make the FATO unavailable after takeoff.
Arrivals additionally require a free TLOF at approach clearance and occupy a TLOF after touchdown.
This fifth case therefore changes both departure and arrival handling.
All five cases retain the minimum time spacing between a takeoff and the preceding takeoff or the start of an approach.

The tactical energy reserve check is evaluated under CD-RBS and the default vertiport rules at 90, 130, and 180 flights/h.
For each demand rate and seed, we compare runs with the check enabled and disabled, keeping the terminal arrival and departure rules and flight requests fixed.


\subsection{Performance Metrics}
\label{sec:performance_metrics}

A demand flight is served when it lands at its requested destination, including when it receives reserve-triggered priority clearance.
A landing at another vertiport is recorded separately.
The percentage of demand served is the number of served flights divided by the number requested, multiplied by 100.
Throughput is the number served by the end of the simulation divided by the six-hour demand period.
Flights completed during the additional hour contribute to this count without changing the denominator.

Ground delay is the accumulated waiting time after the requested departure time while a flight remains on the ground.
It includes waiting for an available FATO area, the required time spacing after preceding vertiport activity, clearance from approaching traffic, and permission to depart from the strategic conflict-management algorithm.
The TLOF variant also requires an available TLOF for departure.
Strategic delay counts the waiting time recorded when these origin-vertiport conditions permit departure, but the selected strategic conflict-management algorithm does not yet permit departure.
Ground-delay, strategic-delay, and holding-time averages include all demand flights, including flights with zero delay or holding and those subsequently canceled.
Destination-level holding averages use served arrivals at the specified vertiport.

An LoS is recorded when two airborne eVTOLs simultaneously fall below the lateral and vertical separation requirement thresholds.
Each distinct pair is counted once per run, at its first recorded violation.
The spatial analysis uses the recorded position of the first eVTOL in that event to determine distance from the nearest vertiport.
We report all LoS pairs and distinguish those recorded within and beyond 4 km of the nearest vertiport.
This reporting boundary corresponds to the IAF distance; it does not encompass the entire procedure, which begins farther from the vertiport.
The flight-phase analysis contributes two observations per pair, one for each eVTOL's phase at the first violation.
Tactical resolution commands are counted separately. 
However, they do not necessarily represent the number of successfully resolved conflicts.

Arrival reserve margin is arrival state of charge minus the modeled reserve threshold, expressed in percentage points of usable battery energy.
For the scenario battery, the threshold is SoC 0.289. It includes the battery energy required for 20 minutes of cruise above the 10\% floor (Section~\ref{sec:full_power_model}).
A negative margin identifies an arrival below reserve.
Below-reserve percentages use served arrivals as the denominator.
For each destination, Fig.~\ref{fig:reserve} reports the mean of the per-run median margins and the mean of the per-run below-reserve percentages.
Flights reaching the reserve threshold during holding are counted separately from below-reserve arrivals.

Results are summarized using mean values and standard deviations across ten simulated runs.


\section{Results}
\label{sec:results}

Throughout this section, the point-to-point and structured-route designs refer to the two airspace designs defined in Section~\ref{sec:airspace_net_op_conditions}.

We first examine how coordinated terminal arrivals and departures
affect separation, demand served, and arrival reserves.
We then assess how throughput and delay change with demand and
compare the three strategic conflict-management strategies.
The subsequent analyses locate the remaining separation violations,
examine arrival reserves by destination, and evaluate the effects of departure FATO occupancy and TLOF use, and the tactical energy reserve check.

Unless stated otherwise, the experiments use the coordinated
terminal procedure, the increased-energy battery, and the default
vertiport settings defined in Section~\ref{sec:experimental_design}.
Comparisons use a demand rate of 130~flights/h.
Reported values are mean values across ten simulated runs, with standard deviations provided in the figures and tables.

\subsection{Effects of Coordinated Terminal Arrivals and Departures}
\label{sec:procedure_comparison}

\begin{figure}[ht]
\centering
\resizebox{\textwidth}{!}{
\pgfplotsset{compat=1.18}
\usepgfplotslibrary{groupplots}
\usetikzlibrary{patterns,calc}
\pgfplotsset{
  base/.style={draw=#1!70!black, pattern=north east lines, pattern color=#1!70!black},
  proc/.style={draw=#1!60!black, fill=#1!45},
}

\begin{tikzpicture}
\begin{groupplot}[
  group style={group size=2 by 2, horizontal sep=2.0cm, vertical sep=1.7cm},
  width=8.2cm, height=5.0cm, ybar=0pt, /pgf/bar width=5.5pt, ymin=0,
  xtick={0,1,2}, xticklabels={SDR, CD-RBS, IER}, enlarge x limits=0.45,
  tick label style={font=\small}, ylabel style={font=\footnotesize},
  major tick length=0.2cm, every tick/.style={black, line width=0.6pt},
  xtick pos=bottom, ytick pos=left,
  title style={font=\small\bfseries}, ymajorgrids, grid style={gray!35, line width=0.4pt},
  error bars/y dir=both, error bars/y explicit,
  error bars/error bar style={black!70}, error bars/error mark options={rotate=90, mark size=1.2pt, black!70},
]
\nextgroupplot[title={(a) LoS within 4\,km}, ylabel={LoS pairs [per simulated run]}]
  \addplot[base=orange] table[x=x, y=p2p_base, y error=p2p_base_sd] {figures/data/data_tradeoff/los_in.dat};
  \addplot[proc=orange] table[x=x, y=p2p_proc, y error=p2p_proc_sd] {figures/data/data_tradeoff/los_in.dat};
  \addplot[base=blue]   table[x=x, y=str_base, y error=str_base_sd] {figures/data/data_tradeoff/los_in.dat};
  \addplot[proc=blue]   table[x=x, y=str_proc, y error=str_proc_sd] {figures/data/data_tradeoff/los_in.dat};
\nextgroupplot[title={(b) LoS beyond 4\,km}, ylabel={LoS pairs [per simulated run]}]
  \addplot[base=orange] table[x=x, y=p2p_base, y error=p2p_base_sd] {figures/data/data_tradeoff/los_out.dat};
  \addplot[proc=orange] table[x=x, y=p2p_proc, y error=p2p_proc_sd] {figures/data/data_tradeoff/los_out.dat};
  \addplot[base=blue]   table[x=x, y=str_base, y error=str_base_sd] {figures/data/data_tradeoff/los_out.dat};
  \addplot[proc=blue]   table[x=x, y=str_proc, y error=str_proc_sd] {figures/data/data_tradeoff/los_out.dat};
\nextgroupplot[title={(c) Demand served}, ylabel={demand served [\%]}, ymax=100]
  \addplot[base=orange] table[x=x, y=p2p_base, y error=p2p_base_sd] {figures/data/data_tradeoff/served.dat};
  \addplot[proc=orange] table[x=x, y=p2p_proc, y error=p2p_proc_sd] {figures/data/data_tradeoff/served.dat};
  \addplot[base=blue]   table[x=x, y=str_base, y error=str_base_sd] {figures/data/data_tradeoff/served.dat};
  \addplot[proc=blue]   table[x=x, y=str_proc, y error=str_proc_sd] {figures/data/data_tradeoff/served.dat};
\nextgroupplot[title={(d) Arrivals below reserve}, ylabel={below reserve [\% of served arrivals]},
  legend to name=tradeleg, legend columns=2,
  legend style={font=\footnotesize, draw=none, /tikz/every even column/.append style={column sep=10pt}}]
  \addplot[base=orange] table[x=x, y=p2p_base, y error=p2p_base_sd] {figures/data/data_tradeoff/below.dat};
  \addlegendentry{\shortstack[l]{Point-to-point\\Simplified reference}}
  \addplot[proc=orange] table[x=x, y=p2p_proc, y error=p2p_proc_sd] {figures/data/data_tradeoff/below.dat};
  \addlegendentry{\shortstack[l]{Point-to-point\\Coordinated terminal procedure}}
  \addplot[base=blue]   table[x=x, y=str_base, y error=str_base_sd] {figures/data/data_tradeoff/below.dat};
  \addlegendentry{\shortstack[l]{Structured routes\\Simplified reference}}
  \addplot[proc=blue]   table[x=x, y=str_proc, y error=str_proc_sd] {figures/data/data_tradeoff/below.dat};
  \addlegendentry{\shortstack[l]{Structured routes\\Coordinated terminal procedure}}
\end{groupplot}
\node[anchor=north] at ($(group c1r2.south)!0.5!(group c2r2.south) + (0,-0.75cm)$) {\pgfplotslegendfromname{tradeleg}};
\end{tikzpicture}}
\caption{Simplified reference and coordinated terminal procedure at 130 flights/h. Panels show LoS pairs per simulated run: (a) within and (b) beyond 4 km of the nearest vertiport, (c) demand served, and (d) arrivals below reserve as a percentage of served arrivals. Hatched bars show the reference, which retains vertiport resource checks but omits coordinated terminal flight paths and spacing rules. Solid bars show the coordinated procedure. Orange denotes the point-to-point design and blue the structured-route design. Bars show mean values across ten simulated runs, with error bars of one standard deviation. The reference and procedure configurations use their respective feasible flight connections and the same increased-energy battery.}
\label{fig:tradeoff}
\end{figure}
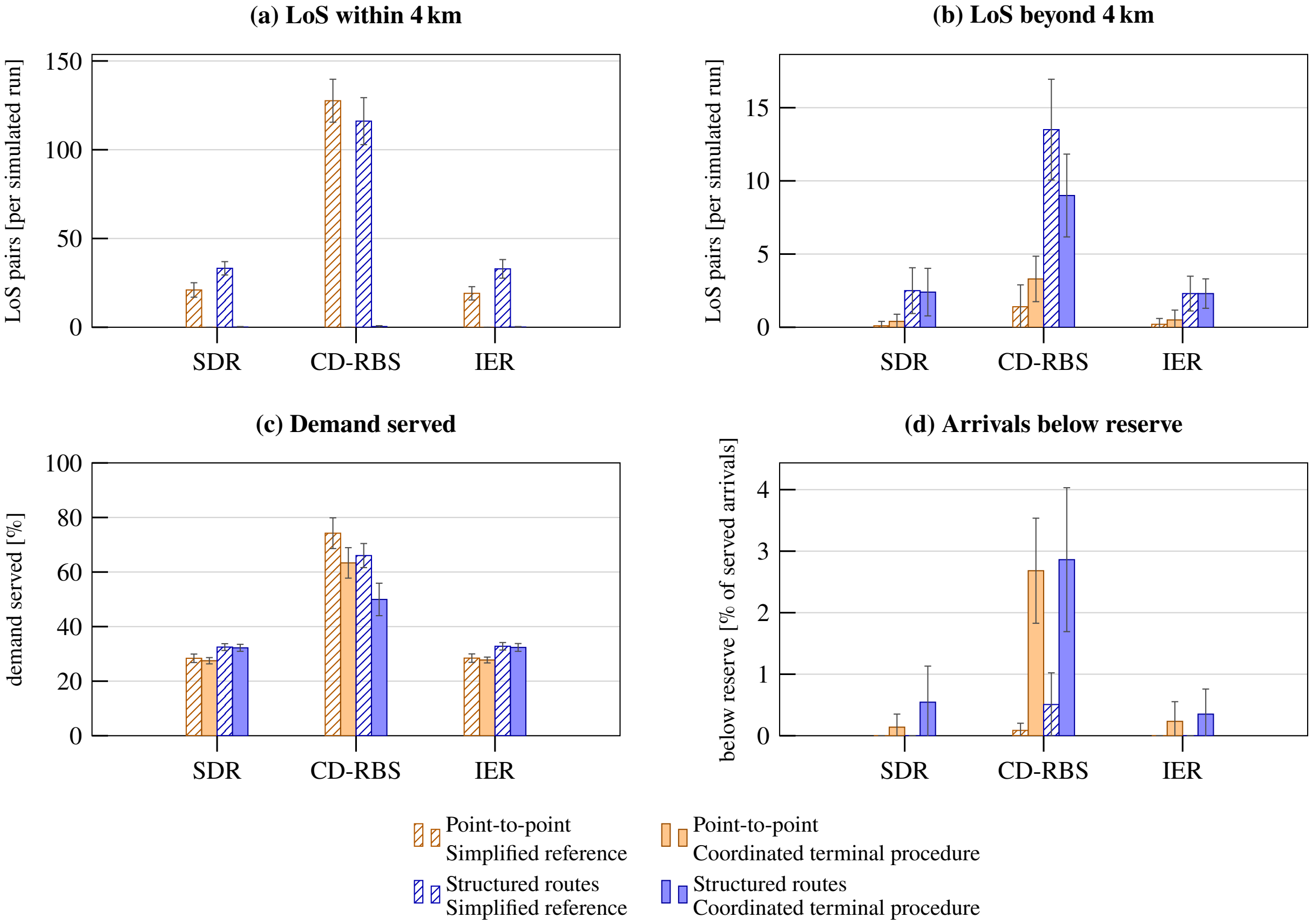

Fig.~\ref{fig:tradeoff} shows that coordinated terminal arrivals
and departures substantially reduce separation violations within
4~km of a vertiport.
This reduction occurs with all three strategic conflict-management
strategies in both airspace designs.
Its effects on demand served and arrival reserves, however,
depend on the strategic method.

With the point-to-point design, no separation violations are
recorded within 4~km when the coordinated procedure is used.
For CD-RBS, this improvement occurs alongside a reduction in
demand served from 74.2\% to 63.3\% and an increase in
below-reserve arrivals from 0.1\% to 2.7\%.
The procedure adds terminal routing and restricts when flights
can approach and depart, increasing ground delay and airborne
holding.
SDR and IER show much smaller changes in demand served.
Both continue to serve about 28\% of requests, with fewer than
1\% of served arrivals below reserve.
Because SDR and IER admit substantially less traffic, their low below-reserve shares must be considered alongside the limited demand served.

With structured routes, the implemented terminal procedure also reduces close-in separation violations, leaving about 0.1--0.4 LoS pairs per simulated run across the three strategic methods.
CD-RBS serves less demand than in the reference configuration,
while its below-reserve share increases from 0.5\% to 2.9\%.
The mean reduction in demand served is larger than with the
point-to-point design: $16.1\pm6.2$ percentage points compared with $10.9\pm1.9$.
These values summarize the reductions calculated separately
for each simulation seed.
SDR and IER remain near 32\% of demand served, again with
fewer than 1\% of served arrivals below reserve.

The separation improvement is concentrated near the vertiports.
Farther than 4~km away, CD-RBS records more LoS pairs with the
procedure in the point-to-point design, but fewer with
structured routes.
Coordinating terminal arrivals and departures therefore does
not produce a uniform reduction in conflicts throughout the
airspace.
It also introduces constraints that can reduce demand served and
increase the energy consumed before landing.
These findings describe the combined terminal rules and their
associated feasible flight connections.
The next subsection examines how throughput and delay change
as demand increases.

\subsection{Throughput and Delay under Increasing Demand}
\label{sec:demand_results}

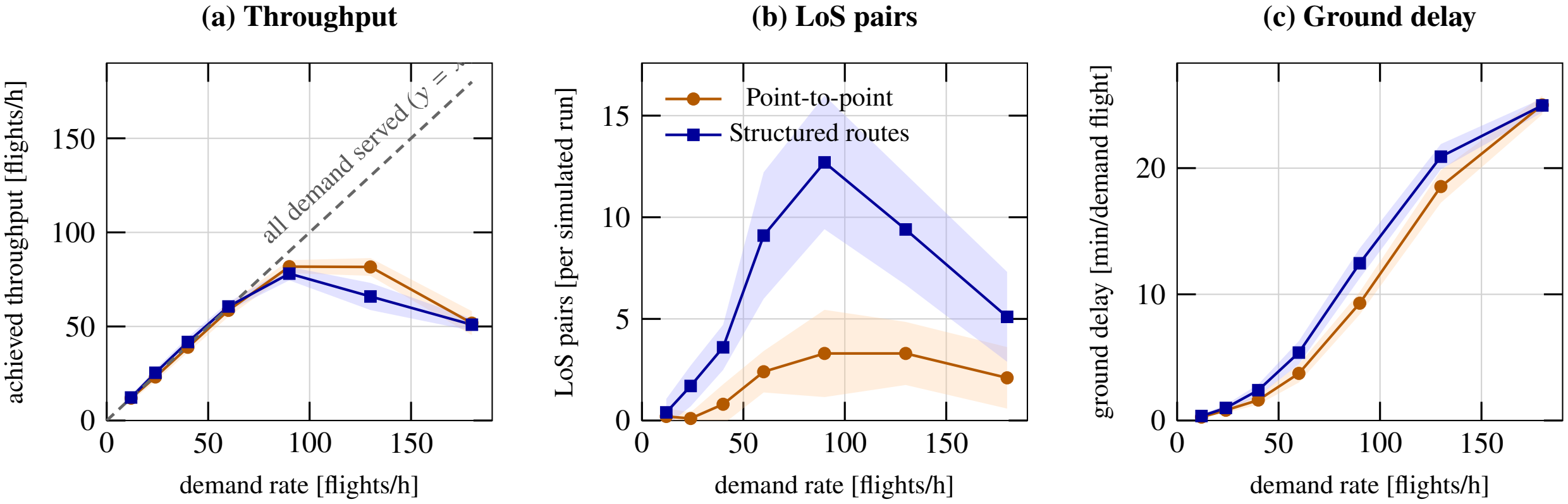
\begin{figure}[t]
  \centering
  \resizebox{\textwidth}{!}{

\begin{tikzpicture}

\begin{groupplot}[
  group style={group size=3 by 1, horizontal sep=1.6cm},
  width=5.7cm, height=5.4cm, xmin=0, xmax=190, ymin=0,
  xlabel={demand rate [flights/h]},
  tick label style={font=\small}, label style={font=\footnotesize},
  major tick length=0.2cm, every tick/.style={black, line width=0.6pt},
  title style={font=\small\bfseries}, grid=major, grid style={gray!35, line width=0.4pt},
  legend style={font=\footnotesize, draw=none, fill=none, at={(0.03,0.97)}, anchor=north west},
]
\nextgroupplot[title={(a) Throughput},
  ylabel={achieved throughput [flights/h]}, ymax=190]
  \addplot[draw=none, forget plot, name path=dSrvLow]
    table[x index=0, y expr=\thisrowno{1}-\thisrowno{2}] {figures/data/demand.dat};
  \addplot[draw=none, forget plot, name path=dSrvHigh]
    table[x index=0, y expr=\thisrowno{1}+\thisrowno{2}] {figures/data/demand.dat};
  \addplot[orange!40, fill opacity=0.32, draw=none, forget plot]
    fill between[of=dSrvLow and dSrvHigh];
  \addplot[orange!70!black, thick, mark=*, mark size=1.6pt]
    table[x index=0, y index=1] {figures/data/demand.dat};
  \addplot[draw=none, forget plot, name path=rSrvLow]
    table[x index=0, y expr=\thisrowno{7}-\thisrowno{8}] {figures/data/demand.dat};
  \addplot[draw=none, forget plot, name path=rSrvHigh]
    table[x index=0, y expr=\thisrowno{7}+\thisrowno{8}] {figures/data/demand.dat};
  \addplot[blue!35, fill opacity=0.32, draw=none, forget plot]
    fill between[of=rSrvLow and rSrvHigh];
  \addplot[blue!60!black, thick, mark=square*, mark size=1.5pt]
    table[x index=0, y index=7] {figures/data/demand.dat};
  \addplot[black!60, densely dashed, line width=0.9pt, domain=0:180, samples=2,
           forget plot] {x}
    node[pos=0.76, sloped, above, font=\footnotesize, text=black!65]
      {all demand served ($y=x$)};
\nextgroupplot[title={(b) LoS pairs},
  ylabel={LoS pairs [per simulated run]}]
  \addplot[draw=none, forget plot, name path=dIntLow]
    table[x index=0, y expr=\thisrowno{3}-\thisrowno{4}] {figures/data/demand.dat};
  \addplot[draw=none, forget plot, name path=dIntHigh]
    table[x index=0, y expr=\thisrowno{3}+\thisrowno{4}] {figures/data/demand.dat};
  \addplot[orange!40, fill opacity=0.32, draw=none, forget plot]
    fill between[of=dIntLow and dIntHigh];
  \addplot[orange!70!black, thick, mark=*, mark size=1.6pt]
    table[x index=0, y index=3] {figures/data/demand.dat};
  \addlegendentry{Point-to-point}
  \addplot[draw=none, forget plot, name path=rIntLow]
    table[x index=0, y expr=\thisrowno{9}-\thisrowno{10}] {figures/data/demand.dat};
  \addplot[draw=none, forget plot, name path=rIntHigh]
    table[x index=0, y expr=\thisrowno{9}+\thisrowno{10}] {figures/data/demand.dat};
  \addplot[blue!35, fill opacity=0.32, draw=none, forget plot]
    fill between[of=rIntLow and rIntHigh];
  \addplot[blue!60!black, thick, mark=square*, mark size=1.5pt]
    table[x index=0, y index=9] {figures/data/demand.dat};
  \addlegendentry{Structured routes}
\nextgroupplot[title={(c) Ground delay},
  ylabel={ground delay [min/demand flight]}]
  \addplot[draw=none, forget plot, name path=dDelLow]
    table[x index=0, y expr=\thisrowno{5}-\thisrowno{6}] {figures/data/demand.dat};
  \addplot[draw=none, forget plot, name path=dDelHigh]
    table[x index=0, y expr=\thisrowno{5}+\thisrowno{6}] {figures/data/demand.dat};
  \addplot[orange!40, fill opacity=0.32, draw=none, forget plot]
    fill between[of=dDelLow and dDelHigh];
  \addplot[orange!70!black, thick, mark=*, mark size=1.6pt]
    table[x index=0, y index=5] {figures/data/demand.dat};
  \addplot[draw=none, forget plot, name path=rDelLow]
    table[x index=0, y expr=\thisrowno{11}-\thisrowno{12}] {figures/data/demand.dat};
  \addplot[draw=none, forget plot, name path=rDelHigh]
    table[x index=0, y expr=\thisrowno{11}+\thisrowno{12}] {figures/data/demand.dat};
  \addplot[blue!35, fill opacity=0.32, draw=none, forget plot]
    fill between[of=rDelLow and rDelHigh];
  \addplot[blue!60!black, thick, mark=square*, mark size=1.5pt]
    table[x index=0, y index=11] {figures/data/demand.dat};
\end{groupplot}
\end{tikzpicture}}
  \caption{CD-RBS performance as demand increases with the coordinated terminal procedure. Panels show (a) throughput, (b) distinct LoS pairs per simulated run, and (c) ground delay per demand flight. Lines show mean values across ten simulated runs, and shaded bands show one standard deviation above and below them. Orange denotes the point-to-point design and blue the structured-route design.}
  \label{fig:demand}
\end{figure}

Fig.~\ref{fig:demand} shows that increasing demand eventually
produces longer ground delays without increasing throughput.
At lower demand rates, nearly all requests are served.
As demand increases, the number of completed flights becomes
limited by departure scheduling and terminal operations.

With the point-to-point design, throughput levels off at
81.8 and 81.6~flights/h for demand rates of 90 and
130~flights/h, respectively.
Ground delay nevertheless increases from 9.3 to 18.5~min
per demand flight.
At 180~flights/h demand, throughput falls to 51.8~flights/h.
Additional requests therefore increase waiting without
producing additional completed flights.

With structured routes, the highest throughput among the tested
rates is 78.1~flights/h at 90~flights/h demand.
Throughput then decreases as demand increases.
At the highest demand rate, ground delay reaches 25.0~min
per demand flight in both designs.
The simplified reference reaches higher throughput maxima,
consistent with the additional restrictions imposed by
coordinated terminal arrivals and departures.

LoS counts also decline at the highest demand rate.
However, fewer flights reach their destinations in these
simulated runs.
Lower absolute conflict counts therefore do not, by themselves,
demonstrate improved separation.
The next comparison examines how the strategic method changes
the amount of demand served and the delays experienced before
and after takeoff.

\subsection{Effects of Strategic Conflict Management}
\label{sec:strategic_results}

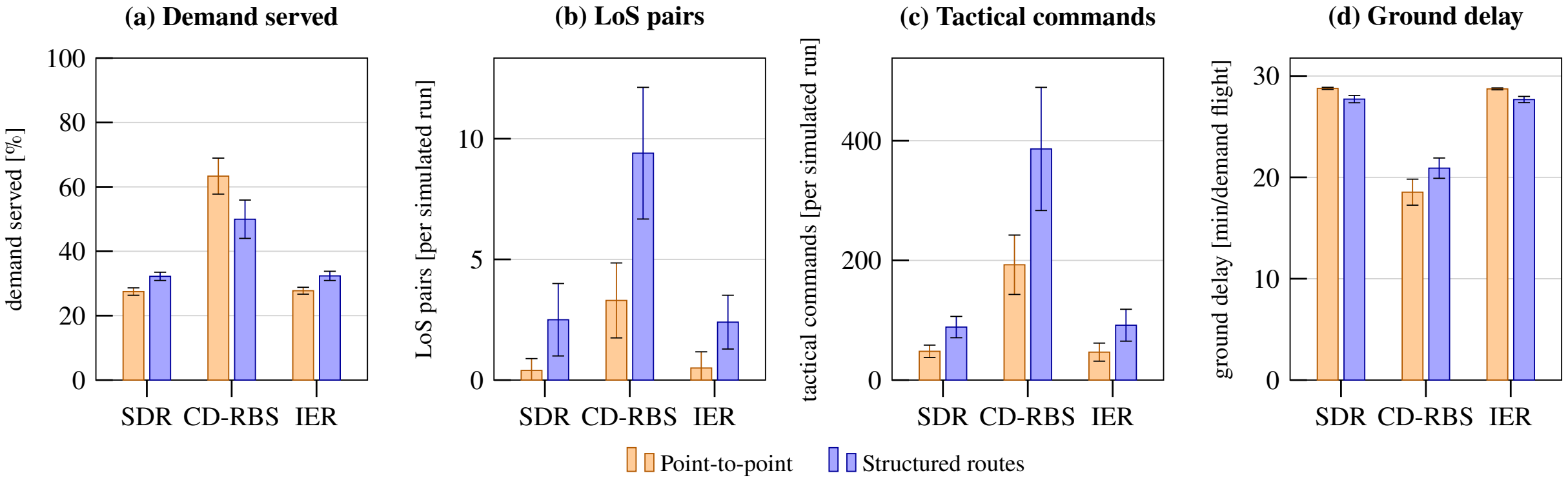
\begin{figure}[t]
  \centering
  \resizebox{\textwidth}{!}{
  \pgfplotsset{compat=1.18}
\usepgfplotslibrary{fillbetween,groupplots}
\usetikzlibrary{calc}

\begin{tikzpicture}
\begin{groupplot}[
  group style={group size=4 by 1, horizontal sep=1.5cm},
  width=4.8cm, height=5.4cm, ymin=0, ybar, /pgf/bar width=7pt,
  xtick={0,1,2}, xticklabels={SDR, CD-RBS, IER}, enlarge x limits=0.3,
  tick label style={font=\small}, ylabel style={font=\footnotesize},
  major tick length=0.2cm, every tick/.style={black, line width=0.6pt},
  xtick pos=bottom, ytick pos=left,
  title style={font=\small\bfseries}, ymajorgrids, grid style={gray!35, line width=0.4pt},
  error bars/y dir=both, error bars/y explicit,
]
\nextgroupplot[title={(a) Demand served}, ylabel={demand served [\%]}, ymax=100,
  legend to name=stratleg, legend columns=2,
  legend style={font=\footnotesize, draw=none, /tikz/every even column/.append style={column sep=10pt}}]
  \addplot[fill=orange!40, draw=orange!70!black] table[x index=0, y index=1, y error index=2] {figures/data/strategic.dat};
  \addlegendentry{Point-to-point}
  \addplot[fill=blue!35, draw=blue!60!black] table[x index=0, y index=9, y error index=10] {figures/data/strategic.dat};
  \addlegendentry{Structured routes}
\nextgroupplot[title={(b) LoS pairs}, ylabel={LoS pairs [per simulated run]}]
  \addplot[fill=orange!40, draw=orange!70!black] table[x index=0, y index=3, y error index=4] {figures/data/strategic.dat};
  \addplot[fill=blue!35, draw=blue!60!black] table[x index=0, y index=11, y error index=12] {figures/data/strategic.dat};
\nextgroupplot[title={(c) Tactical commands}, ylabel={tactical commands [per simulated run]}]
  \addplot[fill=orange!40, draw=orange!70!black] table[x index=0, y index=5, y error index=6] {figures/data/strategic.dat};
  \addplot[fill=blue!35, draw=blue!60!black] table[x index=0, y index=13, y error index=14] {figures/data/strategic.dat};
\nextgroupplot[title={(d) Ground delay}, ylabel={ground delay [min/demand flight]}]
  \addplot[fill=orange!40, draw=orange!70!black] table[x index=0, y index=7, y error index=8] {figures/data/strategic.dat};
  \addplot[fill=blue!35, draw=blue!60!black] table[x index=0, y index=15, y error index=16] {figures/data/strategic.dat};
\end{groupplot}
\node[anchor=north] at ($(group c2r1.south)!0.5!(group c3r1.south) + (0,-0.6cm)$) {\pgfplotslegendfromname{stratleg}};
\end{tikzpicture}
  }
  \caption{Strategic conflict-management comparison at 130 flights/h with the coordinated terminal procedure. Panels show (a) demand served, (b) distinct LoS pairs, (c) tactical commands, and (d) ground delay. Counts are per simulated run, and delay is per demand flight. Bars show mean values across ten simulated runs, with error bars of one standard deviation. Orange denotes the point-to-point design and blue the structured-route design.}
  \label{fig:schedulers}
\end{figure}

\begin{table}[t]
    \centering
    \resizebox{\textwidth}{!}{

\begin{tabular}{l rrr rrr}
\toprule
 & \multicolumn{3}{c}{Point-to-point} & \multicolumn{3}{c}{Structured routes} \\
\cmidrule(lr){2-4}\cmidrule(lr){5-7}
 & SDR & CD-RBS & IER & SDR & CD-RBS & IER \\
\midrule
Demand served [\%] & 27.5\,{\scriptsize$\pm$1.2} & \textbf{63.3}\,{\scriptsize$\pm$5.6} & 27.7\,{\scriptsize$\pm$1.1} & 32.2\,{\scriptsize$\pm$1.3} & \textbf{50.0}\,{\scriptsize$\pm$6.0} & 32.4\,{\scriptsize$\pm$1.4} \\
Cancelled on ground [\%] & 71.8\,{\scriptsize$\pm$1.2} & 36.4\,{\scriptsize$\pm$5.6} & 71.5\,{\scriptsize$\pm$1.0} & 67.3\,{\scriptsize$\pm$1.5} & 49.7\,{\scriptsize$\pm$6.1} & 67.1\,{\scriptsize$\pm$1.6} \\
Strategic delay [min/demand flight] & 23.7\,{\scriptsize$\pm$0.2} & \textbf{9.8}\,{\scriptsize$\pm$1.3} & 23.5\,{\scriptsize$\pm$0.2} & 21.4\,{\scriptsize$\pm$0.4} & \textbf{13.1}\,{\scriptsize$\pm$1.7} & 21.3\,{\scriptsize$\pm$0.4} \\
Holding [min/demand flight] & \textbf{0.2}\,{\scriptsize$\pm$0.0} & 1.5\,{\scriptsize$\pm$0.2} & \textbf{0.2}\,{\scriptsize$\pm$0.0} & \textbf{0.4}\,{\scriptsize$\pm$0.1} & 1.3\,{\scriptsize$\pm$0.3} & \textbf{0.4}\,{\scriptsize$\pm$0.0} \\
LoS pairs per simulated run & \textbf{0.4}\,{\scriptsize$\pm$0.5} & 3.3\,{\scriptsize$\pm$1.6} & 0.5\,{\scriptsize$\pm$0.7} & 2.5\,{\scriptsize$\pm$1.5} & 9.4\,{\scriptsize$\pm$2.7} & \textbf{2.4}\,{\scriptsize$\pm$1.1} \\
LoS pairs beyond 4\,km per simulated run & \textbf{0.4}\,{\scriptsize$\pm$0.5} & 3.3\,{\scriptsize$\pm$1.6} & 0.5\,{\scriptsize$\pm$0.7} & 2.4\,{\scriptsize$\pm$1.6} & 9.0\,{\scriptsize$\pm$2.8} & \textbf{2.3}\,{\scriptsize$\pm$1.0} \\
Arrivals below reserve [\%] & \textbf{0.1}\,{\scriptsize$\pm$0.2} & 2.7\,{\scriptsize$\pm$0.9} & 0.2\,{\scriptsize$\pm$0.3} & 0.5\,{\scriptsize$\pm$0.6} & 2.9\,{\scriptsize$\pm$1.2} & \textbf{0.4}\,{\scriptsize$\pm$0.4} \\
Flights reaching reserve while holding & 0.1\,{\scriptsize$\pm$0.3} & 6.6\,{\scriptsize$\pm$3.4} & 0.1\,{\scriptsize$\pm$0.3} & 0.6\,{\scriptsize$\pm$1.2} & 5.6\,{\scriptsize$\pm$3.0} & 0.3\,{\scriptsize$\pm$0.5} \\
Arrivals with $<$5\,min holding endurance remaining & 0.7\,{\scriptsize$\pm$0.8} & 16.0\,{\scriptsize$\pm$5.0} & 0.7\,{\scriptsize$\pm$0.6} & 1.7\,{\scriptsize$\pm$1.6} & 13.5\,{\scriptsize$\pm$4.7} & 1.1\,{\scriptsize$\pm$1.2} \\
\bottomrule
\end{tabular}
}
    \caption{Strategic conflict-management comparison at 130 flights/h. Entries give mean values $\pm$ standard deviation across ten simulated runs. Delay and holding are averaged over all demand flights. Below-reserve percentages include only arrivals at the intended destination. Counts are per simulated run. Within each design, bold identifies the highest demand served and the lowest strategic delay, holding, LoS count, and below-reserve percentage. 
    }
  \label{tab:risk}
\end{table}

Fig.~\ref{fig:schedulers} and Table~\ref{tab:risk} show a similar
strategic trade-off in both airspace designs.
CD-RBS serves more demand with less ground delay, but produces
more airborne holding and separation violations.
SDR and IER limit these airborne effects while leaving a much
larger fraction of requests unserved.

With the point-to-point design, CD-RBS serves 63.3\% of demand,
compared with about 28\% for SDR and IER.
Its holding time averages 1.5~min per demand flight, compared
with 0.2~min for the other two methods.
It also records more LoS pairs.
Thus, the additional demand served comes with more waiting after takeoff and more separation violations.

With structured routes, CD-RBS serves 50.0\% of demand,
while SDR and IER serve about 32\%.
The advantage of CD-RBS in demand served is therefore smaller than with the point-to-point design.
Holding and LoS counts nevertheless remain higher with CD-RBS,
so the underlying trade-off persists.

SDR and IER cancel about 67--72\% of requests on the ground.
Their low airborne holding and conflict counts must therefore
be interpreted alongside this substantial restriction on service.
Table~\ref{tab:risk} also distinguishes strategic delay from
total ground delay, which includes waiting for origin-vertiport availability and separation from approaching traffic.

The tactical layer issues more commands with CD-RBS in both
designs, indicating more frequent intervention.
These commands are not counts of successfully resolved conflicts.
Recorded LoS pairs provide a separate measure of separation
violations, but the aggregate results do not identify how many
predicted conflicts each command prevented.

IER remains close to SDR despite its additional passage-time
constraints at intersections and merging locations.
This similarity is consistent with their shared departure restrictions, which already strongly limit airborne traffic.
However, it does not establish that intersection-time constraints would
remain unimportant with a less restrictive departure policy.

\subsection{Spatial and Flight-Phase Distribution of Separation Violations}
\label{sec:los_distribution}

\begin{figure}[t]
  \centering
 \resizebox{\textwidth}{!}{

\pgfplotsset{compat=1.18}
\usepgfplotslibrary{groupplots}

\begin{tikzpicture}
\begin{groupplot}[
  group style={group size=3 by 1, horizontal sep=1.6cm},
  width=5.9cm, height=5.6cm, ymin=0, ybar, /pgf/bar width=6pt,
  tick label style={font=\small}, label style={font=\footnotesize},
  major tick length=0.2cm, every tick/.style={black, line width=0.6pt},
  xtick pos=bottom, ytick pos=left,
  title style={font=\small\bfseries}, ymajorgrids, grid style={gray!35, line width=0.4pt},
  error bars/y dir=both, error bars/y explicit,
  legend style={font=\footnotesize, draw=none, at={(0.97,0.97)}, anchor=north east},
  x tick label style={font=\small, rotate=32, anchor=north east},
]
\nextgroupplot[title={(a) Aircraft phase at LoS}, ylabel={LoS observations [per simulated run]},
               xtick={0,...,5}, xticklabels={climb,cruise,descent,hold,approach,other}]
  \addplot[fill=orange!40, draw=orange!70!black] table[x index=0, y index=1, y error index=2] {figures/data/phase.dat};
  \addlegendentry{Point-to-point}
  \addplot[fill=blue!35, draw=blue!60!black] table[x index=0, y index=3, y error index=4] {figures/data/phase.dat};
  \addlegendentry{Structured routes}
\nextgroupplot[title={(b) Proximity to a vertiport}, ylabel={LoS pairs [per simulated run]},
               xlabel={distance band [km]}, xtick={0,...,5},
               xticklabels={0--4,4--10,10--20,20--40,40--80,80--200}]
  \addplot[fill=orange!40, draw=orange!70!black] table[x index=0, y index=1, y error index=2] {figures/data/distance.dat};
  \addplot[fill=blue!35, draw=blue!60!black] table[x index=0, y index=3, y error index=4] {figures/data/distance.dat};
\nextgroupplot[title={(c) Airport terminal airspace}, ylabel={LoS pairs [per simulated run]}, /pgf/bar width=4pt,
               x tick label style={font=\small, rotate=60, anchor=north east},
               xtick={0,1,2,3,4,5,6,7,8,9}, xticklabels={0A9,CHA,DKX,GKT,M54,MBT,MQY,RZR,THA,TRI}]
  \addplot[fill=orange!40, draw=orange!70!black] table[x index=0, y index=1, y error index=2] {figures/data/port_intr.dat};
  \addplot[fill=blue!35, draw=blue!60!black] table[x index=0, y index=3, y error index=4] {figures/data/port_intr.dat};
\end{groupplot}
\end{tikzpicture}
 }
  \caption{Location and flight phases of LoS pairs with CD-RBS at 130 flights/h. Panel (a) counts each eVTOL separately, giving two phase observations per pair. Panels (b) and (c) count each pair once by distance from and identity of the nearest vertiport. Descent includes routing toward terminal entry points. Bars show mean values across ten simulated runs, with error bars of one standard deviation. Orange denotes the point-to-point design and blue the structured-route design.}
  \label{fig:where}
\end{figure}
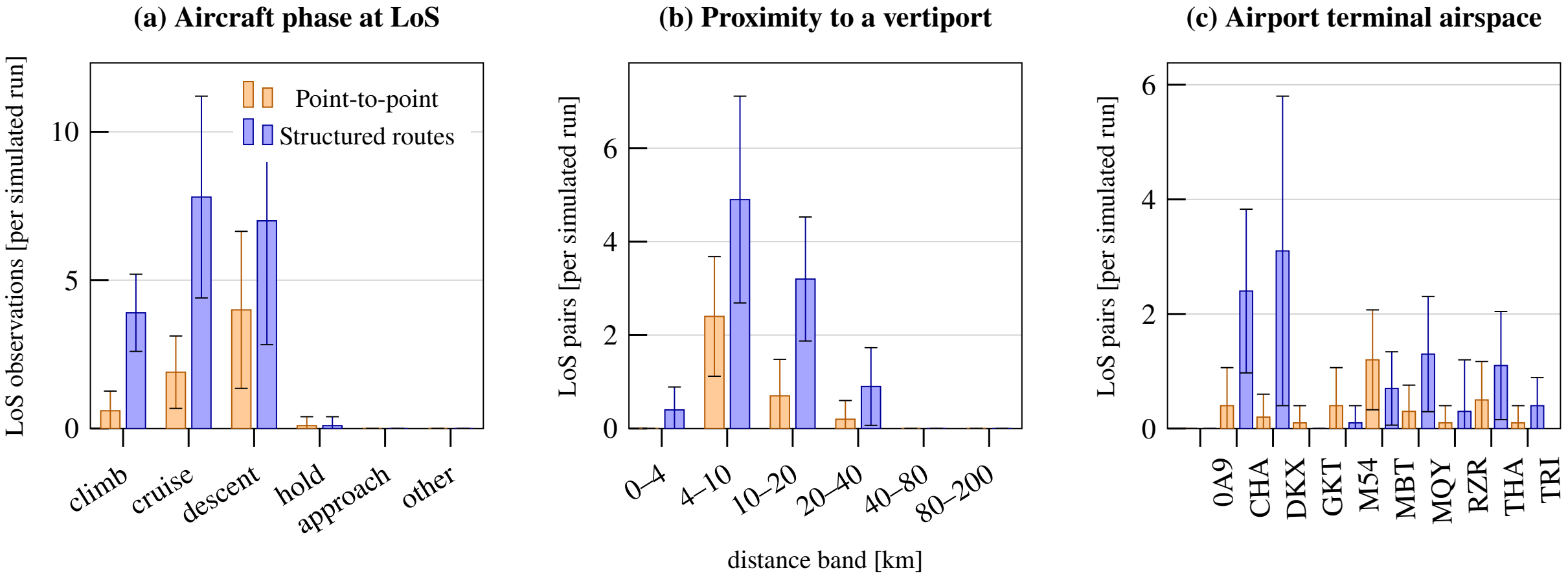

Fig.~\ref{fig:where} shows that most remaining LoS pairs with
CD-RBS occur beyond the 4~km final approach boundary.
About 94\% occur 4--20~km from the nearest vertiport with the
point-to-point design, compared with 86\% with structured routes.
These locations can still lie within the terminal procedure,
where incoming flights converge toward their entry points.

The flight-phase distribution helps distinguish the two designs.
Each LoS pair contributes two phase observations, one for each
eVTOL at its first recorded violation.
With the point-to-point design, descent contributes the largest
number of observations, followed by cruise.
The descent category includes routing toward terminal entry points.

With structured routes, cruise and descent contribute similar
numbers of observations, with cruise slightly higher.
The remaining violations therefore involve both traffic in cruise
and traffic descending toward the terminal procedure.
Holding contributes only 0.1 observations per simulated run
in either design, and no approach-phase observations are recorded.

These results show that coordinating holding and final approach
does not remove all conflicts involving incoming traffic.
Separation beyond the final approach boundary remains an issue.
At the same time, the small number of violations during holding
does not eliminate the energy consumed there.
The next subsection examines the combined effects of inbound
flight requirements and holding on arrival reserves.

\subsection{Arrival Reserve Margins}
\label{sec:arrival_reserve_margin}

\begin{figure}[t]
    \centering
   \resizebox{\textwidth}{!}{

\pgfplotsset{compat=1.18}
\usepgfplotslibrary{groupplots}

\begin{tikzpicture}
\begin{groupplot}[
  group style={group size=2 by 3, horizontal sep=2.0cm, vertical sep=0.45cm},
  width=8.2cm, height=4.4cm, ybar, /pgf/bar width=5pt,
  error bars/y dir=both, error bars/y explicit,
  tick label style={font=\small}, ylabel style={font=\footnotesize},
  major tick length=0.2cm, every tick/.style={black, line width=0.6pt},
  xtick pos=bottom, ytick pos=left,
  title style={font=\small\bfseries}, ymajorgrids, grid style={gray!35, line width=0.4pt},
  xtick={0,1,2,3,4,5,6,7,8,9}, xticklabels={0A9,CHA,DKX,GKT,M54,MBT,MQY,RZR,THA,TRI}, enlarge x limits=0.06,
  x tick label style={font=\small, rotate=40, anchor=north east},
  legend style={font=\footnotesize, draw=none, at={(1.13,1.28)}, anchor=south, legend columns=2,
                /tikz/every even column/.append style={column sep=0.6cm}},
]
\nextgroupplot[title={(a) Arrival reserve margin}, ylabel={median reserve margin [pp]}, ymin=-10, ymax=62, xticklabels={},
  extra y ticks={0}, extra y tick labels={}, extra y tick style={grid=major, grid style={red!70!black, dashed, thick}}]
  \addplot[fill=orange!40, draw=orange!70!black] table[x index=0, y index=1, y error index=2] {figures/data/data_paired_terminal/port_reserve.dat};
  \addlegendentry{Point-to-point}
  \addplot[fill=blue!35, draw=blue!60!black] table[x index=0, y index=5, y error index=6] {figures/data/data_paired_terminal/port_reserve.dat};
  \addlegendentry{Structured routes}
\nextgroupplot[title={(b) Arrivals below reserve}, ylabel={below reserve [\%]}, ymin=0, ymax=20, xticklabels={}]
  \addplot[fill=orange!40, draw=orange!70!black] table[x index=0, y index=3, y error index=4] {figures/data/data_paired_terminal/port_reserve.dat};
  \addplot[fill=blue!35, draw=blue!60!black] table[x index=0, y index=7, y error index=8] {figures/data/data_paired_terminal/port_reserve.dat};
\nextgroupplot[title={}, ylabel={median reserve margin [pp]}, ymin=-10, ymax=62, xticklabels={},
  extra y ticks={0}, extra y tick labels={}, extra y tick style={grid=major, grid style={red!70!black, dashed, thick}}]
  \addplot[fill=orange!40, draw=orange!70!black] table[x index=0, y index=1, y error index=2] {figures/data/port_reserve.dat};
  
  \addplot[fill=blue!35, draw=blue!60!black] table[x index=0, y index=5, y error index=6] {figures/data/port_reserve.dat};
  
\nextgroupplot[title={}, ylabel={below reserve [\%]}, ymin=0, ymax=20, xticklabels={}]
  \addplot[fill=orange!40, draw=orange!70!black] table[x index=0, y index=3, y error index=4] {figures/data/port_reserve.dat};
  \addplot[fill=blue!35, draw=blue!60!black] table[x index=0, y index=7, y error index=8] {figures/data/port_reserve.dat};
\nextgroupplot[title={}, ylabel={median reserve margin [pp]}, ymin=-10, ymax=62,
  extra y ticks={0}, extra y tick labels={}, extra y tick style={grid=major, grid style={red!70!black, dashed, thick}}]
  \addplot[fill=orange!40, draw=orange!70!black] table[x index=0, y index=1, y error index=2] {figures/data/data_paired_scm2/port_reserve.dat};
  
  \addplot[fill=blue!35, draw=blue!60!black] table[x index=0, y index=5, y error index=6] {figures/data/data_paired_scm2/port_reserve.dat};
  
\nextgroupplot[title={}, ylabel={below reserve [\%]}, ymin=0, ymax=20]
  \addplot[fill=orange!40, draw=orange!70!black] table[x index=0, y index=3, y error index=4] {figures/data/data_paired_scm2/port_reserve.dat};
  \addplot[fill=blue!35, draw=blue!60!black] table[x index=0, y index=7, y error index=8] {figures/data/data_paired_scm2/port_reserve.dat};
\end{groupplot}
\foreach \r/\n in {1/SDR, 2/CD-RBS, 3/IER}
  \node[anchor=south, rotate=90, font=\small\bfseries] at ([xshift=-1.25cm]group c1r\r.west) {\n};
\end{tikzpicture}
   }
    \caption{Arrival reserves by destination at 130 flights/h. Rows compare SDR, CD-RBS, and IER. Left panels average the median reserve margins calculated separately in each simulated run. Reserve margin is arrival state of charge minus the reserve threshold, in percentage points (pp) of usable battery energy. The dashed line marks the reserve threshold, equivalent to zero margin. Right panels show the percentage of arrivals at the intended destination below reserve. Bars show mean values across ten simulated runs, with error bars of one standard deviation. Orange denotes the point-to-point design and blue the structured-route design.}
  \label{fig:reserve}
\end{figure}
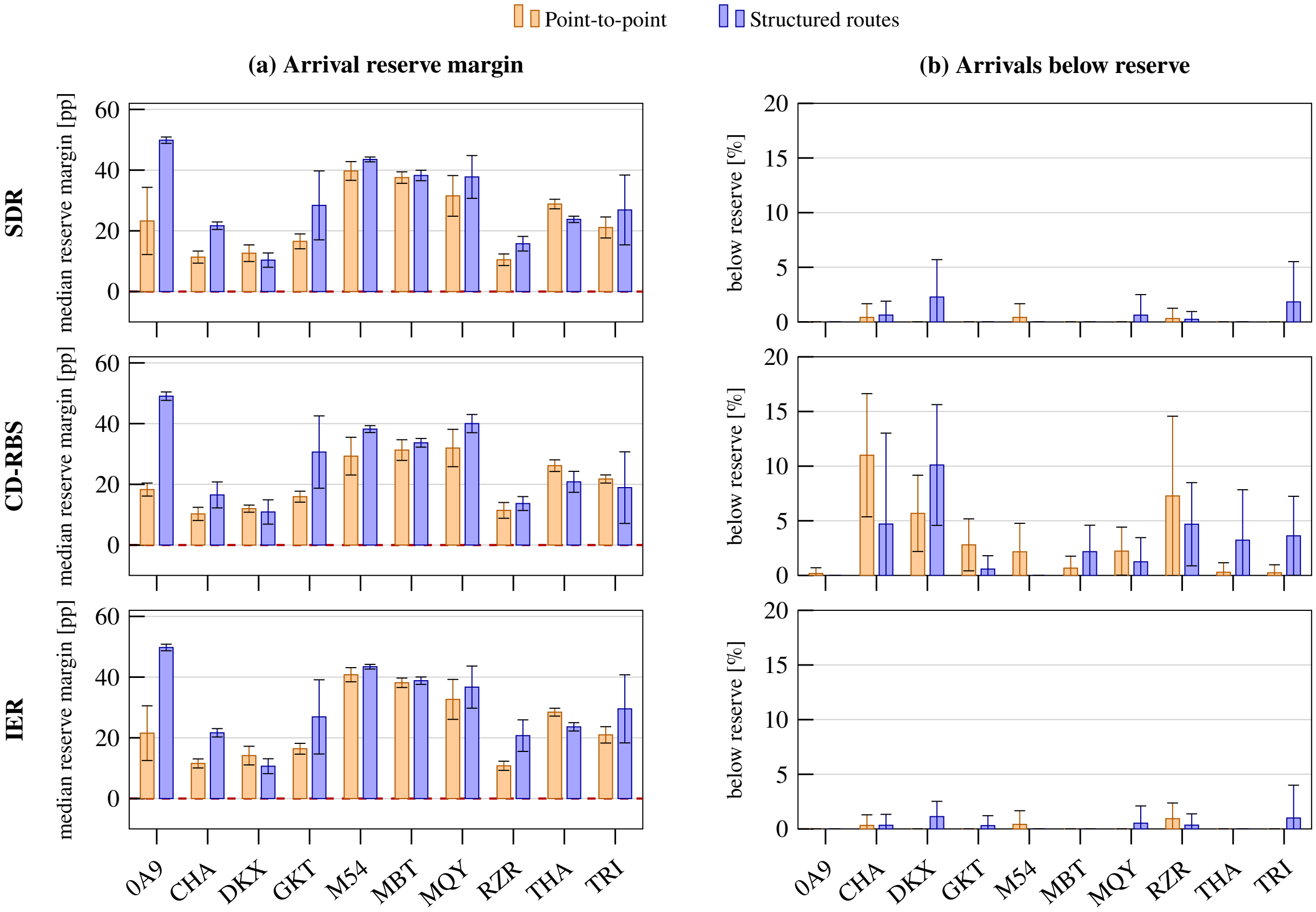

Reserve margin is arrival SoC minus the reserve threshold,
expressed in percentage points of usable battery energy.
For our scenario, the threshold is SoC 0.289.
A negative margin identifies an arrival below reserve.
Fig.~\ref{fig:reserve} shows how these margins and the percentage
of below-reserve arrivals vary by destination.

With the point-to-point design and CD-RBS, CHA has the largest
below-reserve share, followed by RZR and DKX.
These destinations combine relatively long inbound flights
with longer holding time per served arrival.
Nevertheless, their averaged values of the median reserve margins
remain positive.
A positive median therefore does not establish that all flights arrive with the required reserve.
For example, CHA records 11.0\% below-reserve arrivals despite a positive median margin.

With structured routes, DKX has the largest share of below-reserve arrivals.
Its comparison with THA shows why holding duration alone is
insufficient to explain arrival energy.
THA arrivals hold longer, averaging 5.1 min compared with
3.1~min at DKX, but arrive over shorter inbound routes.
THA consequently records fewer below-reserve arrivals,
3.2\% compared with 10.1\%.
Both mission requirements and holding contribute to these differences, and this destination comparison does not isolate their individual effects.

Across all destinations, CD-RBS records below-reserve shares
of 2.7\% with point-to-point routing and 2.9\% with structured routes.
The corresponding shares remain below 1\% with SDR and IER.
These lower shares occur alongside their substantially lower
demand served, as established in the strategic comparison.
The following experiment examines whether changing departure FATO occupancy rates reduces arrival holding and preserves more
energy at landing.

\subsection{Sensitivity to Vertiport Operating Rules}
\label{sec:vertiport_sensitivity}

\begin{table}[ht]
    \centering
    \resizebox{\textwidth}{!}{

\begin{tabular}{l rrrrr}
\toprule
 & \multicolumn{4}{c}{Departure FATO occupancy} & TLOF \\
\cmidrule(lr){2-5}
 & 150\,s & 90\,s & 60\,s & 30\,s & variant \\
\midrule
\multicolumn{6}{l}{\textit{Point-to-point}} \\
CD-RBS: demand served [\%] & 63.3\,{\scriptsize$\pm$5.6} & 64.6\,{\scriptsize$\pm$5.9} & 64.7\,{\scriptsize$\pm$5.9} & \textbf{65.2}\,{\scriptsize$\pm$5.9} & 65.1\,{\scriptsize$\pm$6.1} \\
CD-RBS: holding [min/demand flight] & 1.5\,{\scriptsize$\pm$0.2} & 1.2\,{\scriptsize$\pm$0.2} & 1.1\,{\scriptsize$\pm$0.2} & 1.0\,{\scriptsize$\pm$0.1} & \textbf{0.9}\,{\scriptsize$\pm$0.1} \\
CD-RBS: arrivals below reserve [\%] & 2.7\,{\scriptsize$\pm$0.9} & 1.6\,{\scriptsize$\pm$0.8} & 1.1\,{\scriptsize$\pm$0.6} & 1.1\,{\scriptsize$\pm$0.7} & \textbf{0.8}\,{\scriptsize$\pm$0.6} \\
CD-RBS: flights reaching reserve while holding & 6.6\,{\scriptsize$\pm$3.4} & 4.4\,{\scriptsize$\pm$3.3} & 2.3\,{\scriptsize$\pm$1.8} & 2.4\,{\scriptsize$\pm$2.2} & 1.6\,{\scriptsize$\pm$1.4} \\
CD-RBS: LoS pairs per simulated run & 3.3\,{\scriptsize$\pm$1.6} & \textbf{2.8}\,{\scriptsize$\pm$1.2} & 3.4\,{\scriptsize$\pm$1.9} & 4.2\,{\scriptsize$\pm$2.1} & 3.8\,{\scriptsize$\pm$1.2} \\
SDR: LoS pairs per simulated run & \textbf{0.4}\,{\scriptsize$\pm$0.5} & 0.7\,{\scriptsize$\pm$0.6} & 0.9\,{\scriptsize$\pm$0.5} & 0.6\,{\scriptsize$\pm$0.7} & 0.5\,{\scriptsize$\pm$0.5} \\
IER: LoS pairs per simulated run & \textbf{0.5}\,{\scriptsize$\pm$0.7} & 0.6\,{\scriptsize$\pm$0.7} & \textbf{0.5}\,{\scriptsize$\pm$0.7} & 0.8\,{\scriptsize$\pm$1.0} & 0.8\,{\scriptsize$\pm$0.7} \\
\addlinespace
\multicolumn{6}{l}{\textit{Structured routes}} \\
CD-RBS: demand served [\%] & 50.0\,{\scriptsize$\pm$6.0} & 50.8\,{\scriptsize$\pm$6.0} & 50.8\,{\scriptsize$\pm$6.1} & 51.0\,{\scriptsize$\pm$6.2} & \textbf{51.2}\,{\scriptsize$\pm$6.4} \\
CD-RBS: holding [min/demand flight] & 1.3\,{\scriptsize$\pm$0.3} & 1.2\,{\scriptsize$\pm$0.2} & 1.1\,{\scriptsize$\pm$0.2} & \textbf{1.0}\,{\scriptsize$\pm$0.2} & \textbf{1.0}\,{\scriptsize$\pm$0.2} \\
CD-RBS: arrivals below reserve [\%] & 2.9\,{\scriptsize$\pm$1.2} & 2.1\,{\scriptsize$\pm$0.6} & 2.3\,{\scriptsize$\pm$0.9} & \textbf{1.9}\,{\scriptsize$\pm$0.8} & 2.0\,{\scriptsize$\pm$0.6} \\
CD-RBS: flights reaching reserve while holding & 5.6\,{\scriptsize$\pm$3.0} & 4.0\,{\scriptsize$\pm$3.0} & 5.4\,{\scriptsize$\pm$3.5} & 4.0\,{\scriptsize$\pm$1.8} & 3.9\,{\scriptsize$\pm$2.2} \\
CD-RBS: LoS pairs per simulated run & 9.4\,{\scriptsize$\pm$2.7} & 10.1\,{\scriptsize$\pm$3.5} & 10.3\,{\scriptsize$\pm$2.7} & \textbf{9.3}\,{\scriptsize$\pm$3.1} & 11.2\,{\scriptsize$\pm$3.9} \\
SDR: LoS pairs per simulated run & 2.5\,{\scriptsize$\pm$1.5} & \textbf{2.1}\,{\scriptsize$\pm$1.3} & 2.7\,{\scriptsize$\pm$2.0} & 3.4\,{\scriptsize$\pm$2.5} & 3.4\,{\scriptsize$\pm$2.2} \\
IER: LoS pairs per simulated run & 2.4\,{\scriptsize$\pm$1.1} & \textbf{2.0}\,{\scriptsize$\pm$1.3} & 2.7\,{\scriptsize$\pm$2.4} & 2.4\,{\scriptsize$\pm$1.7} & 2.9\,{\scriptsize$\pm$1.5} \\
\addlinespace
\bottomrule
\end{tabular}
}
    \caption{Effect of departure FATO occupancy and TLOF use at 130 flights/h. Entries give mean values $\pm$ standard deviation across ten simulated runs. Holding is per demand flight, and below-reserve percentages include arrivals at the intended destination. Counts are per simulated run. Bold identifies the highest demand served and the lowest holding, below-reserve percentage, and LoS count in each row. Tied values after rounding are all bold. The TLOF variant also requires a free TLOF before arrival clearance. The arriving eVTOL occupies that TLOF after touchdown.}
  \label{tab:departure}
\end{table}

Table~\ref{tab:departure} shows that shortening departure FATO
occupancy duration primarily reduces holding and below-reserve arrivals.
This time interval determines how soon the FATO can be assigned again
after takeoff.
Shortening it can allow an arrival to begin its approach sooner, although the coordinated arrival and departure spacing rules still apply.

With the point-to-point design and CD-RBS, reducing occupancy
from 150 to 60~s lowers holding from 1.5 to 1.1~min per demand
flight and below-reserve arrivals from 2.7\% to 1.1\%.
Demand served changes more modestly, from 63.3\% to 64.7\%, while the mean LoS count remains near three pairs per simulated run.
The TLOF variant produces still lower holding and below-reserve shares, but also changes arrival resource requirements.
Therefore, its effects cannot be attributed solely to removing departure FATO occupancy.

With structured routes, shorter occupancy time also reduces holding
and below-reserve arrivals relative to the 150~s case.
The changes in demand served are small, and LoS counts do not vary monotonically with occupancy duration.
The results therefore do not establish a consistent increase in separation violations as departure occupancy decreases.

Across both designs, departure FATO occupancy influences how long arrivals wait and how much energy they retain at landing.
Shortening this interval provides only a modest increase in
demand served in the tested cases.
FATO occupancy is consequently an important modeling assumption, but changing it alone does not remove the other constraints on the number of flights served.

\subsection{Effect of the Tactical Energy Reserve Check}
\label{sec:effect_energy_sequencing}

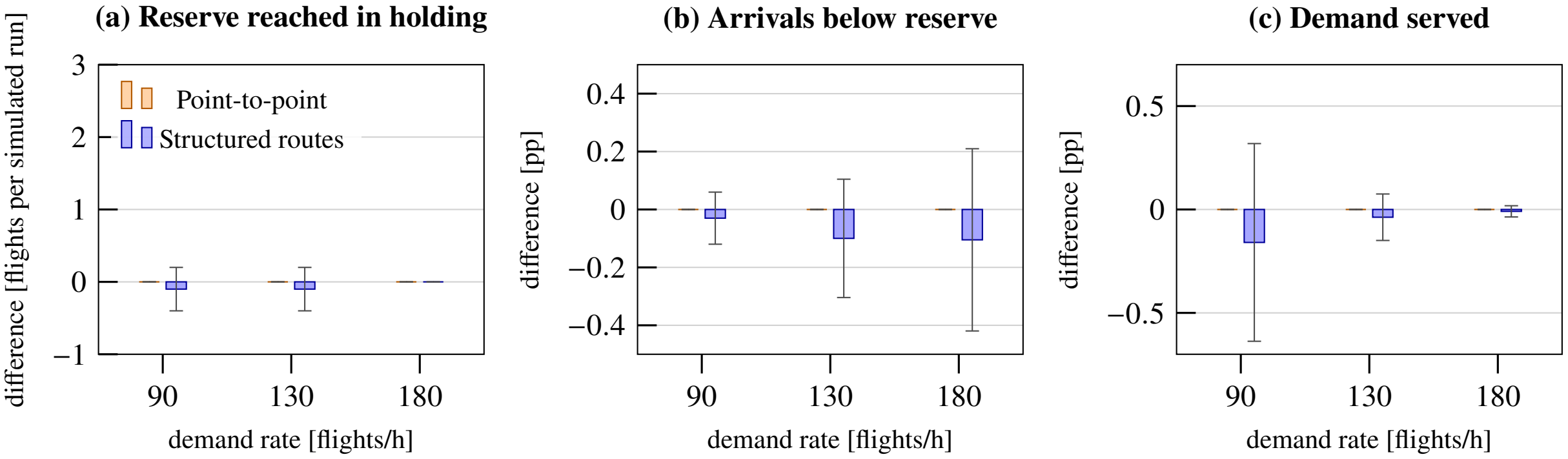
\begin{figure}
    \centering
    \resizebox{\textwidth}{!}{

\pgfplotsset{compat=1.18}
\usepgfplotslibrary{groupplots}

\begin{tikzpicture}
\begin{groupplot}[
  group style={group size=3 by 1, horizontal sep=1.6cm, vertical sep=1.5cm},
  width=5.6cm, height=4.6cm,
  ybar, /pgf/bar width=6pt,
  xtick={0,1,2}, xticklabels={90,130,180},
  enlarge x limits=0.25,
  tick label style={font=\small}, label style={font=\footnotesize},
  major tick length=0.2cm, every tick/.style={black, line width=0.6pt},
  xtick pos=bottom, ytick pos=left,
  title style={font=\small\bfseries},
  ymajorgrids, grid style={gray!35, line width=0.4pt},
  error bars/y dir=both, error bars/y explicit,
  error bars/error bar style={black!70},
  legend style={font=\footnotesize, draw=none, fill=white, fill opacity=0.85,
                text opacity=1, at={(0.03,0.97)}, anchor=north west},
]
\nextgroupplot[title={(a) Reserve reached in holding}, ylabel={difference [flights per simulated run]},
  ymin=-1, ymax=3, xlabel={demand rate [flights/h]}]
  \addplot[fill=orange!40, draw=orange!70!black] table[x index=0, y index=2, y error index=3] {figures/data/tac.dat};
  \addlegendentry{Point-to-point}
  \addplot[fill=blue!35, draw=blue!60!black] table[x index=0, y index=4, y error index=5] {figures/data/tac.dat};
  \addlegendentry{Structured routes}
\nextgroupplot[title={(b) Arrivals below reserve}, ylabel={difference [pp]}, ymin=-0.5, ymax=0.5,
  xlabel={demand rate [flights/h]}]
  \addplot[fill=orange!40, draw=orange!70!black] table[x index=0, y index=6, y error index=7] {figures/data/tac.dat};
  \addplot[fill=blue!35, draw=blue!60!black] table[x index=0, y index=8, y error index=9] {figures/data/tac.dat};
\nextgroupplot[title={(c) Demand served}, ylabel={difference [pp]}, ymin=-0.7, ymax=0.7,
  xlabel={demand rate [flights/h]}]
  \addplot[fill=orange!40, draw=orange!70!black] table[x index=0, y index=10, y error index=11] {figures/data/tac.dat};
  \addplot[fill=blue!35, draw=blue!60!black] table[x index=0, y index=12, y error index=13] {figures/data/tac.dat};
\end{groupplot}
\end{tikzpicture}
    }
    \caption{Effect of disabling the tactical energy reserve check with CD-RBS and the coordinated terminal procedure. Each pair uses identical flight requests, with the check disabled in one simulated run and enabled in the other. Differences are calculated as disabled minus enabled. Panels show (a) flights reaching reserve while holding per simulated run, (b) arrivals below reserve, and (c) demand served. Percentage differences are in percentage points (pp). Bars show mean values across ten pairs of simulated runs, with error bars of one standard deviation. Orange denotes the point-to-point design and blue the structured-route design.}
  \label{fig:ablation}
\end{figure}

\begin{table}[ht]
    \centering
    \resizebox{\textwidth}{!}{

\begin{tabular}{l r rrr}
\toprule
Airspace design & Demand rate [flights/h] & Reserve-reaching flights & Below reserve [pp] & Demand served [pp] \\
\midrule
Point-to-point & 90 & +0.00\,{\scriptsize$\pm$0.00} & +0.00\,{\scriptsize$\pm$0.00} & +0.00\,{\scriptsize$\pm$0.00} \\
 & 130 & +0.00\,{\scriptsize$\pm$0.00} & +0.00\,{\scriptsize$\pm$0.00} & +0.00\,{\scriptsize$\pm$0.00} \\
 & 180 & +0.00\,{\scriptsize$\pm$0.00} & +0.00\,{\scriptsize$\pm$0.00} & +0.00\,{\scriptsize$\pm$0.00} \\
Structured routes & 90 & -0.10\,{\scriptsize$\pm$0.30} & -0.03\,{\scriptsize$\pm$0.09} & -0.16\,{\scriptsize$\pm$0.48} \\
 & 130 & -0.10\,{\scriptsize$\pm$0.30} & -0.10\,{\scriptsize$\pm$0.20} & -0.04\,{\scriptsize$\pm$0.11} \\
 & 180 & +0.00\,{\scriptsize$\pm$0.00} & -0.10\,{\scriptsize$\pm$0.31} & -0.01\,{\scriptsize$\pm$0.03} \\
\bottomrule
\end{tabular}
}
    \caption{Changes when the tactical energy reserve check is disabled with CD-RBS. Entries give mean values $\pm$ standard deviation of disabled-minus-enabled differences across ten pairs of simulated runs. Reserve-reaching flights are counted during holding. The percentage-point (pp) columns report changes in arrivals below reserve and demand served. Two decimal places retain the small nonzero differences.}
  \label{tab:ablation}
\end{table}

Fig.~\ref{fig:ablation} and Table~\ref{tab:ablation} show that
the tactical energy reserve check has little effect on aggregate
arrival reserves in the tested scenarios.
Each set of flight requests is simulated with the check enabled
and disabled.
Reported differences subtract the results when this reserve check is enabled from those when disabled, for the same requests.

With the point-to-point design, disabling the check leaves demand served and the reported reserve measures unchanged at all three tested demand rates.
With structured routes, the mean changes in the below-reserve share range from $-0.10$ to $-0.03$ percentage points.
However, the changes are small and do not consistently show better reserves when we use the tactical energy reserve check. 

The tactical energy reserve check nevertheless rejects some proposed tactical maneuvers.
Across 30 structured-route simulated runs, it rejects 12 commands.
In separate simulations with the check disabled, 303 commands are executed despite an energy estimate predicting arrival below reserve.
Though these counts do not describe the same set of encounters, rejecting a command can change subsequent trajectories and the maneuvers proposed later in the flight.

The tactical energy reserve check therefore influences individual tactical decisions
without materially changing the reported arrival reserve measures.

\section{Discussion and Limitations}
\label{sec:discussion}

The results show that terminal coordination, demand served, and arrival energy must be considered together.
The coordinated terminal procedure substantially reduces separation violations close to vertiports, but its routing and spacing rules also restrict when flights can approach and depart.
With CD-RBS, these restrictions reduce demand served and increase the fraction of arrivals below reserve relative to a simplified reference or baseline.
The larger service reduction with structured routes shows that the effects depend on the airspace design and its feasible connections.
The remaining separation violations mainly occur beyond the final approach boundary, indicating a need to coordinate incoming traffic as well as final approach and departures.

The strategic conflict-management comparison identifies a mismatch between scheduled arrival times and the conditions required to land.
CD-RBS estimates arrival-slot intervals from FATO availability and representative turnaround and charging durations.
These estimates do not include the arrival rate imposed by the shared final approach and holding-release rules, so an assigned arrival time does not ensure that a flight can land then.
SDR and IER account for current destination occupancy and inbound traffic, but leave much of the requested demand unserved.
Their lower holding and conflict counts therefore cannot be interpreted as an equivalent level of service with better airborne performance.

Neither airspace design has a strategic method that performs best across all measures.
CD-RBS serves the most demand in both designs, while SDR limits airborne traffic with fewer constraints than IER and produces similar results to it.
The additional intersection-time constraints provide little benefit in these scenarios, but may matter when more traffic is admitted.
A practical direction is to extend arrival-time scheduling to account for the terminal procedure's arrival capacity and each flight's energy requirements.
Departure times could then be selected using predicted landing opportunities and the holding-pattern duration each eVTOL can tolerate while retaining enough energy to approach and land with the required reserve.
Whether this improves service without increasing conflicts or below-reserve arrivals remains to be tested.

The vertiport sensitivity results further distinguish reducing airborne delay from increasing service.
Shorter departure FATO occupancy reduces holding and below-reserve arrivals, but changes demand served only modestly.
FATO occupancy therefore matters without being established as the sole capacity constraint.
The TLOF variant also changes arrival resource requirements, so its effects cannot be attributed only to departures.
Likewise, the small aggregate effect of the tactical energy reserve check indicates that screening individual maneuvers does not address the full energy requirement of the route, terminal procedure, and holding.

Several assumptions limit generalization.
The study evaluates one synthetic ten-vertiport network with uniformly sampled feasible connections, unconstrained aircraft availability, and no empty repositioning.
The airspace designs have different feasible connection sets, and the structured-route reference admits connections excluded when the terminal procedure is used.
Those comparisons therefore include differences in flight demand as well as route geometry and terminal rules.
Ten simulated runs characterize variability for each tested condition, but do not establish performance across networks or demand distributions.
Fixed terminal geometry, no wind, and deterministic flight execution omit operational uncertainty and local airspace constraints.

The coordinated procedure is compared with a simplified reference that retains vertiport availability requirements and tactical conflict resolution but omits coordinated terminal flight paths and spacing rules.
This comparison does not validate the procedure for operational use or establish its performance relative to other arrival-management methods.
Further studies should evaluate alternatives informed by heliport and airport procedures, adapted to eVTOL performance and regional demand.
Neither the modified voltage potential (MVP) implementation nor the chosen separation thresholds establish operational safety or regulatory compliance.
Priority arrivals also require further assessment to determine whether low-energy flights can land safely across a wider range of traffic conditions.

The vehicle and battery assumptions also bound the conclusions.
The earlier range calibration does not independently validate flight-phase power, and the reference aircraft does not reproduce the published range target with the reserve adopted here.
The 450~Wh/kg cell scenario retains pack mass and maximum battery power, but does not establish a complete pack with the assumed energy, thermal, charging, and lifetime characteristics.
Battery losses and charging are approximated, while thermal behavior and aging are not modeled.
Further validation should combine flight-phase power measurements, realistic battery limits, and terminal trajectories subject to wind and execution uncertainty.

\section{Conclusion}
\label{sec:conclusion}

This study developed a regional air mobility simulation that connects traffic management with energy consumption over complete flights.
It combines a full-envelope tilt-rotor eVTOL power model with strategic conflict management, tactical conflict-resolution maneuvers, and coordinated terminal arrivals and departures.

In the ten-vertiport Tennessee scenario, the coordinated terminal procedure substantially reduced separation violations near vertiports in both airspace designs.
Most remaining violations occurred farther out, where traffic is still in cruise or descending toward terminal entry points.
These findings indicate that coordinating final approach and departures should be complemented by managing incoming traffic before holding entry.

The strategic methods showed a similar trade-off in both designs.
Capacity-derived ration-by-schedule served the most demand, but produced more holding, separation violations, and arrivals below reserve.
State-based departure release limited these effects by allowing substantially fewer flights to depart, while its intersection-time-constrained variant provided little additional benefit.
The results therefore support evaluating strategic methods against the demand they serve as well as the delays, conflicts, and arrival reserves they produce.

Shortening departure FATO occupancy reduced holding and below-reserve arrivals, with only modest increases in demand served.
Arrival energy depended on both the inbound mission and holding duration, while the tactical energy reserve check had little effect on aggregate reserve measures.
Improving separation near vertiports therefore did not, by itself, ensure that arrivals retained the required reserve.

Together, these findings motivate departure scheduling that accounts for when each flight can land and how long it can hold while retaining enough energy to complete the approach with the required reserve.
The objective is to serve demand without creating excessive airborne waiting.
This proposed approach requires evaluation across networks, demand patterns, and terminal procedures before operational use.

\section*{Acknowledgments}

This material is based upon work supported by the NASA Aeronautics Research Mission Directorate (ARMD) University Leadership Initiative (ULI) under cooperative agreement number 80NSSC25M7141.

\bibliography{sample}

\clearpage
\appendix
\section*{Appendix}
\section{Vehicle and Procedure Parameters}
\label{app:parameters}

Tables~\ref{tab:vehicle_parameters} and~\ref{tab:procedure_parameters}
document the assumptions and relevant numerical values.
The vehicle represents a Joby S4-class tilt-rotor aircraft.
The values below specify the simulation and should not be interpreted
as a complete set of manufacturer-verified aircraft specifications.
The lift, drag, induced-power, and profile-power relations follow the
principles discussed in Section~\ref{sec:full_power_model}
\cite{Anderson2017,Leishman2006,Johnson2013}.
Those references support the theoretical formulation.
The scenario raises cell-level specific energy to 450~Wh/kg at unchanged pack and vehicle mass, while retaining the propulsion parameters and maximum battery power.

\begingroup
\small
\setlength{\tabcolsep}{4pt}
\begin{longtable}{@{}p{0.32\textwidth}p{0.12\textwidth}p{0.24\textwidth}p{0.25\textwidth}@{}}
\caption{Vehicle parameters used in the simulation. The drag multiplier is fitted during range calibration. Other values are selected inputs or derived quantities. The increased-energy battery is a study assumption.}\label{tab:vehicle_parameters}\\
\toprule
Parameter & Symbol & Value & Basis in the simulation \\
\midrule
\endfirsthead
\multicolumn{4}{l}{\textit{Table~\ref{tab:vehicle_parameters} continued}}\\
\toprule Parameter & Symbol & Value & Basis in the simulation \\
\midrule
\endhead
\bottomrule
\endfoot
\multicolumn{4}{l}{\textit{Mass and geometry}}\\
Empty mass / payload & --- & 1950 / 453 kg & Selected vehicle inputs \\
Total modeled mass & $m$ & 2403 kg & Sum of empty mass and payload \\
Wing area / aspect ratio & $S$, $AR$ & 11.38 m$^2$ / 10.0 & Selected geometry \\
Wing span efficiency & $e$ & 0.85 & Aerodynamic assumption \\
Maximum wing lift coefficient & $C_{L,\max}$ & 1.55 & Aerodynamic limit \\
Wing thickness-to-chord ratio & --- & 0.15 & Geometry input \\
Tail area / thickness-to-chord ratio & --- & 3.0 m$^2$ / 0.18 & Geometry inputs \\
Tail dihedral & --- & $37^\circ$ & Geometry input \\
Fuselage length / diameter & --- & 6.4 / 1.5 m & Geometry inputs \\
Fuselage wetted area & --- & 22.0 m$^2$ & Drag-build-up input \\
\addlinespace
\multicolumn{4}{l}{\textit{Rotors, aerodynamic corrections, and power conversion}}\\
Rotor count / blades per rotor & $N$ & 6 / 5 & Selected configuration \\
Rotor radius & $R$ & 1.50 m & Geometry input \\
Rotor solidity & $\sigma$ & 0.2284 & Selected reference-rotor parameter \\
Hover tip speed & $\Omega_h R$ & 167.64 m/s & Selected reference-rotor parameter \\
Cruise / hover rotor-speed ratio & --- & 0.55 & Prescribed speed schedule \\
Transition rotor speed & --- & $(\Omega_h+\Omega_c)/2$ & Prescribed speed schedule \\
Maximum rotor speed & --- & 1500 rpm & Propulsion limit \\
Maximum thrust per rotor & --- & 7000 N & Propulsion limit \\
Rated shaft power per rotor & --- & 236 kW & Propulsion input \\
Peak motor torque & --- & 2600 N\,m & Propulsion limit \\
Parasite-drag multiplier & $c_D$ & 1.091 & Calibrated parameter \\
Induced-power correction & $\kappa$ & 1.12 & Selected correction \\
Baseline blade-drag coefficient & $C_{d,0}$ & 0.011 & Selected profile-power input \\
Blade-loading correction & $k_L$ & 6.0 & Selected correction \\
In-plane airflow correction & $k_\mu$ & 4.65 & Selected correction \\
Hover figure of merit & --- & 0.75 & Hover-power lower-bound input \\
Hover wing-download fraction & --- & 0.06 & Selected correction \\
Vertical-motion drag coefficient & $C_{D,v}$ & 1.35 & Empirical coefficient on wing area \\
Minimum forward thrust & --- & $0.15D$ & Prescribed idle-thrust bound \\
Peak propulsive-efficiency factor & $\eta_{p,\max}$ & 0.88 & Efficiency-curve input \\
Design advance ratio & $J_d$ & 1.802 & Selected reference-rotor parameter \\
Efficiency-curve curvature & --- & 0.55 & Efficiency-curve input \\
Propulsive-efficiency bounds & --- & 0.35--0.95 & Numerical bounds \\
Motor / controller efficiency & $\eta_m$, $\eta_c$ & 0.95 / 0.97 & Assumed conversion efficiencies \\
Mechanical efficiency & $\eta_{\mathrm{mech}}$ & 0.97 & Assumed loss factor \\
Auxiliary electrical load & $P_{\mathrm{aux}}$ & 5 kW & Assumed load \\
Nominal cruise speed & --- & 112 kt & Selected operating point \\
\addlinespace
\multicolumn{4}{l}{\textit{Battery and reserve}}\\
Reference nominal / usable energy & --- & 198 / 168.3 kWh & Usable fraction 0.85 \\
Scenario nominal / usable energy & --- & 309.4 / 263.0 kWh & Reference energy multiplied by 1.5625 \\
Reference voltage scale & $V_0$ & 800 V & Assumed pack parameter \\
Internal resistance & $R_b$ & 0.045 $\Omega$ & Assumed pack parameter \\
Open-circuit voltage & $V_{\mathrm{oc}}(s)$ & $800(0.94+0.14s)$ V & Assumed pack relation \\
Maximum discharge rate & --- & 5 C reference; 3.2 C scenario & Reference-pack maximum power retained \\
Hard SoC floor & --- & 0.10 & Battery-model limit \\
Cruise reserve duration & --- & 20 min & Cruise battery energy above the floor \\
Reserve threshold & $s_{\mathrm{res}}$ & 0.289 scenario; 0.395 reference & Floor plus cruise reserve divided by usable energy \\
Power-table reference SoC & --- & 0.60; 0.50 for transition and climb-capability tables & Lookup-table evaluation points \\
\end{longtable}
\endgroup

\subsection{Flight-Phase Blending and Rotor Speed}
\label{app:power_implementation}

The same aerodynamic and rotor-power relations are evaluated across flight
phases. Their inputs change with horizontal airspeed $V$, vertical velocity $w$,
longitudinal acceleration, altitude, and bank angle.
Hover uses $V=w=0$. Vertical climb and descent use $V=0$ with positive and
negative $w$, respectively. Level cruise uses $w=0$ and zero longitudinal
acceleration. Transition changes forward speed and rotor tilt, while banked
holding also changes the required load factor.
These conditions describe evaluation of the power formulation.
The lookup-table approximation used by the traffic simulation is described
in Section~\ref{sec:full_power_model}.

The speed-dependent weights used for drag blending and rotor-speed scheduling
are defined by
\begin{equation}
\chi (V)=\left[1+\exp\left(-\frac{V-V_m}{\Delta V}\right)\right]^{-1},
\qquad V_m=\frac{V_1+V_2}{2},\qquad
\Delta V=\frac{V_2-V_1}{2\ln 9},
\end{equation}
where $V_1=20$ kt and $V_2=70$ kt are blending parameters, converted to the
same units as $V$. They are not discrete flight-phase boundaries.
The normalized weights are
\begin{equation}
\begin{aligned}
Z&=(1-\chi)^3+[4\chi(1-\chi)]^2+\chi^3,\\
w_h&=\frac{(1-\chi)^3}{Z},\qquad
w_t=\frac{[4\chi(1-\chi)]^2}{Z},\qquad
w_c=\frac{\chi^3}{Z}.
\end{aligned}
\end{equation}
Here, $w_h$, $w_t$, and $w_c$ are the hover, transition, and cruise weights.
They sum to one. The transition parasite-drag coefficient receives weight
$w_h+w_t=1-w_c$ in Eq.~\ref{eq:drag_blend}.
The same weights apply during acceleration and deceleration.
The assumed rotor download multiplies the weight supported by the aircraft
by $1+0.06w_h$ before applying the bank-angle load factor.

The scheduled rotor angular speed and blade-loading limit are
\begin{equation}
\Omega_{\mathrm{sched}}=w_h\Omega_h+w_t\Omega_t+w_c\Omega_c,
\qquad C_{T,\max}=0.12w_h+0.12w_t+0.20w_c,
\end{equation}
where $\Omega_h=167.64/R$ rad/s, $\Omega_c=0.55\Omega_h$, and
$\Omega_t=(\Omega_h+\Omega_c)/2$.
The blade-loading and advance-ratio limits give the minimum angular speeds
\begin{equation}
\Omega_{C_T}=\frac{1}{R}\sqrt{\frac{T_r}{C_{T,\max}\rho A_r}},
\qquad \Omega_J=\frac{\pi V}{J_{\max}R},\qquad J_{\max}=3.0.
\end{equation}
Here, $T_r$ is thrust per rotor, $\rho$ is air density, $A_r$ is rotor disk
area, and $R$ is rotor radius. The applied angular speed is
\begin{equation}
\Omega=\min\left[\Omega_{\max},
\max(\Omega_{\mathrm{sched}},\Omega_{C_T},\Omega_J)\right],
\qquad \Omega_{\max}=1500\frac{2\pi}{60}\ \mathrm{rad/s}.
\end{equation}
The maximum rotor speed takes precedence if these requirements conflict.
Thus, the schedule alone does not guarantee that every requested flight
condition is feasible.

The propulsive-efficiency factor is evaluated using
\begin{equation}
\eta_p=\operatorname{clip}\!\left[
0.88\left(1-0.55\left(\frac{J-1.802}{1.802}\right)^2\right),
0.35,0.95\right],\qquad J=\frac{V}{n_r(2R)}.
\end{equation}
Here, $n_r=\Omega/(2\pi)$ is rotor speed in revolutions per second,
$V$ is airspeed, and $\operatorname{clip}[x,a,b]$ limits $x$ to $[a,b]$.
At zero airspeed, the implementation uses $\eta_p=0.88$.
These coefficients describe the adopted efficiency curve.

The induced-velocity iteration starts from the hover estimate
$v_i^{(0)}=\sqrt{T_r/(2\rho A_r)}$ and uses
\begin{equation}
v_i^{(j+1)}=\frac{1}{2}v_i^{(j)}+
\frac{1}{2}\frac{T_r}{2\rho A_r
\sqrt{V_\perp^2+(V_\parallel+v_i^{(j)})^2}}.
\end{equation}
Here, $j$ indexes numerical iterations. Iteration stops when consecutive
values differ by less than $10^{-6}$ m/s or after 200 iterations.
Near stationary hover, defined by $V<5$ m/s and $|w|<1$ m/s,
shaft power is bounded below by
$T\sqrt{T/(2\rho N A_r)}/0.75$.
These numerical rules describe the adopted implementation and do not
constitute validation of rotor flow during all descent conditions.

\subsection{Battery Parameterization}
\label{app:battery_parameterization}

The voltage scale, voltage--energy-state relation, and constant pack resistance
in Table~\ref{tab:vehicle_parameters} are adopted model inputs.
They have not been identified from measurements of a Joby battery pack.
The variable $s$ is the fraction of usable energy remaining in the simulation,
not a separately resolved electrochemical state.
The voltage relation uses $s$ limited to $[0,1]$ and gives 752 V at $s=0$
and 864 V at $s=1$.
Temperature, aging, and transient polarization are not represented.
Range calibration adjusts the parasite-drag multiplier and does not
independently identify these electrical parameters.

For $R_b>0$ and a feasible nonnegative electrical load, the current is the
lower-current root of Eq.~\ref{eq:battery_power}:
\begin{equation}
I=\frac{V_{\mathrm{oc}}-
\sqrt{V_{\mathrm{oc}}^2-4R_bP_{\mathrm{load}}}}{2R_b},
\qquad
P_{\mathrm{battery}}=P_{\mathrm{load}}+I^2R_b.
\end{equation}
Feasibility requires $P_{\mathrm{load}}\leq V_{\mathrm{oc}}^2/(4R_b)$.
When the discriminant is nonpositive, the implementation returns
$I=V_{\mathrm{oc}}/(2R_b)$ and marks the load as power-limited.
This flag must be distinguished from successful delivery of the requested load.

\begingroup
\small
\begin{longtable}{@{}p{0.43\textwidth}p{0.51\textwidth}@{}}
\caption{Terminal and tactical parameters. Geometry and timing values are study assumptions. The 4 km boundary is used to classify LoS locations, while terminal routing begins farther from the vertiport.}\label{tab:procedure_parameters}\\
\toprule Parameter & Setting \\
\midrule
\endfirsthead
\toprule Parameter & Setting \\
\midrule
\endhead
\bottomrule
\endfoot
Initial approach fix & 4 km from the vertiport, crossed at 160 m AGL \\
Holding geometry & 1.2 km straight legs and 1.2 km turn radius \\
Holding inbound-leg offset from final & 900 m \\
Holding speed / lap length & 48.5 m/s (approximately 94 kt) / 9.94 km \\
Holding slots & 11 per level, approximately 904 m apart along the pattern \\
Holding levels & 300 m AGL; 437 m AGL for overflow \\
Terminal entry radius & 16 km \\
Join leg / protected-area margin & 2.4 km / 700 m \\
Protected portion of the arrival path & Join leg and the last 3 km before its pre-point, together with holding and approach \\
Exit window & 1.2 km inbound leg of the holding pattern \\
Final approach spacing & Aircraft ahead must land before the following arrival is within 660 m of the vertiport \\
Arrival--departure interlock & 1.5 km \\
Departure altitude restriction & Below 163 m AGL for the first 4 km \\
Departure routing behind the vertiport & Candidate offsets of 1.2, 2.4, and 3.6 km \\
Horizontal / vertical separation thresholds & 600 m / 137 m \\
LoS spatial reporting boundary & 4 km from the nearest vertiport \\
Conflict detection/maneuver initiation & Predict up to 180 s ahead; act when time to CPA is at most 60 s \\
Right-of-way grace period & 3 s \\
Simulation time step & 4 s \\
\end{longtable}
\endgroup

\end{document}